\documentclass[twocolumn,twocolappendix]{aastex631}

\shorttitle{A Sample of luminous Quasar host galaxies at $z>6.5$}
\shortauthors{Yang et al.}
\graphicspath{{./}{figures/}}
\def\mgii{\ion{Mg}{2}}
\def\civ{\ion{C}{4}}
\def\cii{\ion{C}{2}}

\def\heii{\ion{He}{2}}

\def\feii{\ion{Fe}{2}}
\def\oiii{\ion{O}{3}}

\begin{document}

\title{ASPIRE $z>6.5$ Quasar Host Galaxy Sample: Diverse Host Galaxies, the Black Hole-Host Relation, and Multiwavelength Multiscale Analysis}

\correspondingauthor{Jinyi Yang}
\email{jyyangas@umich.edu}

\author[0000-0001-5287-4242]{Jinyi Yang}
\affiliation{Department of Astronomy, University of Michigan, 1085 S. University Ave., Ann Arbor, MI 48109, USA}

\author[0000-0002-7633-431X]{Feige Wang}
\affiliation{Department of Astronomy, University of Michigan, 1085 S. University Ave., Ann Arbor, MI 48109, USA}

\author[0000-0002-6184-9097]{Jaclyn B. Champagne}
\affiliation{Space Telescope Science Institute, 3700 San Martin Drive, Baltimore, MD 21218, USA}

\author[0000-0003-3310-0131]{Xiaohui Fan}
\affiliation{Steward Observatory, University of Arizona, 933 N Cherry Avenue, Tucson, AZ 85721, USA}
\author[0000-0002-7054-4332]{Joseph F.\ Hennawi}
\affiliation{Department of Physics, University of California, Santa Barbara, CA 93106-9530, USA}
\affiliation{Leiden Observatory, Leiden University, P.O. Box 9513, 2300 RA Leiden, The Netherlands}

\author[0000-0002-4321-3538]{Haowen Zhang}
\affiliation{Steward Observatory, University of Arizona, 933 N Cherry Avenue, Tucson, AZ 85721, USA}
\author[0000-0003-3310-0131]{Minghao Yue}
\affiliation{Steward Observatory, University of Arizona, 933 N Cherry Avenue, Tucson, AZ 85721, USA}
\author[0000-0002-2662-8803]{Roberto  Decarli}
\affiliation{INAF Osservatorio di Astrofisica e Scienza dello Spazio, via Gobetti 93/3, I-40129, Bologna, Italy}

\author{Emanuele Paolo Farina}
\affiliation{International Gemini Observatory/NSF NOIRLab, 670 N A'ohoku Place, Hilo, Hawai'i 96720, USA}
%\affiliation{INAF – Osservatorio di Astrofisica e Scienza dello Spazio di Bologna, via Gobetti 93/3, I 40129, Bologna, Italy}

\author[0000-0002-4622-6617]{Fengwu Sun}
\affiliation{Center for Astrophysics $\vert$\ Harvard\ \&\ Smithsonian, 60 Garden St., Cambridge, MA 02138, USA}
\author[0000-0003-2895-6218]{Anna-Christina Eilers}
\affiliation{Department of Physics, Massachusetts Institute of Technology, Cambridge, MA 02139, USA}
\affiliation{MIT Kavli Institute for Astrophysics and Space Research, Massachusetts Institute of Technology, Cambridge, MA 02139, USA}
\author[0000-0003-2984-6803]{Masafusa Onoue}
\affiliation{Waseda Institute for Advanced Study (WIAS), Waseda University, 1-21-1, Nishi-Waseda, Shinjuku, Tokyo 169-0051, Japan}
\affiliation{Kavli Institute for the Physics and Mathematics of the Universe (Kavli IPMU, WPI), UTIAS, Tokyo Institutes for Advanced Study, University of Tokyo, Chiba, 277-8583, Japan}
\author[0000-0002-6221-1829]{Jianwei Lyu}
\affiliation{Steward Observatory, University of Arizona, 933 N Cherry Avenue, Tucson, AZ 85721, USA}
\author[0000-0003-3762-7344]{Weizhe Liu}
\affiliation{Steward Observatory, University of Arizona, 933 N Cherry Avenue, Tucson, AZ 85721, USA}
\author{Yichen Liu}
\affiliation{Steward Observatory, University of Arizona, 933 N Cherry Avenue, Tucson, AZ 85721, USA}

\author[0000-0002-2931-7824]{Eduardo Ba\~{n}ados}
\affiliation{Max-Planck-Institut f\"ur Astronomie, K\"onigstuhl 17, D-69117, Heidelberg, Germany}

\author[0000-0002-3026-0562]{Aaron J. Barth}
\affil{Department of Physics and Astronomy, 4129 Frederick Reines Hall, University of California, Irvine, CA, 92697-4575, USA}

\author[0000-0001-8582-7012]{Sarah E.~I.~Bosman}
\affiliation{Institute for Theoretical Physics, Heidelberg University, Philosophenweg 12, D–69120, Heidelberg, Germany}
\affiliation{Max-Planck-Institut f\"ur Astronomie, K\"onigstuhl 17, D-69117, Heidelberg, Germany}
%\email{bosman@thphys.uni-heidelberg.de}

\author[0000-0001-8467-6478]{Zheng Cai}
\affiliation{Department of Astronomy, Tsinghua University, Beijing 100084, China}

\author[0000-0002-3173-1098]{Hyunseop Choi}
\affiliation{Department of Astronomy, University of Michigan, 1085 S. University Ave., Ann Arbor, MI 48109, USA}

\author[0000-0002-7898-7664]{Thomas Connor}
\affiliation{Center for Astrophysics $\vert$\ Harvard\ \&\ Smithsonian, 60 Garden St., Cambridge, MA 02138, USA}

\author[0000-0002-6748-2900]{Tiago Costa}
\affiliation{School of Mathematics, Statistics and Physics, Newcastle University, Newcastle upon Tyne, NE1 7RU, UK}

\author[0009-0004-2538-7237]{Olivier Gilbert}
\affiliation{Department of Astronomy, University of Michigan, 1085 S. University Ave., Ann Arbor, MI 48109, USA}

\author[0009-0009-8274-441X]{Anniek J. Gloudemans}
\affiliation{NSF NOIRLab, Gemini Observatory, 670 N A'ohoku Place, Hilo, HI 96720, USA}

\author[0000-0002-5768-738X,sname='Jin']{Xiangyu Jin}
\affiliation{Department of Astronomy, University of Michigan, 1085 S. University Ave., Ann Arbor, MI 48109, USA}
%\email{jxiangyu@umich.edu}  

\author[0000-0003-1470-5901,gname='Hyunsung',sname='Jun']{Hyunsung D. Jun}
\affiliation{Department of Physics, Northwestern College, 101 7th St SW, Orange City, IA 51041, USA}
\affiliation{School of Physics, Korea Institute for Advanced Study, 85 Hoegiro, Dongdaemun-gu, Seoul 02455, Republic of Korea}

\author{Alessandro Lupi}
\affiliation{Como Lake Center for Astrophysiscs, DiSAT, Universit\'a degli Studi dell'Insubria, via Valleggio 11, 22100, Como, Italy}
\affiliation{INFN, Sezione di Milano-Bicocca, Piazza della Scienza 3, 20126 Milano, Italy}

\author{Madeline Marshall}
\affiliation{Los Alamos National Laboratory, Los Alamos, NM 87545, USA}

\author[0000-0002-5941-5214]{Chiara Mazzucchelli}
\affiliation{Instituto de Estudios Astrof\'{\i}sicos, Facultad de Ingenier\'{\i}a y Ciencias, Universidad Diego Portales, Avenida Ejercito Libertador 441, Santiago, Chile}

\author[0000-0003-4924-5941]{Maria Pudoka}
\affiliation{Steward Observatory, University of Arizona, 933 N Cherry Avenue, Tucson, AZ 85721, USA}

\author[0000-0003-0747-1780]{Wei Leong Tee}
\affiliation{Department of Astronomy and Astrophysics, The Pennsylvania State University, 525 Davey Lab, University Park, PA 16802, USA}
\affiliation{Institute for Gravitation and the Cosmos, The Pennsylvania State University, University Park, PA 16802, USA}

\author[0000-0002-3683-7297]{Benny Trakhtenbrot}
\affiliation{School of Physics and Astronomy, Tel Aviv University, Tel Aviv 69978, Israel}

\author[0000-0003-4793-7880]{Fabian Walter}
\affil{Max-Planck-Institut f\"ur Astronomie, K\"onigstuhl 17, D-69117, Heidelberg, Germany}

\author[0000-0002-6769-0910]{Da-Ming Yang}
\affiliation{Leiden Observatory, Leiden University, P.O. Box 9513, 2300 RA Leiden, The Netherlands}
%\email{dyang@strw.leidenuniv.nl}

\author[0000-0003-3307-7525]{Yongda Zhu}
\affiliation{Steward Observatory, University of Arizona, 933 North Cherry Avenue, Tucson, AZ 85721, USA}

\author[0000-0001-5105-2837]{Ming-Yang Zhuang}
\affiliation{Department of Astronomy, University of Illinois Urbana-Champaign, Urbana, IL 61801, USA}



\begin{abstract}
Whether the mass relation between black holes (BHs) and host galaxies holds in the early Universe and evolves over time is a long-debated question. We present JWST NIRCam imaging observations of a flux-limited sample including 25 luminous quasars and their hosts at $z>6.5$, constructed based on the ASPIRE program. In the ASPIRE sample, fifteen (60\%) host galaxies are detected, with seven having spectroscopically confirmed close companions.
We investigate the host galaxy properties together with the host galaxies of other high-redshift quasars. The majority of these quasar hosts have similar sizes, and UV-luminous quasars have low host-to-total ratios. The stellar emission of ASPIRE hosts is on average more compact than their [\cii] emission. The stellar masses estimated based on JWST imaging, ranging from $\log(M_{*}/M_{\odot})=9.96$ to 11.26, are consistent with ALMA constraints based on [\cii] emission, while systems with identified close companions show larger discrepancies.
With H$\beta$-based BH masses, ASPIRE quasars form the largest high-redshift sample for studying the BH--host relation. The results, for both host-detected and undetected quasars, suggest a correlation between BH masses and host galaxy stellar masses in this sample, although we still cannot determine the intrinsic relation and scatter. 
After accounting for selection effects and measurement uncertainties, ASPIRE quasars lie $\sim$ 0.4 dex above the prediction of a model assuming mild evolution from the local relation. In addition, the stellar masses of ASPIRE hosts are generally consistent with the constraints based on their average dark matter halo mass. 
\end{abstract}

\keywords{Quasars (1319); AGN host galaxies (2017); Supermassive black holes (1663); Early universe (435)}


\section{Introduction} %\label{sec:intro}
Observations of the local and nearby Universe have suggested the existence of black holes (BHs) in the majority galaxies and revealed the relationships between the mass of the central BHs and various galaxies properties, such as bulge luminosity, stellar mass, and velocity dispersion \citep[e.g.,][]{Kormendy13}. However, the origin and evolution history of the relations remain highly unclear. One of the key reasons is our limited understanding of the connection and co-evolution between BHs and host galaxies in the early Universe. 
%Unraveling the evolution of BHs and galaxies in the early Universe holds the key to understanding how BH activity regulates star formation and shapes the evolution of galaxies over cosmic time and thus the evolutionary pathways that led to present-day galaxies. 

At $z\gtrsim6$, within the first Gyr after the Big Bang, high-redshift quasars provide a unique laboratory for studying the co-evolution of BHs and host galaxies, particularly the connection between intense BH accretion and vigorous star formation activity in the host galaxy. In the past twenty years, high-redshift quasar surveys have enabled the discovery of more than 300 luminous quasars at $z>6$, with the highest redshift ones reaching $z\gtrsim7.5$, deep into the reionization epoch \citep{Fan06,Mortlock11,Matsuoka19b,Banados18a,Yang20a,Wang21a, DYang26}. Ground-based near-infrared spectroscopic observations covering rest-frame UV spectra of these high-redshift quasars have revealed the existence of billion solar-mass BHs within the first Gyr, seriously challenging the BH seed models and the growth history of these early SMBHs \citep{Yang21, Farina22}.  

Given the high luminosity of high-redshift quasars and their SMBH masses, we would expect that they reside in hosts with significant stellar mass already in place based on the BH--host relations observed at low redshift. For a long time, the investigation of this subject has been highly restricted by the difficulty in measuring the host stellar mass of high-redshift quasars. Before JWST, the study of high-redshift quasar host galaxies mainly relied on ALMA observations of the rest-frame far-infrared emission (e.g., [\cii] 158 $\mu$m, dust continuum, and CO emission lines). The ALMA observations of luminous $z>6$ quasars have detected spatially resolved [\cii] and dust continuum emission in a large sample of the most distant quasars \citep[e.g.,][]{Carilli13,Willott15, Venemans20}, suggesting a high star-formation rate and compact morphology (sizes of a few kpc, i.e., diameter $\sim$0\farcs5 at $z \sim 6.5$). Most of them have been found with dust mass $\gtrsim 10^{8}\,M_{\odot}$ \citep{venemans18}, which implies that there must already be a conspicuous stellar population in these sources. The dynamical masses of these host galaxies have been measured as $\sim$ $10^{10}-10^{11}\,M_{\odot}$ from [\cii] emission lines \citep{Decarli18, Neeleman21,Wang24}. Comparisons between quasar virial BH masses based on the \mgii\ line and the dynamical masses show over-massive BHs (by as much as a factor of $\sim$10) in these high-redshift luminous quasars \citep{Decarli18, Neeleman21,Wang24}. 

At the same time, stronger \civ\ blueshifts and a higher fraction of broad absorption line (BAL) features have been found in these $z\gtrsim6$ quasars, compared to $z\sim 2-3$ quasars with similar luminosity \citep{Schindler20, Meyer20, Yang21, Bischetti23}, indicating a high occurrence of winds in the broad-line region. Recent JWST observations of their [\oiii] 5008\AA\ emission have discovered significant broadened and shifted [\oiii] lines, tracing galactic outflows \citep[e.g.,][]{Yang23b}. All of these suggest that feedback might be ubiquitous in these early quasars, which could potentially regulate their host galaxy star formation. A wide array of state-of-the-art theoretical models unequivocally also predict that quasars at $z > 6$ power large-scale outflows \citep[e.g.,][]{Costa22, Quadri25}. Therefore, high-redshift quasars are direct and critical probes to reveal the active interaction between SMBHs and their massive host galaxies in the early stages of evolution.

However, it has been challenging to obtain tighter constraints on the SMBH--host co-evolution of high-redshift quasars until the launch of JWST. The ALMA observations only trace dust and gas emission in quasar host galaxies. 
Direct detection of the stellar light from these host galaxies has been impossible even with HST \citep[e.g.,][]{Decarli12, Mechtley12, Marshall20}, which prevented us from deriving a complete picture of BH--host co-evolution at high redshifts for more than two decades.  
The rapid redshift dimming of surface brightness and the increasingly unfavorable contrast against the very blue quasar emission imply the need for exquisite sensitivity and angular resolution at $\mu$m wavelengths. Additionally, measurements of high-redshift quasar BH masses are mainly based on the \mgii\ line \citep[e.g.,][]{Yang21, Farina22} from ground-based observations, while recent studies demonstrated that the H$\beta$ line is the most reliable tracer for virial BH mass measurement \citep[e.g.,][]{Shen13,Homayouni20}. 

Recent JWST observations, involving NIRCam, NIRSpec, and MIRI, provide us with new measurements of their BH masses using the optical H$\beta$ lines \citep{Yang23b, Yue24, Bosman25} and direct imaging, as well as spectra of host galaxies of $z\gtrsim 6$ quasars \citep{Ding23, Yue24, Stone23, Marshall25a, Onoue25}. Particularly, the NIRCam imaging observations with high spatial resolution, high sensitivity, and low background not only directly detect the host galaxy UV/optical stellar emission but also offer the chance to characterize the host galaxy morphology and the surrounding small-scale (e.g., within a few kpc) environments. However, the high contrast between bright nuclear emission and faint host galaxy signals makes direct observations more difficult and expensive even with JWST, and the existing results are still limited to small samples.  

In this paper, we report the JWST NIRCam imaging observations of a flux limited luminous quasar sample at $z > 6.5$, as part of the JWST Cycle-1 program ``A SPectroscopic survey of biased halos In the Reionization Era" (ASPIRE; \#2078; PI: Wang, F.). The observations allow us to investigate the host galaxies of a sample of $z > 6.5$ luminous quasars in a statistical manner. We will describe the observations and the data reduction in Section 2. We present the modeling of the point spread function (PSF) and image decomposition of quasar and host galaxy in Section 3. In Section 4, we will report the host galaxies' properties and the comparisons between our sample and other existing measurements, as well as between the JWST observations and ALMA observations. We will then present the locations of these quasars in the BH--host galaxy mass relation plot in Section 5 and discuss the uncertainties and limitations of the current measurements. In Section 6, we will further discuss the potential link between the BH, host galaxy, small-scale environments, and large-scale environments, taking advantage of the multi-wavelength multi-scale dataset of this quasar sample. We will also discuss the possible effects of close companions on host galaxy assembly. Key conclusions are summarized in Section 7. All magnitudes used here are in the AB magnitude system. We assume a flat $\Lambda$CDM cosmology with parameters $\Omega_{\Lambda}$ = 0.7, $\Omega_{m}$ = 0.3, and $h$ = 0.7.

\section{Observations and Data Reduction} \label{sec:obs}
\subsection{The ASPIRE Program}  
The ASPIRE program has been designed to carry out a spectroscopic survey for quasars and galaxies within the NIRCam WFSS field of view, in the field of 25 $z>6.5$ luminous quasars. This program conducts WFSS observations in the F356W, along with imaging observations in the F115W, F200W, and F356W bands. The ASPIRE quasar sample is constructed based on all known $6.5 < z < 6.9$ quasars discovered by 2021. This redshift range is chosen to secure spectral coverage of the quasar H$\beta$ and [\oiii] $\lambda\lambda$ 4960,5008 doublet in F356W. Therefore, the F115W and F200W images map the rest-frame 1500 (\AA) and 2600 (\AA) emission from the quasars and their host galaxies, respectively, while the F356W images cover the rest-frame optical emission. ASPIRE targets are limited to declinations below 30 degrees, so they are also visible from ALMA. The ASPIRE program only targets luminous quasars with $M_{1450} < -25$. A list of these 25 quasars with their redshifts measured based on rest-frame UV and far-infrared emission lines is presented in Table \ref{tab:tab1}.

All quasars were observed with JWST/NIRCam between 2022 August and 2023 November, using the R-grism with F356W filter in long wavelength (LW) along with simultaneous F200W imaging in short wavelength (SW). A 3-point {\tt INTRAMODULEX} primary dither with a {\tt 2-POINT-LARGE-WITH-NIRISS} sub-pixel dither was applied for most of the targets, except for J0910--0414. We used {\tt SHALLOW4} readout mode with 9 groups per integration and 1 integration per exposure. As a result, the F356W slitless and F200W imaging observations have a total exposure time of 2834\,s per target. For J0910--0414, we used a slightly different 4-point {\tt INTRAMODULEX} primary dither pattern and 2-point sub-pixel dithers, which resulted in a total on-source exposure time of 3779.3\,s in F200W. In addition, direct image and out-of-field images were taken in F356W and F115W with a total exposure time of 1417\,s per target. %More details about the observational design of the ASPIRE program can be found at \cite{Wang23a} and \cite{Yang23b}. 

The spectroscopic and imaging observations of 25 high-redshift quasar fields allow us to probe the early Universe via multiple aspects. 
The primary science goal of ASPIRE is to detect quasar-field galaxies at the quasar redshifts through the [\oiii] $\lambda\lambda$4960,5008 and H$\beta$ lines, and therefore to address the question of whether these most massive SMBHs in the early Universe reside in the most massive dark matter halos \citep{Wang23a, Wang26}. At the same time, ASPIRE observations provide us with a valuable sample of $z>6.5$ quasars with both rest-frame optical spectra and high resolution images. The former allows us to estimate the SMBH mass, characterize quasar optical spectral properties, and search for [\oiii] outflows \citep{Yang23b}, while the latter offer the opportunity to directly image quasar host galaxies and small-scale environments. Furthermore, ASPIRE has enabled a large number of other scientific investigations: the intergalactic medium (IGM) evolution during reionization by analyzing the correlation between quasar Ly$\alpha$ forests and associated galaxies in the field \citep{Jin24,Kakiichi25,Jin26}, the structure of a $z=6.5$ protocluster \citep{Wang23a} and the environmental dependence of galaxy evolution \citep{Champagne24a,Champagne24b}, the host galaxies of metal absorbers and their circumgalactic medium (CGM) properties \citep{Wu23,Zou24}, the obscured cosmic star formation rate density using a spectroscopically complete sample of galaxies at $z \simeq 4-6$ \citep{Sun25}, a sample of high-redshift broad-line H$\alpha$ emitters \citep{Lin24}, and the metal enrichment history of galaxies from the local universe up to redshift $z\sim9$ \citep{Li25a, Li25b}.

%\cite{Wu23} and \cite{Zou24} investigated the host galaxies of some metal absorbers and their circumgalactic medium (CGM) properties; \cite{Lin24} reported a sample of broad-line H$\alpha$ emitters in the early Universe; \cite{Jin24} and \cite{Kakiichi25} found direct evidence of early reionization around [\ion{O}{3}] emitting galaxies; \cite{Champagne24a, Champagne24b} studied the structure of the protocluster discovered by \cite{Wang23} and environment-dependent galaxy evolution; \cite{Sun25} measured the obscured cosmic star formation rate density using a spectroscopically complete sample of galaxies at $z \simeq 4-6$; and \cite{Li25a, Li25b} studied the metal enrichment history of galaxies from the local universe up to redshift $z\sim9$. 

\begin{deluxetable*}{lllllllll}
\tabletypesize{\scriptsize}
\tablecaption{The ASPIRE Quasar Sample}
\tablehead{
  \colhead{Name} &
  \colhead{RA} &
  \colhead{Dec} &
  \colhead{$M_{1450}$} &
  \colhead{$z\rm_{[CII]}$} &
  \colhead{$z\rm_{MgII}$} &
  \colhead{Ref$\rm_{[CII]}$} &
  \colhead{Ref$\rm_{UV}$\tablenotemark{a}}  &
  \colhead{JWST Obs}
  }
  \startdata
   J0109$-$3047& 01:09:53.12 & $-$30:47:26.31 & $-$25.41 & 6.7904$\pm$0.0003 & 6.7642$\pm$0.0103 & \cite{Venemans20} & \cite{Farina22} & 2022-08-11\\
  J0218+0007 & 02:18:47.04 & +00:07:14.95 & $-$25.55 & 6.7700$\pm$0.0013 & 6.7661$\pm$0.0043 & \cite{Wang24b} & \cite{Yang21} & 2022-08-10\\
  J0224$-$4711& 02:24:26.54 & $-$47:11:29.37 & $-$26.67 & 6.5222$\pm$0.0001 & 6.527$\pm$0.001 & \cite{Wang24b} & \cite{Wang21b} & 2022-08-11\\
  J0226+0302 & 02:26:01.87 & +03:02:59.25 & $-$27.15 & 6.5405$\pm$0.0001 & 6.532$\pm$0.017 & \cite{Venemans20} & \cite{Farina22} & 2022-08-10\\
  J0229$-$0808 & 02:29:35.24 & $-$08:08:22.92 & $-$25.68 & 6.7249$\pm$0.0002 & 6.725$\pm$0.002 & \cite{Wang24b} & \cite{Belladitta25} & 2022-08-16\\
  J0244$-$5008 & 02:44:01.03 & $-$50:08:53.75 & $-$26.72 & 6.7314$\pm$0.0004 & 6.724$\pm$0.002 & Yang et al. in prep. & \cite{Reed19} & 2022-08-11\\
  J0305$-$3150 & 03:05:16.91 & $-$31:50:55.90 & $-$25.91 & 6.6139$\pm$0.0002 & 6.608$\pm$0.002 & \cite{Venemans20} & \cite{Farina22} & 2022-08-12\\
  J0430$-$1445 & 04:30:43.66 & $-$14:45:41.23 & $-$25.82 & 6.7142$\pm$0.0006 & 6.705$\pm$0.002 & \cite{Wang24b} & \cite{Belladitta25} & 2022-09-11\\
  J0525$-$2406 & 05:25:59.67 & $-$24:06:22.96 & $-$25.47 & 6.5397$\pm$0.0001 & 6.5426$\pm$0.002 & \cite{Wang24b} & \cite{Yang21} & 2022-10-12\\
  J0706+2921 & 07:06:26.39 & +29:21:05.42 & $-$27.44 & 6.6037$\pm$0.0003 & 6.5925$\pm$0.0004 & \cite{Wang24b} & \cite{Yang21} & 2022-10-18\\
 J0910+1656 & 09:10:13.63 & +16:56:29.79 & $-$25.34 & 6.7289$\pm$0.0005 & 6.7191$\pm$0.005 & \cite{Wang24b} & \cite{Yang21} & 2023-11-22\\
 J0910$-$0414 & 09:10:54.52 & $-$04:14:06.75 & $-$26.61 & 6.6363$\pm$0.0003 & 6.6103$\pm$0.003 & \cite{Wang24b} & \cite{Yang21} & 2022-11-13\\
  J0921+0007 & 09:21:20.55 & +00:07:22.92 & $-$25.19 & 6.5646$\pm$0.0003 & 6.5654$\pm$0.0002 & \cite{Wang24b} & \cite{Yang21} & 2022-11-29\\
  J0923+0402 & 09:23:47.12 & +04:02:54.39 & $-$26.68 & 6.6330$\pm$0.0003 & 6.6121$\pm$0.0023 & \cite{Wang24b} & \cite{Yang21} & 2022-11-29\\
  J0923+0753 & 09:23:58.99 & +07:53:48.93 & $-$25.50 & 6.6817$\pm$0.0005 & 6.6817$\pm$0.0019 & \cite{Wang24b} & \cite{Yang21} & 2023-03-30\\
  J1048$-$0109 & 10:48:19.07 & $-$01:09:40.43 & $-$26.20 & 6.6759$\pm$0.0002 & 6.661$\pm$0.005 & \cite{Venemans20} & \cite{Farina22} & 2023-04-27\\
  J1058+2930 & 10:58:07.72 & +29:30:41.68 & $-$25.68 & 6.5846$\pm$0.0005 & 6.5853$\pm$0.0052 & \cite{Wang24b} & \cite{Yang21} & 2023-04-27\\
  J1104+2134 & 11:04:21.59 & +21:34:28.76 & $-$26.63 & 6.7662$\pm$0.0009 & 6.7662$\pm$0.0049 & \cite{Wang24b} & \cite{Yang21} & 2022-11-28\\
  J1110$-$1329 & 11:10:33.97 & $-$13:29:45.78 & $-$25.35 & 6.5144$\pm$0.0003 & 6.511$\pm$0.004 & \cite{Venemans20} & \cite{Wang21b} & 2023-06-18\\
  J1129+1846 & 11:29:25.36 & +18:46:24.26 & $-$25.73 & — & 6.824$\pm$0.001 & — & \cite{Yang21} & 2023-06-07\\
  J1526$-$2050 & 15:26:37.83 & $-$20:50:00.76 & $-$27.07 & 6.5869$\pm$0.0004 & 6.5706$\pm$0.0073 & \cite{Venemans20} & \cite{Farina22} & 2023-03-03\\
  J2002$-$3013 & 20:02:41.59 & $-$30:13:21.58 & $-$26.90 & 6.6876$\pm$0.0004 & 6.6731$\pm$0.0012 & \cite{Wang24b} & \cite{Yang21} & 2022-09-22\\
  J2102$-$1458 & 21:02:19.22 & $-$14:58:54.02 & $-$25.53 & 6.6645$\pm$0.0002 & 6.6519$\pm$0.0031 & \cite{Wang24b} & \cite{Yang21} & 2022-09-23\\
  J2132+1217 & 21:32:33.18 & +12:17:55.14 & $-$26.89 & 6.5872$\pm$0.0004 & 6.588$\pm$0.001 & \cite{Venemans20} & \cite{Farina22} & 2023-10-10\\
  J2232+2930 & 22:32:55.15 & +29:30:32.30 & $-$26.26 & 6.666$\pm$0.004 & 6.6553$\pm$0.0034 & \cite{Mazzucchelli17a} & \cite{Yang21} & 2022-08-10 \\
\enddata
\tablenotetext{a}{Ref$\rm_{UV}$ is the reference for quasar rest-frame UV spectra from ground-based NIR observations, and covers the measurements of $M_{\rm 1450}$ and \mgii\ redshift.}
%\tablenotetext{b}{}
 \label{tab:tab1}
\end{deluxetable*}
%including RA, Dec, and redshift uncertainty?

\subsection{NIRCam Imaging Data Reduction}  
The reduction of imaging data in the F115W, F200W, and F356W bands was processed using {\tt unfold\_jwst}\footnote{\url{https://github.com/JWST-EREBUS/unfold_jwst}}, which is a package developed by the ASPIRE data team based on the STScI JWST pipeline\footnote{\url{https://github.com/spacetelescope/jwst}} (hereafter {\tt calwebb}) for the NIRCam imaging and WFSS data. We performed data reduction with {\tt calwebb v1.8.3} and {\tt unfold\_jwst v0.3.0}. The CRDS reference file was `jwst\_1015.pmap' and the {\tt CRDS} version was {\tt v11.16.15}. In addition to the standard steps in {\tt calwebb}, we included the following custom steps in {\tt unfold\_jwst}:

{\it $1/f$ noise subtraction.} 
$1/f$ noise refers to horizontal and vertical striping patterns seen in the image which were introduced during readout \citep{Schlawin2020}. 
We applied a custom step to the output files ({\tt *\_rate.fits}) of Stage 1 to remove the $1/f$ noise. We first generated a smooth background using {\tt photutils.Background2D} after masking all sources that were detected, and then estimated the sigma-cliped (3$\sigma$) median $1/f$ noise along each row and each column within each amplifier. After subtracting the $1/f$ noise, we added the smooth background back to the image. Then the $1/f$ noise subtracted {\tt rate} files were fed into the Stage 2 pipeline. 

{\it Master background subtraction.}
We added a custom step to remove extra detector-level noise features and sky background by subtracting a `master' background, which was generated by combing images obtained at similar times from the Stage 2 outputs. 
%After Stage 2 ({\tt *\_cal.fits} then {\tt *\_bsub\_cal.fits}). 
Note that after stage 3, we applied another background subtraction using {\tt photutils.Background2D} to remove any sky residuals. 

{\it Astrometry.}
We developed a custom step to improve the astrometry of individual exposures. 
After Stage 2, we first aligned each LW image using stars from GAIA DR3 if there are sufficient stars in the field or DESI Legacy Imaging Surveys. We chose the LW image because LW had a bigger FoV and provided more stars that could be used for astrometry calibration. Since there are fewer available reference stars in individual images, we first processed all LW images for each quasar field through the Stage 3 pipeline to generate an initial mosaic image. This initial mosaic image was then aligned to GAIA DR3 or DESI Legacy Imaging Surveys using {\tt tweakwcs}\footnote{\url{https://github.com/spacetelescope/tweakwcs}}. Next, all individual images were aligned to the mosaic image. 
After that, we aligned each SW image to the calibrated LW image using {\tt tweakwcs}. Since this custom step could provide a better relative alignment between different chips/modules than the default {\tt calwebb tweakreg} step, we turned off {\tt tweakreg} when running {\tt calwebb} Stage 3 pipeline.
After Stage 3, we applied a final fine alignment on the mosaicked image with {\tt tweakwcs}.

During Stage 3, all F115W and F200W images were resampled to 0\farcs0311 and the F356W images were resampled to 0\farcs0315. We used {\tt pixfrac=0.8} for this reduction. All coordinates used in this work were measured using F200W images, as they had better PSF sampling compared to the F115W and F356W images.

\section{PSF Modeling and Decomposition} \label{sec:psf}
In order to detect the host galaxies of luminous quasars, we model and subtract the PSF, which represents the emission from the  bright central AGN core. In this section, we report on our PSF modeling and image decomposition. 

\subsection{PSF Construction and Single PSF Subtraction}
A larger number of PSF stars can improve the quality of the PSF model. Therefore, we build up a PSF star library for each filter, using stars selected from all images observed in the ASPIRE program, taking advantage of the large sample and close observation dates. We first detect all point sources using {\tt photutils.DAOStarFinder} and select all non-saturated stars that have a clean surrounding environment (i.e., not at the edge of detectors, not affected by any nearby bright sources, background, artifacts, or bright star spikes, and not a binary star system). For each library star, we collect its information including observation date, magnitude, and the orientation offset relative to the NIRCam field of view (e.g., in a few cases, there are slight orientation offsets, within +/-- 1 degree). All of this information will be used later to select appropriate PSF stars for each quasar.

For each quasar, we construct an empirical PSF model using stars in the PSF library, by choosing stars located in the same Module (i.e., Module A) within a specific distance, with brightness similar to the quasar, an observation date close to that of the quasar, and consistent orientation offset (i.e., no orientation offset or have the same orientation offset). The distance to the quasar (e.g., within 1000, 1500, 2000, or 2500 pixels) and the limitation on observation date (e.g., within 30 days, 100 days, 300 days, or without restriction) can be adjusted to allow at least 10 stars for the PSF modeling. The proximity to the quasars has a higher priority than the observation date window. In most cases, we can have 10-20 PSF stars for the PSF modeling. We then employ {\tt photutils.EPSFBuilder} to generate the PSF model for each quasar.

{\it Single PSF subtraction:}
We first perform a single PSF subtraction for each quasar to inspect the residuals in case there are any close companions or faint extended emission, which might contaminate the host galaxy measurements during a joint fit or be missed if a joint fit were applied directly. 
We start PSF subtraction with the F356W image, as it covers the redder side of the 4000\AA\ break of the host galaxy and the host-to-quasar ratio might be higher, as suggested by a few previous works \citep{Ding23,Yue24}. However, in our program, the F356W images come from the WFSS direct imaging and out-of-field imaging observations in one visit, resulting in a dither pattern with only one sub-pixel position, which highly impact the PSF modeling. 
In F115W and F200W, the PSF sizes are smaller, and the F200W observations also have a much better dither pattern. However, these two wavelengths are on the blue side of the Balmer break for a $z\sim6.5$ galaxy. Our imaging data in these two bands may not be sufficiently deep for detecting quasar host and companion galaxies, especially in F115W. We therefore choose F356W for the first inspection of extended residuals and close companions. All non-linear or saturated pixels are masked during the PSF subtraction. The PSF subtraction is performed using a MCMC-based Python package developed by our team. 

\begin{figure}%f1
\centering 
\epsscale{1.0}
\includegraphics[trim=0 0 0 0, clip, width=0.47\textwidth]{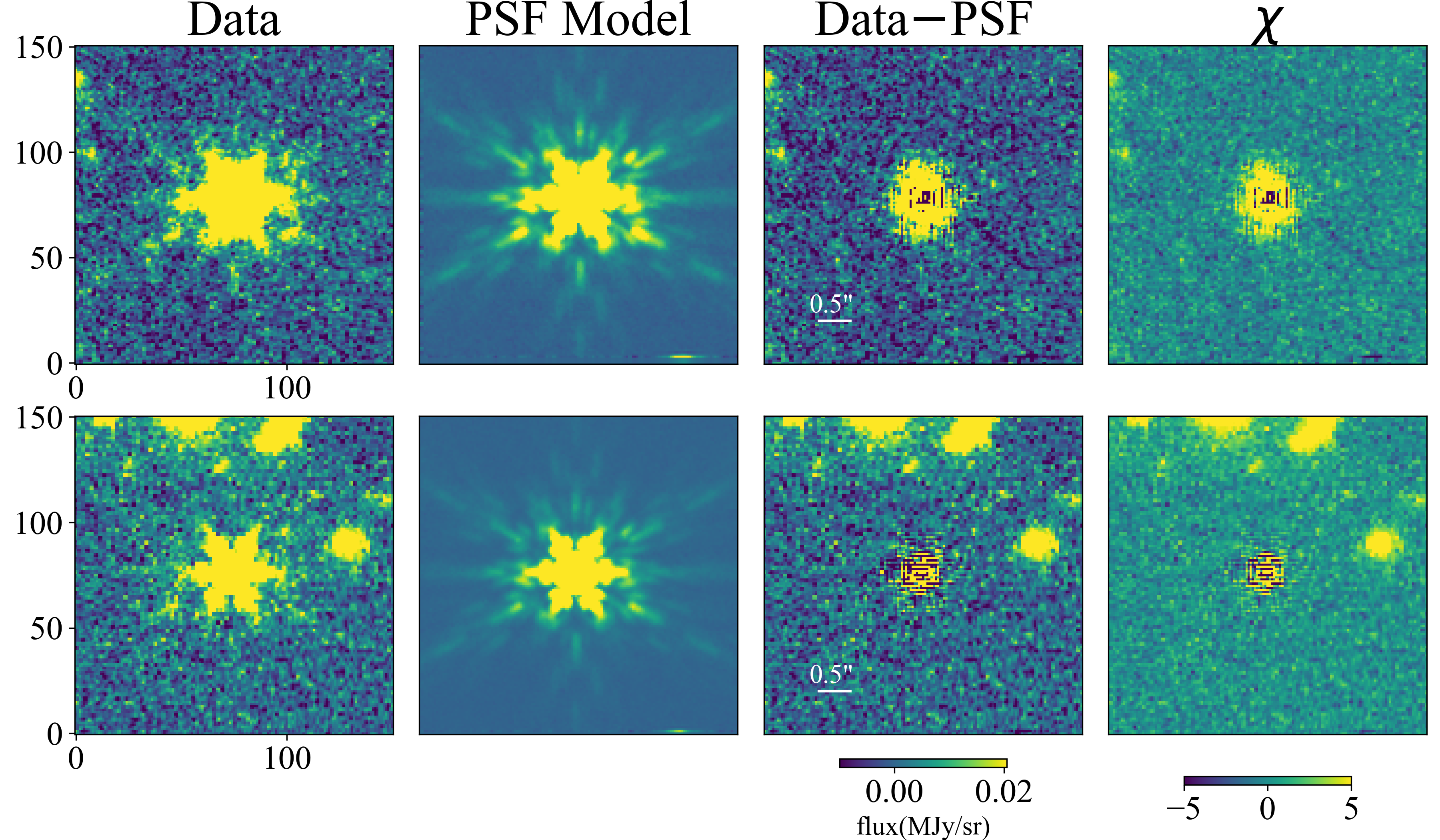} 
\caption{Example of subtracting a single PSF model from quasar J0218+0007 (top) and a comparison star (bottom) on the same detector. For both, we plot the original F356W images (`Data'; 150$\times$150 pixels), the best-fit PSF models (`PSF Model'), the residuals (`Data -- PSF'), and the $\chi$, which equals to (data -- model)/sqrt(variance). After subtracting a single PSF model, the quasar shows clear extended residual emission, while only a noisy core remains at the location of the star. }
\label{fig:psf_exam}
\end{figure}

Figure \ref{fig:psf_exam} is an example of a single PSF subtraction in F356W of an ASPIRE quasar, J0218+0007 at $z=6.7700$, compared to the same single PSF subtraction process applied to a star in the same field. We can clearly see extended residual flux in the quasar image after PSF subtraction, while the star only contains a PSF component and the residual is noise within the PSF core with a radius $\sim$ 0.2$''$. This comparison demonstrates the effectiveness of our PSF modeling and the detection of extended emission. 

\begin{figure*}%f2
\centering 
\epsscale{1.0}
\includegraphics[trim=35 0 35 0, clip, width=1.0\textwidth]{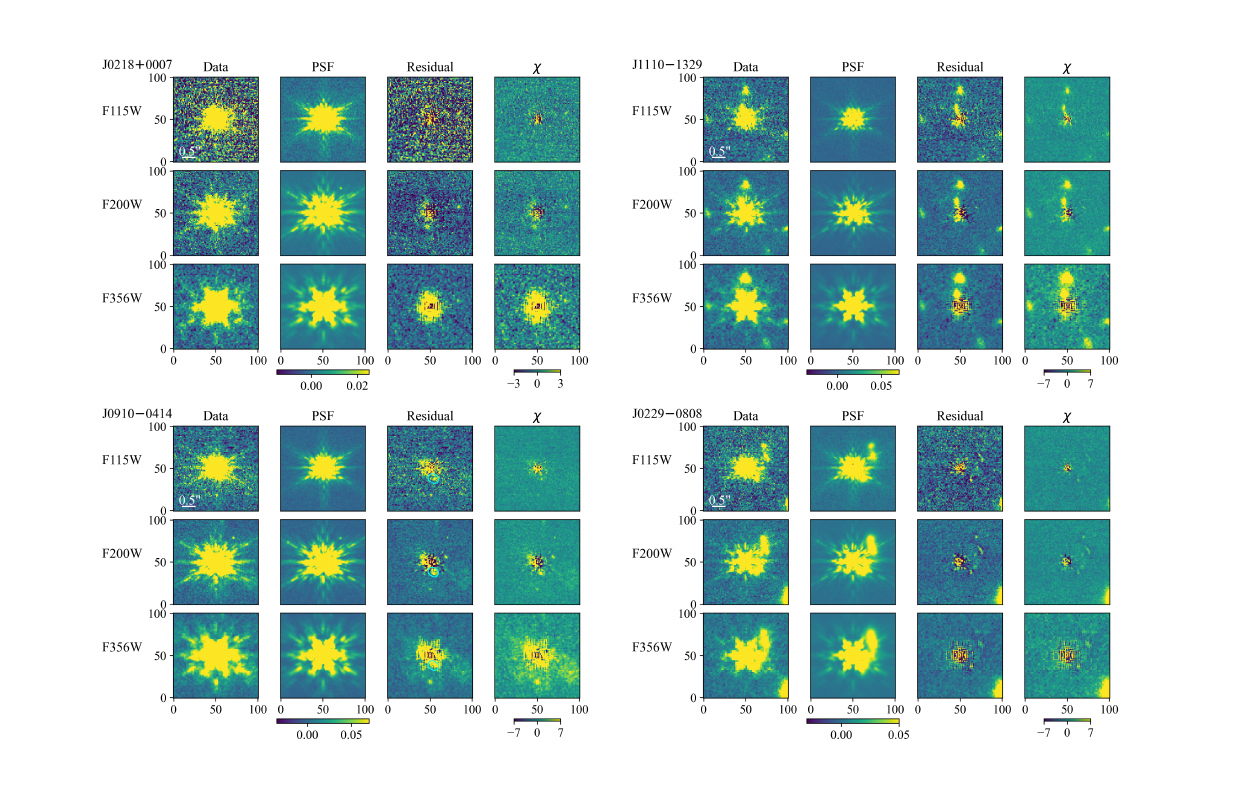} 
\caption{Examples of single PSF subtraction in all three bands, F115W, F200W, and F356W. The images are 100$\times$100 pixels in size. Colorbars for the data, PSF, and residual images show flux in units of MJy/sr. The four examples, J0218+0007, J1110--1329, J0910--04140, and J0229--0808 reflect the cases of host detection, close companion galaxies, extreme extended emission, and non-detection of a host. J0218 is the same object shown in Fig.\,\ref{fig:psf_exam}, and here we include its images in F115W and F200W. J1110's companion galaxies are confirmed via [\oiii] and [\cii] lines. J0910 reveals a host galaxy, close companions (identified by [\cii]), and extremely extended structures. Nearby bright sources appearing in the J0229 images are considered to be foreground objects and are subtracted along with PSF subtraction. More details on these systems and all other objects are provided in Appendix A. These examples also highlight the need of single PSF subtraction to better reveal the surrounding small-scale environments before applying a joint-fit. }
\label{fig:singlePSF_exam}
\end{figure*}

Figure \ref{fig:singlePSF_exam} presents a single PSF subtraction of four quasars with different types of residuals, in all three bands. Quasar J0229--0808 represents the case of no detection of extended residuals, revealing no or very weak extended emission outside the PSF core region. This is also confirmed by a PSF-host joint fit. There are several nearby bright sources around J0229. Given their brightness and no detection of [\oiii] in the WFSS data, we consider them as foreground objects. They were modeled and subtracted together with the PSF component. Quasar J0218+0007 is the quasar shown in Figure \ref{fig:psf_exam}. The extended emission is clearly observed in the F356W residual, while F200W and F115W images only show weak or no residuals. Quasar J1110--1329 shows an example of close companion galaxies. The two bright companion galaxies (located above the quasar), identified through both [\oiii] and [\cii] emission lines from the WFSS data and ALMA data, are distinctly visible in all three band images. More details of this system will be discussed in Sec. 6.1. The images of quasar J0910--0414 highlight extremely extended diffuse emission in addition to its host galaxy. The structure extends to $\sim$ 8.6 kpc, which has not been seen in other high-redshift quasars. More details can be found in Sec. 3.2. 
In F356W residual images, we can see grid-like patterns in the central PSF core regions, which are the result of the combination of the poor sub-pixel sampling and the resampling during Stage 3 for matching the pixel size of images in the SW. Such patterns are not seen in the F115W and F200W images. All single PSF subtraction images of other quasars are presented in Appendix A.

\subsection{Quasar--Host Decomposition}
\begin{figure*}%f3
\centering 
\epsscale{1.0}
\includegraphics[trim=20 0 0 20, clip, width=1.02\textwidth]{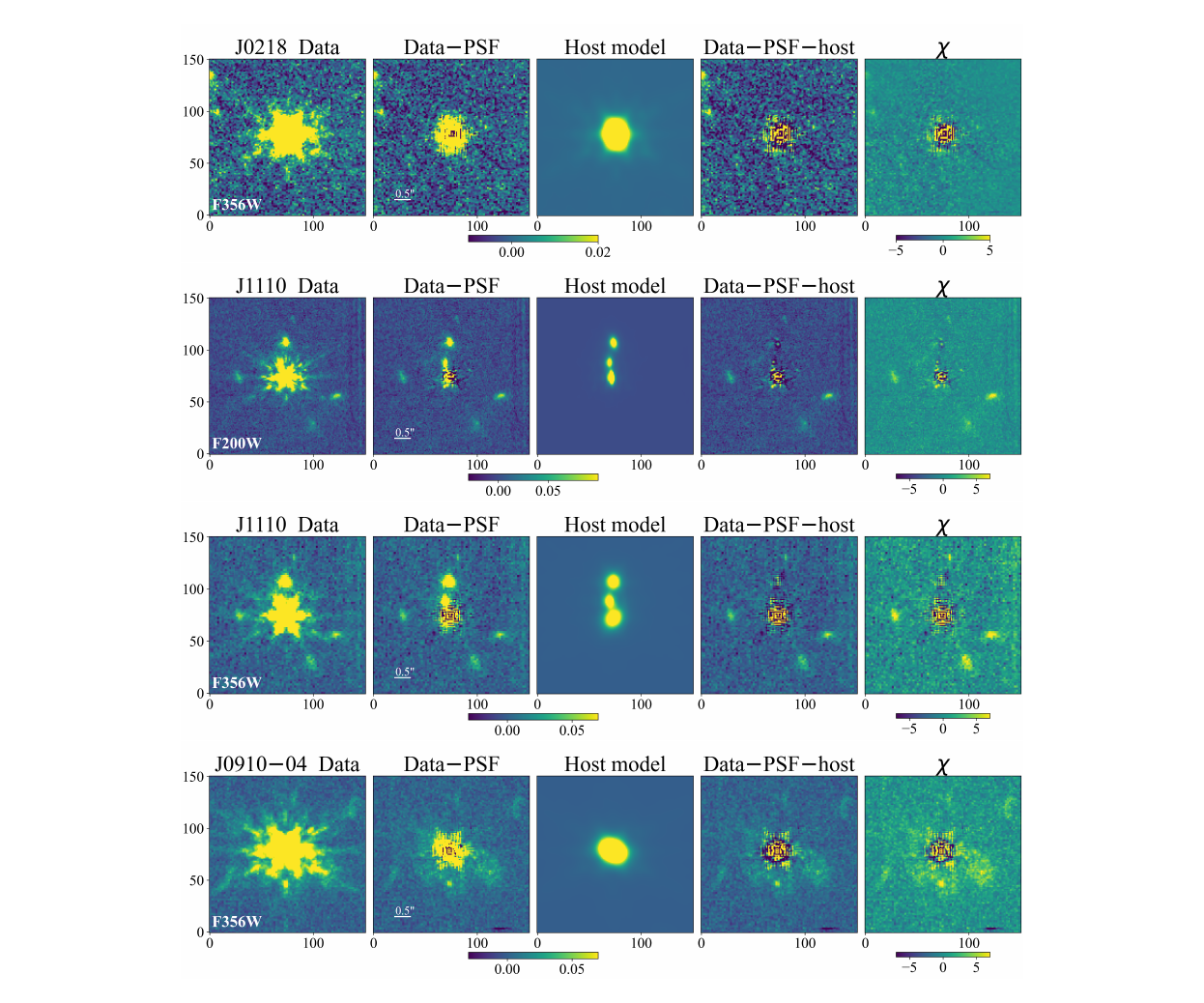} 
\caption{Examples of joint fits of quasars J0218+0007, J1110--1329, and J0910--0414, which show residuals in Fig \ref{fig:singlePSF_exam}. A model including a PSF component for the AGN plus an exponential profile for the host galaxy is applied. J1110 has detections of its host galaxy and companions in both F200W (the second row) and F356W (the third row). During the joint fit, J0910's host galaxy can be well modeled by a S\'ersic component, while the surrounding extended structure is complex and cannot be fitted. Detailed analysis of the extended emission and this system will be presented in a subsequent paper (J. Yang et al. in prep). The joint fits of all other quasars that have host galaxy detections are presented in Appendix A.}
\label{fig:jointfit}
\end{figure*}

After the single PSF subtraction test, we perform a joint fit by including a host galaxy component. We mask all companions based on the residual images from the single PSF subtraction, if the companion detected in the image had also been spectroscopically confirmed by [\oiii] or  [\cii]. For some bright well-detected companions (e.g., J1110; Fig.\,\ref{fig:jointfit} and see Sec 3.2), we also fit them together with the host galaxy. A few objects have bright nearby sources that may be foreground contaminants or companion candidates. We mask them or fit them together, depending on their distance to the quasars and brightness (see details in Appendix A). We use an exponential profile (i.e., a S\'ersic profile with $n=1$) for the potential host galaxy. All other parameters are free, including the intensities of the PSF and the host galaxy, centroids of the PSF and the host galaxy, host galaxy effective radius, ellipticity, and position angle. We assign flat priors to these free parameters. We also perform test fits by allowing the Sérsic index $n$ to vary freely, as well as test fits with $n$ fixed to integer values from 1 to 6 (i.e., $n$=1,2,3,4,5,6). Only in a few cases did the free-$n$ fits get convergent result, and these tests do not provide any improvement compared to the fits with a fixed $n=1$. Most of the $z\gtrsim 6$ quasar hosts that have been detected so far are well modeled with a $n=1$ profile in F356W \citep{Yue24, Ding25}. The choice of the S\'ersic index $n$ has also been discussed in previous studies \citep{Ding23,Yue24}, which similarly concluded that adopting a fixed $n=1$ is sufficient for imaging data that have comparable quality to our program.
Therefore, we adopt the fits with a fixed $n=1$ for all quasars. Future deep imaging follow-up observations will allow us to better constrain $n$. 

We again start each joint fit with the F356W images, although the pixel size and PSF sampling are not optimal in this band, as discussed above. We expect a higher detection rate in F356W, which is confirmed by our results (See Sec.\,4.1). For objects that are contaminated by very bright foreground galaxies or high local sky background (e.g., J0224, J0229, J0706, and J2132), we first fit and subtracted the nearby sources and local background (if applicable). 
We use the same MCMC-based method for the AGN-host decomposition, and all uncertainties are calculated based on the 16\% and 84\% values of the distribution obtained from the MCMC fit. 

We define a host galaxy as detected when the joint fit yields a S\'ersic component satisfying all three criteria: 1) a $> 2\sigma$ detection (i.e., magnitude error $< 1.0857/2.0)$; 2) an effective radius larger than 3 pixels with a pixel size of 0.031$''$, motivated by the PSF FWHM in F356W (i.e., 0.114$''$) and the 50\% encircled-energy radius of F356W PSF (0.073$''$); and 3) an ellipticity between 0 and 0.9, although we do not expect to see highly edge-on (e.g., $e \gtrsim 0.7$) host galaxy of a UV-luminous quasar, based on the AGN unified model. During the joint fit step, we also test various PSF models generated using PSF stars from different observation date ranges (e.g., 30 days, 100 days, 300 days, or no restriction) and distances (e.g., 1000, 1500, 2000, or 2500 pixels) from the quasar. We then adopt the fit with the best $\chi^{2}$ as the final best fit.

After the joint fitting in F356W, we move onto the images in F200W and F115W. We first perform a joint fit following the same procedure as used for F356W images. An effective radius limit of 2 (1.5) pixels is used in F200W (F115W). None of the quasars that do not have host detection in F356W have hosts detected in F200W and F115W, as expected. Among quasars with host galaxy detection in F356W, only three have hosts detected in F200W, and one has a detection in F115W. 
All others have non-detection of hosts in F200W and F115W. Although some of them have companions or nearby clumps detected, or show residuals tentatively in the single-PSF-subtracted images, the joint fit does not produce any $>2 \sigma$ detection. For this case, we estimate the upper flux limit for each quasar in two ways and adopt the higher value as the final upper limit. The first method is applying a joint fit in F200W or F115W using a host component with fixed host morphology parameters based on the best-fit result in the F356W image. The other estimation is from aperture photometry (0$\farcs$15 radius) of the residual after single-PSF subtraction. We summarize all magnitudes and upper limits of all host galaxies in Table \ref{tab:tab2}. The effective radii in Table \ref{tab:tab2} are based on the best-fit S\'ersic components in F356W (i.e., S\'ersic effective radius along the semi-major axis). We provide detailed notes on individual objects in Appendix A.

%A few objects do not have significant residuals, but an unresolved or marginally resolved host component can result in lower $\chi^{2}$. This is caused by the under sampled PSF core. Our F356W imaging observations are from the direct image and out-of-field image, and thus they only have three positions, sampling only one sub-pixel position. This is also why the PSF subtracted F356W images show grid pattern in the central region, after resampling to math the pixel size of images in the SW. 

\begin{deluxetable*}{llllllllclll}
\setlength{\tabcolsep}{2pt}
\tabletypesize{\scriptsize}
\tablecaption{ASPIRE Quasar Host Galaxy and BH Properties}
\tablehead{
  \colhead{Name\tablenotemark{a}} &
  \colhead{Detection} &
  \colhead{$m_{\rm 115, host}$} &
  \colhead{$m_{\rm 200, host}$} &
  \colhead{$m_{\rm 356, host}$} &
  \colhead{$\rm R_{e,F356W}$} &
  \colhead{Host-to-total} &
  \colhead{log($M_{\rm *}/M\odot)$} &
  \colhead{log($M_{\rm BH, H\beta}/M\odot)$}&
  \colhead{$\rm Ref_{H\beta}$} &
  \colhead{log($M_{\rm BH, MgII}/M\odot)$}&
  \colhead{$\rm Ref_{MgII}$} \
  }
  \startdata
J0109$-$3047 & Host & 25.12 & 23.8 & 23.79$_{-0.43}^{+0.62}$ &0.56$_{-0.09}^{+0.12}$ & 5.30$_{-1.86}^{+2.87}$ & 10.08$_{-1.48}^{+0.62}$ & 8.78$_{-0.04}^{+0.03}$ & Y23 & 1.11$^{+0.40}_{-0.36}$ & F22 \\
J0218+0007 & Host & 24.05 & 25.21 & 22.96$_{-0.19}^{+0.20}$ & 0.82$_{-0.11}^{+0.04}$ & 13.18$_{-2.52}^{+3.11}$ & 11.14$_{-0.38}^{+0.38}$ &8.79$_{-0.04}^{+0.03}$ & Y23 & 0.61$^{+0.07}_{-0.07}$ & Y21\\
J0224$-$4711 & Host, Comp. &  21.92 & 23.12 & 21.81$_{-0.10}^{+0.10}$ &0.70$_{-0.01}^{+0.01}$ & 7.87$_{-0.82}^{+0.92}$ & 11.19$_{-0.34}^{+0.39}$ & 9.33$_{-0.02}^{+0.02}$ & Y23 & 1.30$^{+0.18}_{-0.18}$ & W21\\
J0226+0302 & Host, Comp. &  22.46  & 22.88 &  23.85$_{-0.33}^{+0.37}$ &0.55$_{-0.08}^{+0.09}$ & 2.13$_{-0.6}^{+0.84}$ & 10.31$_{-0.51}^{+0.53}$ & 9.02$_{-0.04}^{+0.04}$ & Y23 & 2.20$^{+0.39}_{-0.39}$ & W21\\
J0229$-$0808 & Clean & -- & -- & -- & -- & -- & 9.86 & 8.32$_{-0.03}^{+0.03}$ & -- & -- \\
J0244$-$5008 & Clean & -- & -- & -- & -- &--  & 10.21 & 8.94$_{-0.05}^{+0.05}$ & Y23 & 1.15$^{+0.39}_{-0.39}$ & R19 \\
J0305$-$3150 & Host, Comp. &  23.98 & 24.19 &  $23.82_{-0.30}^{+0.33}$ &0.54$_{-0.06}^{+0.09}$ & 5.50$_{-1.48}^{+2.02}$ & 10.31$_{-0.43}^{+0.56}$ & 8.81$_{-0.11}^{+0.09}$ & Y23 & 0.70$^{+0.38}_{-0.38}$ & W21\\
J0430$-$1445 & Host &  25.04  & 24.42 & $23.49_{-0.13}^{+0.12}$ &1.09$_{-0.03}^{+0.02}$ & 3.63$_{-0.5}^{+0.58}$& 10.65$_{-0.33}^{+0.45}$ & 9.30$_{-0.04}^{+0.03}$ & -- & -- & -- \\
J0525$-$2406 & Clean, Comp. & -- & -- & -- &-- & -- & 9.85 & 8.50$_{-0.08}^{+0.07}$ & -- & 8.46$_{-0.06}^{+0.06}$ & Y21 \\
J0706+2921\tablenotemark{b} & Host &  $23.33_{-0.33}^{+0.41}$& $22.60_{-0.40}^{+0.40}$ & $21.89_{-0.38}^{+0.32}$&0.57$_{-0.02}^{+0.02}$ & 8.71$_{-2.68}^{+3.88}$ & 11.06$_{-0.37}^{+0.34}$ & 9.29$_{-0.02}^{+0.02}$ & -- & 9.32$_{-0.03}^{+0.03}$ & Y21 \\
J0910+1656 & Clean & -- & -- & --  & -- &-- & 9.92 & 8.72$_{-0.04}^{+0.04}$ & -- & 8.61$_{-0.03}^{+0.03}$ & Y21 \\
J0910$-$0414 & Host, Comp. &  23.31& 24.16 & 22.30$_{-0.15}^{+0.15}$ &1.00$_{-0.02}^{+0.01}$ & 8.09$_{-1.24}^{+1.46}$ & 11.26$_{-0.36}^{+0.37}$ & 9.61$_{-0.22}^{+0.15}$ & -- & 9.56$_{-0.08}^{+0.07}$ & Y21 \\
J0921+0007 & Clean & -- & -- & -- &-- &-- & 9.98 &  8.32$_{-0.06}^{+0.05}$ & -- &8.41$_{-0.02}^{+0.02}$ & Y21 \\
J0923+0402 & Clean & -- & -- & -- & -- & -- & 10.41 & 9.19$_{-0.03}^{+0.03}$ & -- & 9.25$_{-0.01}^{+0.01}$ & Y21 \\
J0923+0753 & Host &  24.36 & 25.12 & $23.80_{-0.34}^{+0.52}$ &0.84$_{-0.16}^{+0.04}$ & 6.49$_{-1.96}^{+2.8}$& 10.23$_{-0.79}^{+0.6}$ & 8.44$_{-0.02}^{+0.02}$ & -- & 8.69$_{-0.16}^{+0.12}$ & Y21 \\
J1048$-$0109 & Clean & -- & -- & -- & -- & -- & 9.96 & 8.88$_{-0.04}^{+0.04}$ & -- & 9.36$_{-0.13}^{+0.10}$ & F22\\
J1058+2930 & Clean & -- & -- & -- & -- & -- & 9.92 & 8.66$_{-0.03}^{+0.03}$ & -- & 8.73$_{-0.02}^{+0.02}$ & Y21\\
J1104+2134 & Host &  23.98 & $23.65_{-1.02}^{+0.61}$ & $22.44_{-0.25}^{+0.27}$ &0.59$_{-0.01}^{+0.05}$ & 12.36$_{-2.81}^{+3.64}$& 11.03$_{-0.45}^{+0.46}$ & 9.30$_{-0.05}^{+0.04}$ & -- & 9.23$_{-0.04}^{+0.04}$ & Y21\\
J1110$-$1329 & Host, Comp. &  23.46& $24.54_{-0.18}^{+0.17}$ & $24.05_{-0.1}^{+0.1}$ &1.07$_{-0.02}^{+0.02}$ & 3.60$_{-0.44}^{+0.5}$& 9.96$_{-0.2}^{+0.18}$ & 8.52$_{-0.03}^{+0.03}$ & -- & 8.48$_{-0.18}^{+0.12}$ & M17\\
J1129+1846 & Clean & -- & -- & -- & -- & -- & 9.89 & 8.64$_{-0.12}^{+0.09}$ & -- & -- & -- \\
J1526$-$2050 & Host, Comp. &  23.75 & 23.47 & $22.96_{-0.29}^{+0.35}$ &0.58$_{-0.01}^{+0.06}$ & 4.09$_{-1.02}^{+1.35}$ & 10.64$_{-0.42}^{+0.48}$ & 9.46$_{-0.24}^{+0.15}$ & -- & 9.61$_{-0.01}^{+0.01}$ & F22 \\
J2002$-$3013 & Host &  22.53 & 23.79&  $23.00_{-0.15}^{+0.15}$&0.98$_{-0.03}^{+0.01}$ & 5.25$_{-0.8}^{+0.95}$ & 10.72$_{-0.36}^{+0.54}$ & 8.92$_{-0.02}^{+0.02}$ & Y23 & 1.62$^{+0.27}_{-0.27}$ & Y21\\
J2102$-$1458 & Clean & -- & -- & --  & -- & -- & 10.03 & 8.40$_{-0.14}^{+0.11}$ & -- & 8.87$_{-0.07}^{+0.06}$ & Y21\\
J2132+1217 & Host, Comp. &  23.34 & 23.73 &$22.63_{-0.52}^{+0.64}$ &1.00$_{-0.34}^{+0.02}$ & 4.06$_{-1.59}^{+2.61}$& 10.33$_{-1.81}^{+0.76}$ & 9.18$_{-0.02}^{+0.02}$ & -- & 9.05$_{-0.06}^{+0.05}$ & F22 \\
J2232+2930 & Host &  24.51 & 24.73 & $23.22_{-0.10}^{+0.10}$ & 0.77$_{-0.01}^{+0.01}$ & 6.73$_{-0.81}^{+0.93}$ & 10.83$_{-0.34}^{+0.42}$ & 9.29$_{-0.03}^{+0.03}$ & Y23 & 3.06$^{+0.36}_{-0.36}$ & Y21  \\
\enddata
\tablenotetext{a}{(1) Quasar name. (2) The detection types of host galaxy, with ``Host" for detection, ``Clean" for non-detection, and ``Comp." for detection of companions that are spectroscopically identified. (3)-(5) Magnitudes of host galaxy in the F115W, F200W, and F356W. Magnitudes in F115W and F200W bands without errors mean upper limits of flux. (6) Effect radius of host galaxy measured using F356W image, in unit of kpc. (7) Host to the total quasar flux ratio (percentage) in F356W. (8) Stellar mass measured in this work. We also provide upper limits for the ``Clean" objects, as estimated in Sec 5.2. (9) and (10) H$\beta$-based BH mass measurements and references if applicable. Y23: \cite{Yang23b}. (11) and (12) \mgii-based BH mass measurements and references, with F22: \cite{Farina22}, M17: \cite{Mazzucchelli17a}, R19: \cite{Reed19}, Y21: \cite{Yang21}, and W21: \cite{Wang21b}.}
\tablenotetext{b}{The fits of J0706 is affected by the background issue as detailed in the Sec 3.2. }
 \label{tab:tab2}
\end{deluxetable*}

%Figure 1. PSF subtraction for J0218 plus PSF subtraction of a star in the same detector. PSF lib + OPD corrected.\\
%Figure 2. Gallery of all quasars' F356W single PSF subtracted images. show the residuals\\ %do we need this?
%Figure 2. single PSF subtraction in F115W, F200W, and F356W of J0218, J1110, J0229 as examples. others in appendix\\
%Figure 3. examples of joint fit J0218, J1110, J0910m04 one for each class, host, companion, extreme extended. others in appendix?\\
%Figure 4. galaxy properties? compactness, Re; also Re vs [CII] emission region size? (using the low-res results first);\\
 %also plot different type of hosts in the [CII] size vs [CII] flux figure, or continuum vs [CII] size, like Fig 4 in Venemans+2020. \\
% also, host types in the $M\rm_{BH}$ vs L plot; \\
% host galaxy types and [\oiii] outflows?\\
%Figure 5. SED fitting examples, others in appendix.\\ 
%Figure 6. $M_{BH}$ vs $M_{*}$, observed\\
%Figure 7. $M_{BH}$ vs $M_{*}$, bias corrected. \\
%Figure 8. host-to-total ratio, as a function of M1450, BHmass?

%\begin{figure*}%f3
%\centering 
%\epsscale{1.0}
%\includegraphics[trim=20 0 0 20, clip, width=1.02\textwidth]{Fig3_01.pdf} 
%\caption{Examples of joint fit. A model including a PSF component plus an exponential profile is applied. J0218, J1110. Others are presented in the Appendix. }
%\label{fig:joingfit}
%\end{figure*}
%
%%\addtocounter{figure}{-1}
%\begin{figure*}%f3
%\centering 
%\epsscale{1.0}
%\includegraphics[trim=20 0 0 20, clip, width=1.02\textwidth]{Fig3_02.pdf} 
%\caption{continued}
%\label{fig:joingfit}
%\end{figure*}

\section{Host Galaxies of $z>6.5$ Luminous Quasars} \label{sec:host}
In this section, we report the host galaxy detection results for the ASPIRE quasar sample and present analysis of the host galaxy properties as well as connections to the quasar properties. We will compare these host galaxies with JWST observations of other high-redshift quasar samples. We will also compare the host galaxy properties in the rest-frame optical (JWST) and far-infrared (ALMA), taking advantage of the multi-wavelength dataset. 

\begin{figure}%f
\centering 
\epsscale{1.0}
\includegraphics[trim=0 0 0 0, clip, width=0.45\textwidth]{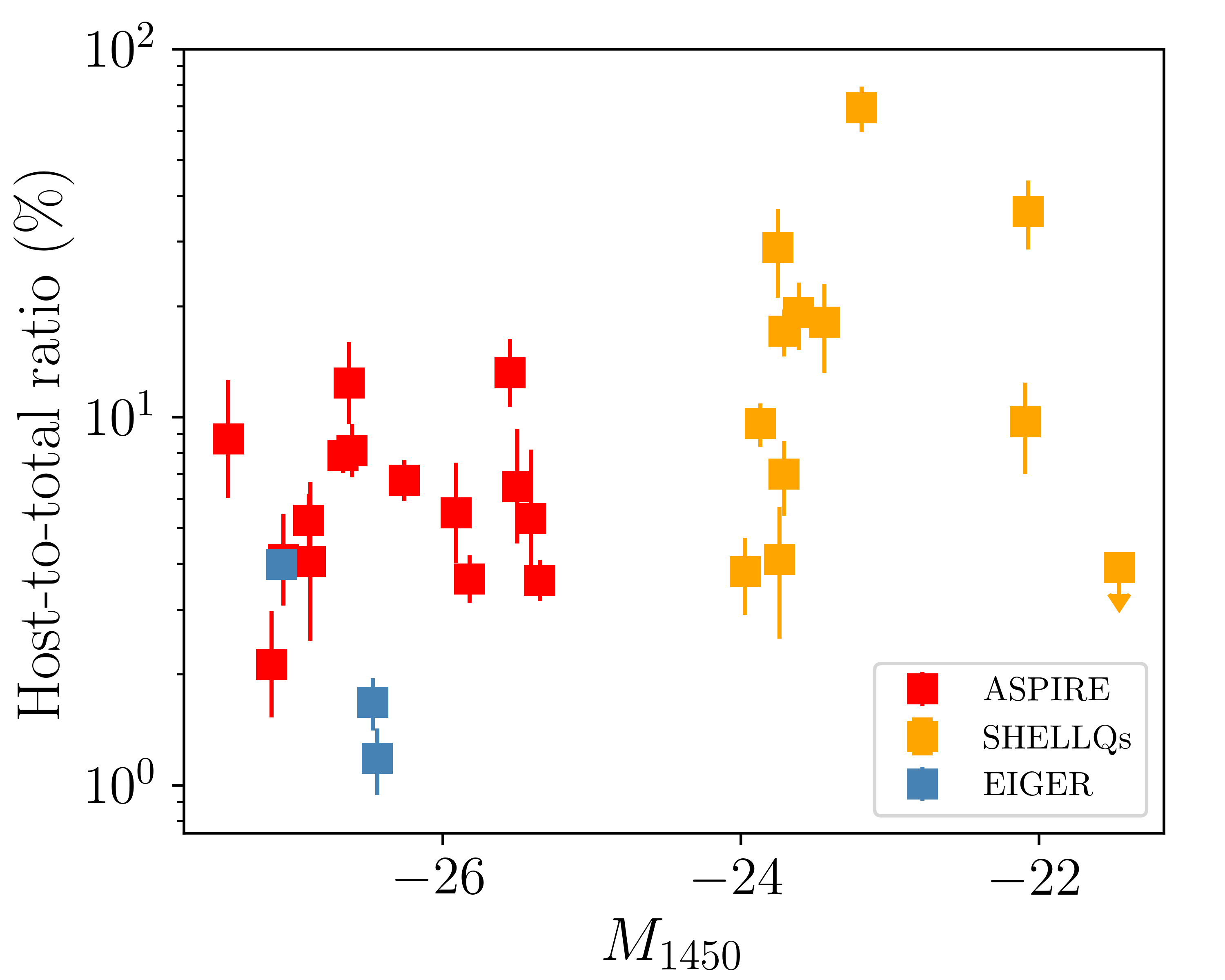} 
\caption{The host galaxy to total flux ratio in F356W vs quasar $M_{1450}$ of ASPIRE quasars, compared with the luminous $z \sim 6$ quasars in the EIGER sample \citep{Yue24} and the UV-faint $z \sim 6$ quasars from the SHELLQs sample \citep{Ding25}. The luminous quasars from ASPIRE and EIGER samples on average have lower host-to-total ratio, while UV-faint SHELLQs quasars have relatively brighter host galaxies. The EIGER sample reaches fainter host galaxies because its exposure times are four times longer than those of the ASPIRE program.}
\label{fig:hostratio}
\end{figure}

\subsection{The Host Galaxy Sample}  
After the joint fits, in the ASPIRE sample, there are 15 (13) host galaxies detected with $>2 (3) \sigma$ significance in F356W, resulting in a detection rate of 60\%(52\%). This is consistent with the detection rate reported for the six EIGER UV-luminous ($M_{\rm 1450} \sim -26.5$ to $-29$) $z \sim 6$ quasars \citep[3/6;][]{Yue24} and is lower than the rate (11/12) found for UV-faint ($M_{\rm 1450} \sim -21.5$ to $-24$) SHELLQs quasars \citep{Ding25}. The ASPIRE quasars span $M_{\rm 1450} \sim -25$ to $-27.5$. Overall, UV-luminous quasars have a lower detection rate than UV-faint quasars. This can be due to several reasons, for example, the image depth, PSF sampling, decomposition method, and potential intrinsic physical reasons. So far we do not have enough information to determine the dominant reason, but the following comparisons of quasar and host galaxy properties may reveal clues. 

We divide the ASPIRE sample into three subclasses based on their host galaxy detection: 1) ``Host", quasars with a host galaxy detection at least in F356W, 2) ``Clean", no host galaxy detected at $>2 \sigma$ significance, and 3) ``Comp", companions identified by either [\oiii] or [\cii] lines within 10 kpc from the quasar. A few of ``Clean" systems show weak extended residuals after the single-PSF subtraction. However, the host components yielded from the joint fits either are below 2$\sigma$ detections or have $R_{\rm e}$ smaller than the detection threshold. Their host galaxy can be either too faint or too compact to be detected with the current F356W observations. For the ``Comp" subclass, we only count spectroscopically identified companions. In fact, around most of these quasars, there are nearby (within 10 kpc) sources that can be considered as candidate companions. The companions included in the ``Comp" subclass represent the brightest ones that have strong emission lines, either [\oiii] or [\cii].  
In total, eight systems in the ASPIRE sample have spectroscopically identified close companions. Seven of them have host galaxy detection, while one quasar (J0525--2406) without a host galaxy detection has a bright companion galaxy. 

Table 1 summarizes the results of the decomposition of the ASPIRE quasars. 
These host galaxy fluxes are about 2\% to 13\% of the total quasar flux in F356W. We compare ASPIRE quasars with EIGER and SHELLQs quasars to cover wider ranges of quasar luminosity and BH mass. 
As shown in Fig.\,\ref{fig:hostratio}, the combined quasar sample ( ASPIRE+EIGER+SHELLQs) spans a range in $M_{\rm 1450}$ from $ \sim -21.5$ to $-29$. Fig.\,\ref{fig:hostratio} clearly shows the trend that UV-luminous quasars have lower host-to-total flux ratios. At the low host fraction end, EIGER reaches fainter host galaxies than ASPIRE, which could be due to deeper images and better PSF sampling of the EIGER imaging observations. However, for sources with higher host galaxy ratio, none of the UV-luminous quasars has a host-to-total ratio exceeding 15\%, while half of the SHELLQs quasars have been detected with host galaxy accounting for more than 15\% of the total flux, with the highest fraction being 69\%.  This can be a reason why the two luminous quasar samples (i.e., ASPIRE and EIGER) both obtain lower host detection rates than the SHELLQs sample, as the high contrast increases the difficulty of detection and imaging decomposition. %In the following sections, we will further investigate whether there is any potential physical reason for the different detection rate and host-to-total ratios in UV-luminous and faint quasar samples. 

\begin{figure}%f
\centering 
\epsscale{1.0}
\includegraphics[trim=0 0 0 0, clip, width=0.45\textwidth]{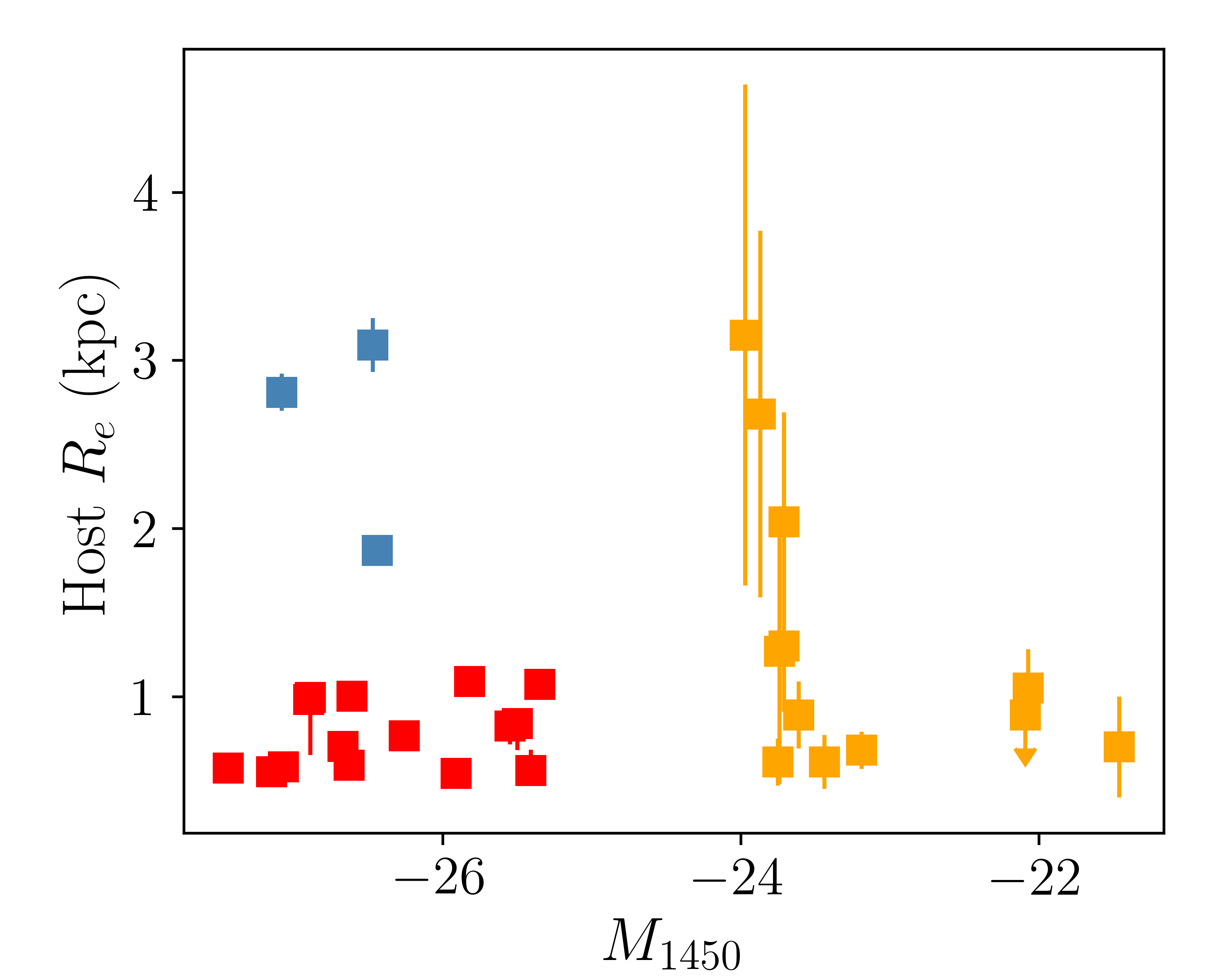} 
\includegraphics[trim=0 0 0 0, clip, width=0.45\textwidth]{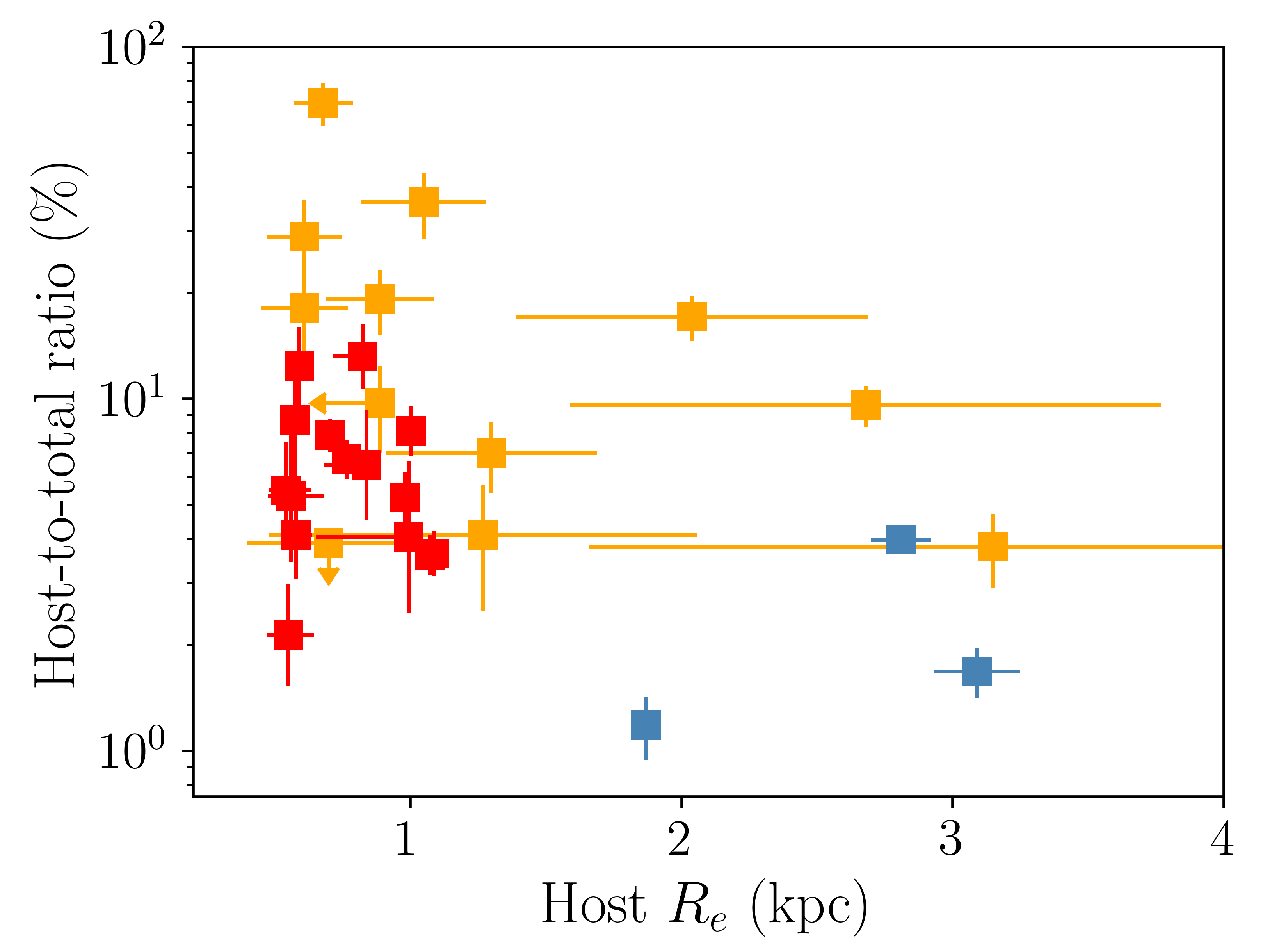} 
\caption{{\bf Upper:} The host galaxy effective radii vs $M_{1450}$ of quasars. We compare ASPIRE quasars (red) with EIGER quasars (blue) and SHELLQs quasars (orange). The symbols are the same as in Fig.\,\ref{fig:hostratio}. Overall, most of these quasars, including all ASPIRE quasars and 9 of 12 SHELLQs quasar are compact, with a radius smaller than 1.5 kpc. Three EIGER quasars have larger sizes, and three SHELLQs quasars also have host radii $\sim$ 2-3 kpc, with significantly larger uncertainties. {\bf Bottom:} The host galaxy effective radii vs host-to-total radio. Overall, there are no bright and extended host galaxies found in this $z\gtrsim 6$ sample, and the host galaxies of UV-faint quasars tend to be more extended and brighter relative to quasars.}
\label{fig:hostRe_ratio}
\end{figure}

\subsection{Host Galaxy Properties}
%In this section, we investigate the properties of these host galaxies in detail. 
%We use the combined quasar sample (i.e., the ASPIRE, EIGER, and SHELLQs) and compare their host galaxies across broad ranges of quasar properties. %In addition, we also compare the JWST observations of ASPIRE quasar host galaxies with ALMA observations, which trace the cool gas and dust emission.
In Figure \ref{fig:hostRe_ratio}, we compare the host galaxy effective radius ($R_{\rm e}$), host-to-total flux ratio, and quasar UV magnitude, $M_{\rm 1450}$, using the combined sample (i.e., the ASPIRE, EIGER, and SHELLQs). As shown, most of these high-redshift quasar host galaxies have a compact size, with $R_{\rm e} \lesssim$ 1.5 kpc, and a few of them can be more extended, up to $\sim$ 3 kpc. Host galaxies of UV-luminous quasars and UV-faint quasars span similar ranges. All fifteen ASPIRE quasars that have host detections have compact host galaxies, whereas the three EIGER quasars all have larger host sizes, although in some cases the host model may be affected by close companions. For example, quasar J1120+0641 in the EIGER sample was modeled with a host component first based on the NIRCam image \citep{Yue24}, and then part of the extended residuals was identified as a close companion \citep{Marshall25a}. In the ASPIRE sample, the host galaxies are all modeled after masking bright close companions that are identified spectroscopically. In the SHELLQs sample, three of twelve quasars have more extended host galaxies than others ($R_{\rm e} \gtrsim 2$ kpc), but at the same time they all have larger uncertainties. In addition, as shown in the bottom panel of Fig.\,\ref{fig:hostRe_ratio}, these more extended host galaxies are mostly relatively faint relative to the quasars (i.e., lower host-to-total ratios). Overall, no bright and spatially extended host galaxies are observed among these high-redshift quasars, and UV-faint quasars tend to have more extended hosts and higher host fractions than UV-luminous quasars. This may indicate that the host galaxies of UV-faint quasars are more likely to be in a relatively mature evolutionary stage. \cite{Onoue25} observed Balmer break and stellar absorption features in two SHELLQs quasars, and suggested that the hosts are seen in a post-starburst phase, implying relatively well-assembled host galaxies. Consistently, both of these two hosts have high host-to-total ratios (29\% and 36\%).

The compact host galaxies of the ASPIRE quasars may also be associated with the high occurrence of close companions on small scales (within 10 kpc), indicating a potentially high merger rate among these systems. Currently, we only have incomplete identification of close companions based on [\oiii] and [\cii] observations, and therefore can only identify companions with bright emission lines. As described above, there are also candidate faint companions around the quasars, which need deep IFU or multi-band NIRCam imaging observations for confirmation. 
About 1/3 of ASPIRE quasars have identified companions, while among the 15 with host galaxy detection, this fraction increases to 7/15. Among the ASPIRE sample, only one ``Clean" type quasar has a bright companion galaxy, while its companion is among the brightest companions in this sample, with both [\oiii] and [\cii] line detections. We will also investigate how the close companions may influence the BH--host evolution in the discussion section (Sec.\,6).    

\begin{figure}%f
\centering 
\epsscale{1.0}
\includegraphics[trim=0 0 0 0, clip, width=0.45\textwidth]{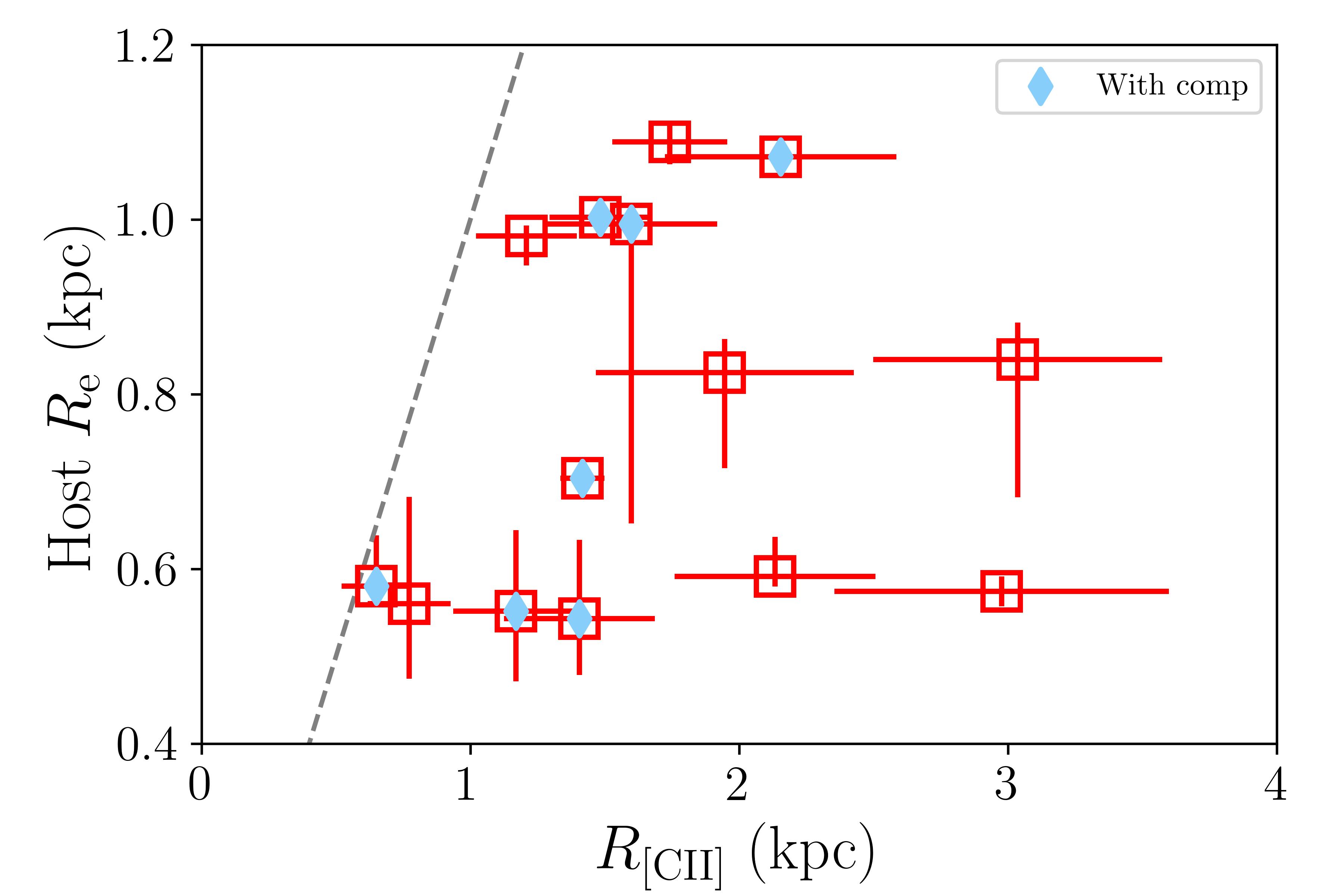}
\includegraphics[trim=0 0 0 10, clip, width=0.45\textwidth]{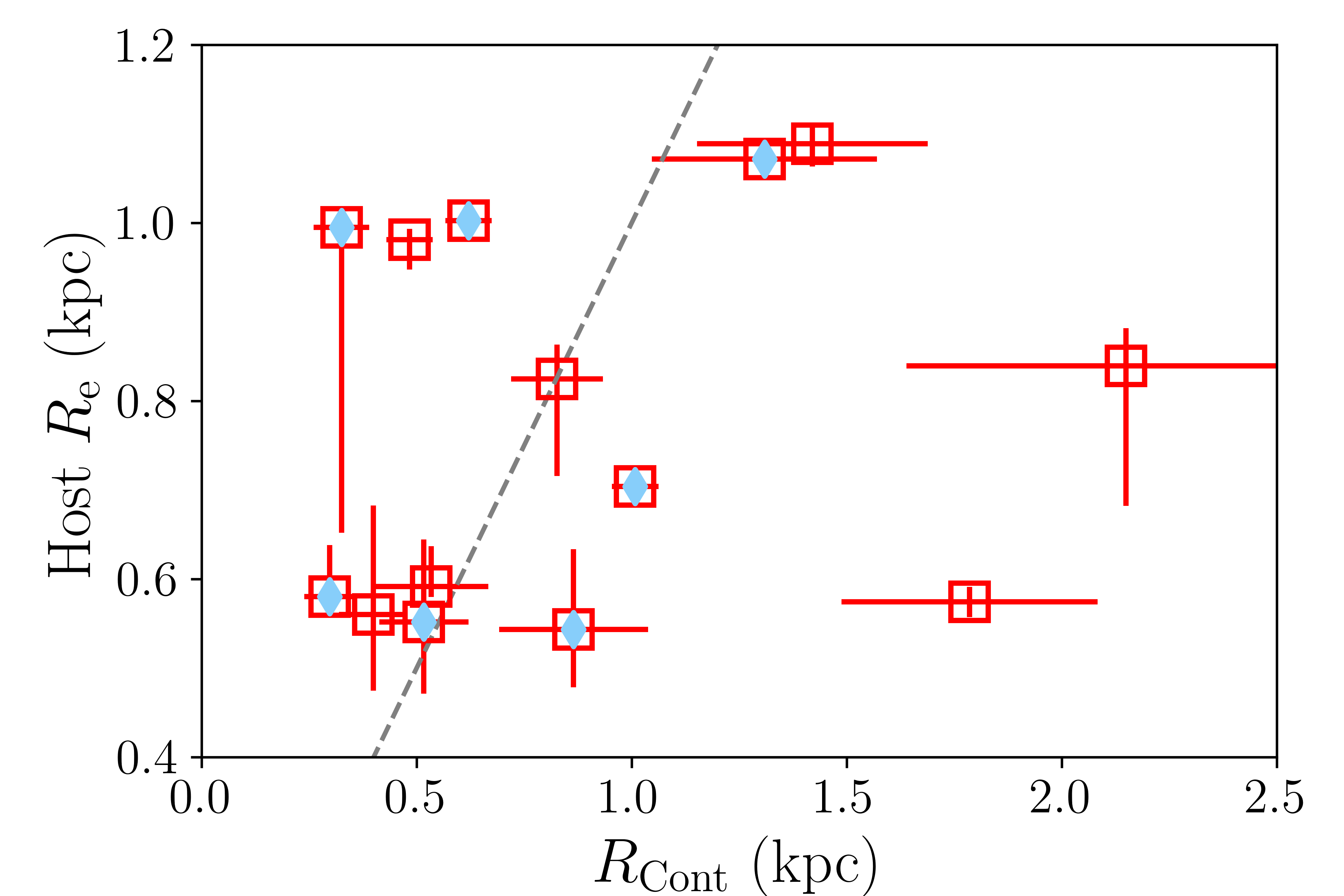}
\caption{Comparison between host galaxy effective radii $\rm R_{e}$, modeled using the JWST F356W images and the sizes of host galaxies' [\cii] emission regions (upper) and dust emission regions (bottom), derived from the ALMA observations. The dashed lines represent the one-to-one lines.}
\label{fig:almasize}
\end{figure}

We also compare the F356W sizes of ASPIRE host galaxies with measurements from ALMA observations \citep{Venemans20, Wang24b}. The NIRCam broad-band F356W images map rest-frame optical stellar emission, while the ALMA observations cover emission from host galaxy's cool gas and dust emission. For ALMA measurements, we also use the effective radii along the semi-major axis. As shown in Fig.\,\ref{fig:almasize}, the emission region sizes of the rest-frame optical emission are always much smaller than the [\cii] emission regions. At the same time, in most systems, the optical emission regions have sizes comparable to the dust continuum emission regions. This may suggest a more concentrated stellar population than gas distribution. 
However, our current JWST observations may only image the central emission and are not sufficient to reveal faint extended stellar emission. A few quasars (e.g., J0910--0414 and J1526--2050) in the ASPIRE sample show more extended emission, while follow-up is needed to better characterize the extended emission. Therefore, what we can compare here is only the central emission. Similarly, both \cite{Venemans20} and \cite{Novak20} discussed this when comparing the [\cii] and dust emission regions. They concluded that the central component of the dust continuum emission is more compact than that of the [\cii] emission, while the extended components have equivalent profiles. %Both the [\cii] and the dust continuum emission can be described by a steep component within a radius of 2 kpc and a shallower faint and extended component, detected up to $\sim$10 kpc. 

\begin{figure}%f
\centering 
\epsscale{1.0}
\includegraphics[trim=0 0 0 0, clip, width=0.45\textwidth]{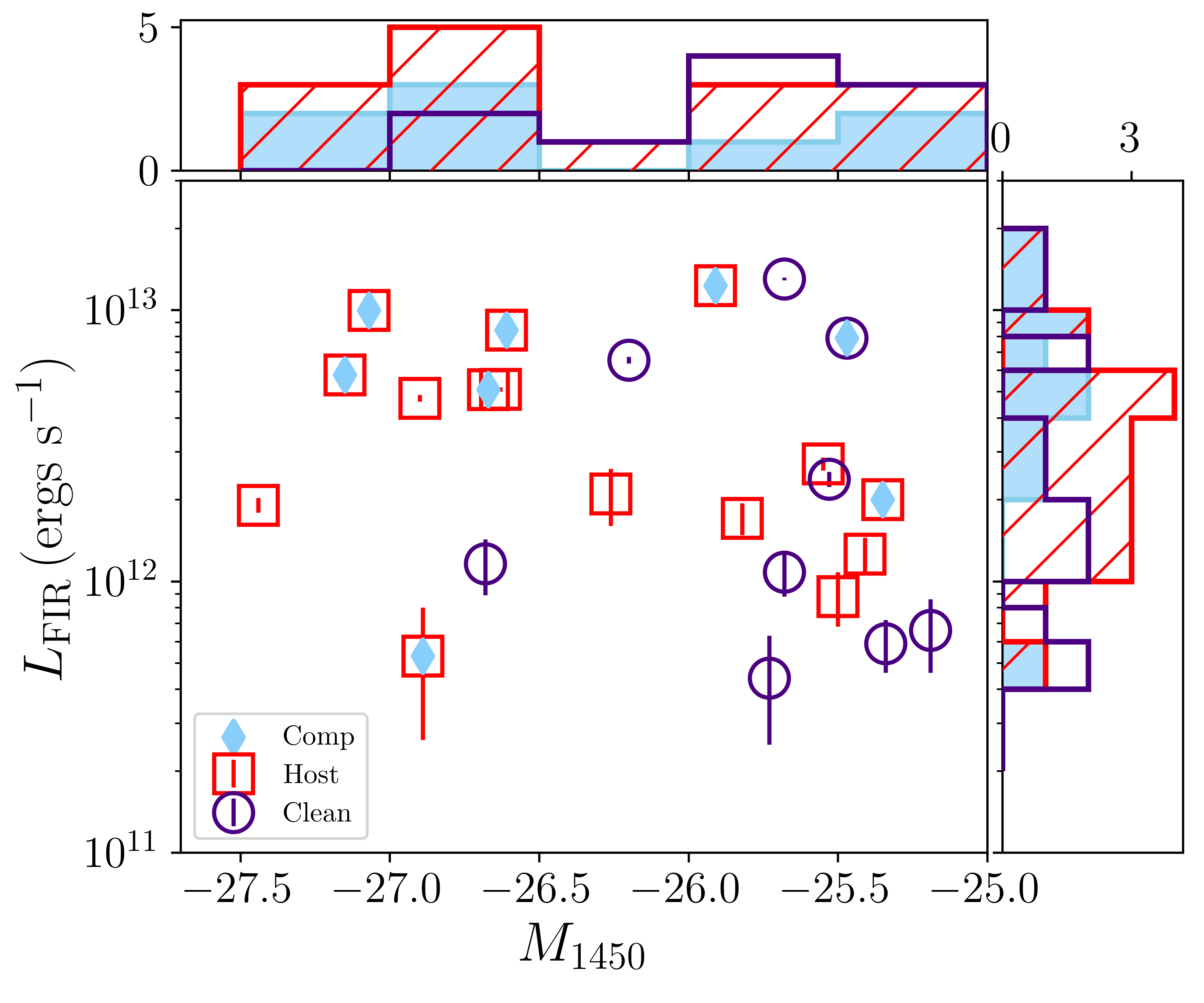} 
\caption{Quasar $M_{\rm 1450}$ versus FIR luminosity measured using ALMA observations of dust continuum emission \citep{Venemans20, Wang24b}. Quasar J0244--5008 does not have published FIR luminosity, and it is not included in this figure. Overall, systems with bright companions mostly have high FIR luminosity. }
\label{fig:M1450_FIR}
\end{figure}

In addition, we look at host galaxy far infrared (FIR) luminosity, derived from dust continuum emission \citep{Venemans20, Wang24b}, in host galaxies with different types. As shown in Figure \ref{fig:M1450_FIR}, in most cases, at a similar range of quasar UV magnitudes, quasar hosts with identified close companions tend to have high FIR luminosities. This is consistent with earlier findings that luminous infrared galaxies are commonly found to have merger-induced star formation and AGN activity (e.g., Veilleux et al. 2002; Younger et al. 2009). \cite{Marshall25b} also report that a $z=6$ quasar with ongoing merger feature has a significant FIR excess. However, the current sample is not large enough to draw a statistical conclusion. 

Furthermore, in Figure \ref{fig:M1450_FIR}, we also notice that in the ASPIRE sample more host detections 
%(9/12; one ``clean" object, J0244, without $L_{\rm FIR}$ is not plotted in this figure) 
are obtained at the bright end (e.g., $M_{\rm 1450} < -26$; 9/12) rather than for fainter objects (6/13). However, it has also been mentioned above that a high host detection rate is observed in the SHELLQs sample of UV-faint quasars ($M_{\rm 1450} < -25$). What we find in Figure \ref{fig:M1450_FIR} does not imply an inconsistency and may be caused by the detection limit of the ASPIRE observations and the quasar properties of our sample. This will be further discussed in Section 5.4. 

Overall, the JWST observations deliver the message that UV-luminous high-redshift quasars have diverse host galaxies and small-scale environments. In some cases, the residuals may not be simply fitted with one S\'ersic component, due to the frequent occurrence of close companions and extended emission. To better characterize stellar emission in these complex systems, deeper multi-wavelength imaging observations with better sub-pixel dithers are needed. At the same time, deep IFU observations are critical for identifying companions, for distinguishing between extended nebular emission and stellar continuum emission, and for gas kinematics modeling.

\section{BH -- Host Relation of High-redshift Luminous Quasars} \label{sec:BH--host}
In this section, we discuss the relation between BH mass and host galaxy stellar mass of these ASPIRE quasars, compared with other high- and low-redshift quasars and AGNs. We construct the ASPIRE BH mass sample based on JWST WFSS spectra, and at the same time we apply SED fitting to estimate host galaxy stellar mass. In addition, we investigate host galaxy types, detection rate, and BH--host mass ratio, taking into account quasar properties (e.g., UV magnitude, BH mass, and Eddington ratios). 

\subsection{The BH Mass Sample}
The BH masses are estimated using the so-called single epoch virial method, based on the broad H$\beta$ emission line, which has been thought to be the most reliable tracer (e.g., Homanyouni et al. 2020). Among the twenty-five ASPIRE quasars, eight have the H$\beta$-based BH masses published in \cite{Yang23b} as an early sample. Here, we adopt these measurements directly. We measure the BH mass of the remaining 17 quasars using the same spectral fitting procedure as in \cite{Yang23b}. Each WFSS spectrum was fitted using a model consisting of a continuum, including a power-law continuum and optical \feii\, and emission lines (i.e., H$\gamma$, \heii, H$\beta$, and [\oiii]). Uncertainties are estimated using a Monte Carlo (MC) approach. Details can be found in \citep{Yang23b}. 
More about these quasars' spectra properties and the BH sample will be presented in a subsequent paper (J. Yang et al in prep.). 

In Table \ref{tab:tab2}, we list the measurements of H$\beta$-based BH mass of the 25 quasars. For quasars that do not have previously published H$\beta$-based BH mass measurements, we also provide their \mgii-based mass measurements as a comparison. Recent works have found that measurements using these two tracers are generally consistent, with a slight trend of smaller H$\beta$-based BH mass, although the sample sizes used for this comparison are small \citep{Yang23b, Yue24} and need to be further explored with larger samples.
For quasars without previous H$\beta$-based measurements, their H$\beta$-based BH masses, on average, are $\sim$0.1 dex smaller than their \mgii-based measurements. This is consistent with the result (0.13 dex) reported in \cite {Yang23b} using eight ASPIRE quasars.

The uncertainty in the BH mass measurements reported in Table \ref{tab:tab2} only comes from the spectral fitting, but the measurements of high-redshift quasar BH mass can also suffer from other uncertainties. The systematic uncertainty of the single epoch BH mass estimator can be $\sim$ 0.3-0.4 dex \citep{Vestergaard06}. The spectral fitting procedure and the use of \feii\ templates may also affect the spectral decomposition, especially in the H$\beta$+[\oiii] region, leading to differences in width of the broad H$\beta$ line. In addition, it remains unclear whether the single-epoch virial BH mass estimator calibrated using low-redshift AGNs can be directly applied to high-redshift luminous quasars. Furthermore, an accretion rate dependence of the BH mass estimator has been suggested \citep[e.g.,][]{Du18}, and high-redshift luminous quasars have been found to have higher Eddington ratios compared to low-redshift luminosity matched samples \citep[e.g.,][]{Yang21}. This may suggest the need for a correction for high Eddington ratio if using the low-redshift BH mass estimators, which, however, has not been thoroughly investigated for $z>6$ quasars.

\subsection{Spectral Energy Distribution Fitting and Host Stellar Mass}
\begin{figure}%
\centering 
\epsscale{1.0}
\includegraphics[trim=10 0 0 0, clip, width=0.47\textwidth]{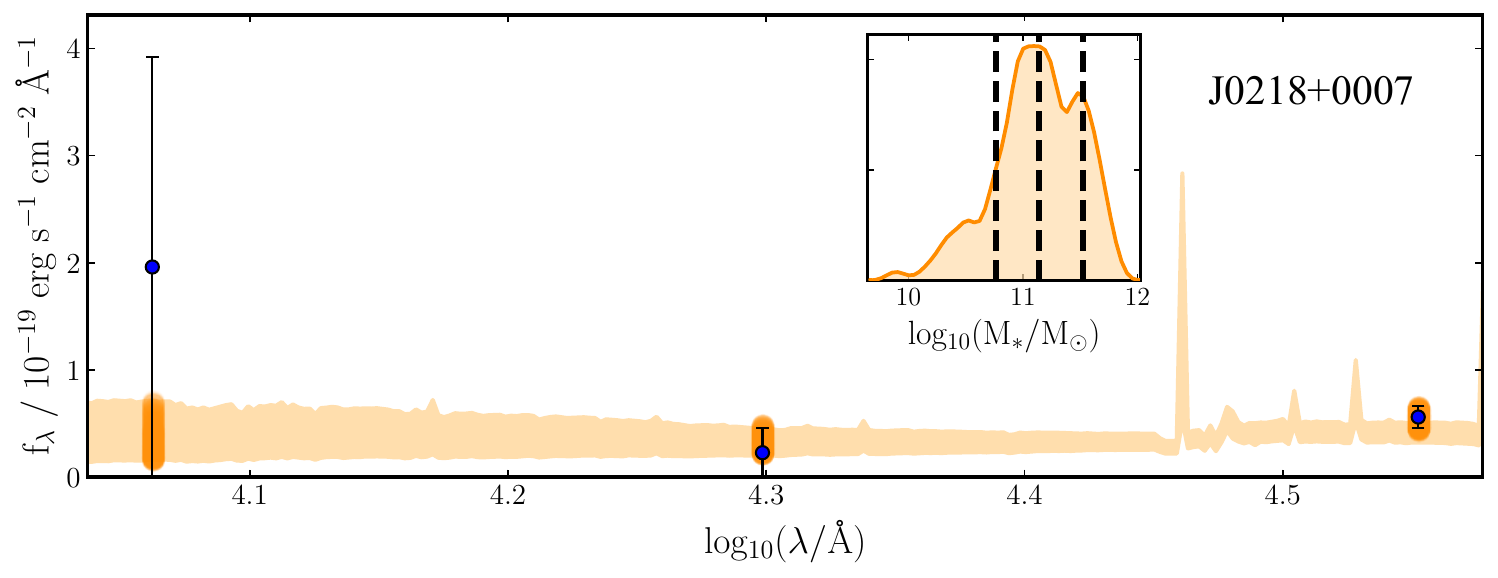} 
\caption{Example SED fit and host galaxy stellar mass distribution of quasar J0218+0007 at $z=6.77$, derived using {\tt Bagpipes}. The 16\%, 50\%, and 84\% of the stellar mass distribution are marked as dashed lines.}
\label{fig:sed}
\end{figure}

We perform a spectral energy distribution (SED) fitting based on the results of the NIRCam imaging decomposition to estimate stellar masses, $M_{*}$. We use the {\tt Bagpipes} \citep{Carnall18, Carnall19} SED fitting code, and a Kroupa initial mass function is used. We assume a delayed-$\tau$ model (i.e., SFR $\propto te^{-t/\tau}$) for the star formation history, and allow $\tau$ to vary within $[0.01, 10]$\,Gyr and $t$ to vary from 10 Myr to the age of the Universe corresponding to each quasar's redshift, which is fixed using the [\cii] redshift from the ALMA observations \citep{Venemans20,Wang24b}. 
We also assume a Calzetti dust curve \citep{Calzetti00} and a uniform prior on $A_V \in [0, 3]$. The ionization parameter $U$ is allowed to vary from log$U \in [-4, -2]$ with a uniform prior, and the ISM metallicity (tied to the stellar metallicity) is set to range from [$-2$, 0.4]$Z_{\odot}$ with a flat log$_{10}$ prior. 
The photometric data and upper limits reported in Table \ref{tab:tab2} are used for the SED fitting. Figure \ref{fig:sed} shows the SED fitting and stellar mass distribution of quasar J0218+0007's host galaxy, as an example. The best-fit SEDs and stellar mass distributions of all other 14 host galaxies are presented in the Appendix.

From the SED fitting, the 15 host galaxies have stellar masses in the range of $\sim 10^{10-11}M_{\odot}$, with a median value of $4.5\times10^{10}\,M_{\odot}$. These quasar hosts are among the most massive galaxies at this redshift. All stellar masses are reported in Table \ref{tab:tab2}. Note that the ASPIRE sample has a limitation in the photometric data points, which results in large error bars on the stellar mass measurements. The median uncertainty on stellar mass is about 0.4 dex, while the two hosts (i.e., J0109--3047 and J2132+1217) with only $\sim 2\sigma$ detections have much larger error bars. As discussed above, most of the host galaxy detections rely only on the F356W images. Only three objects have F200W detections, and two among them have relatively large photometric uncertainties. Others only have upper limits in F115W and F200W, which may be affected by contamination from close companions or nearby foreground sources, uncertainties associated with PSF modeling and subtraction, as well as the presence of bad pixels.  
However, photometry or constraints in the F200W and F115W bands (i.e., blueward of the Balmer break at $z \sim 6.5$) can significantly influence the SED fitting and the stellar mass estimates. Therefore, deep follow-up imaging observations of the rest-frame UV continuum slope and the Balmer break are needed to better constrain the host galaxy SED.

In addition, the current SED fits are based solely on broad-band imaging, which cannot robustly disentangle stellar continuum emission from strong nebular line emission (e.g., [\oiii]). Further investigation, such as constraining the [\oiii] line flux from spectroscopic data using either the narrow component in the 1D spectrum or PSF-subtracted WFSS 2D spectra, would help improve the interpretation of the stellar populations and derived galaxy properties. Follow-up NIRSpec IFU observations with spatially resolved spectroscopy would improve the line-continuum and quasar-host separations.

\begin{figure}%
\centering 
\epsscale{1.0}
\includegraphics[trim=10 0 0 0, clip, width=0.45\textwidth]{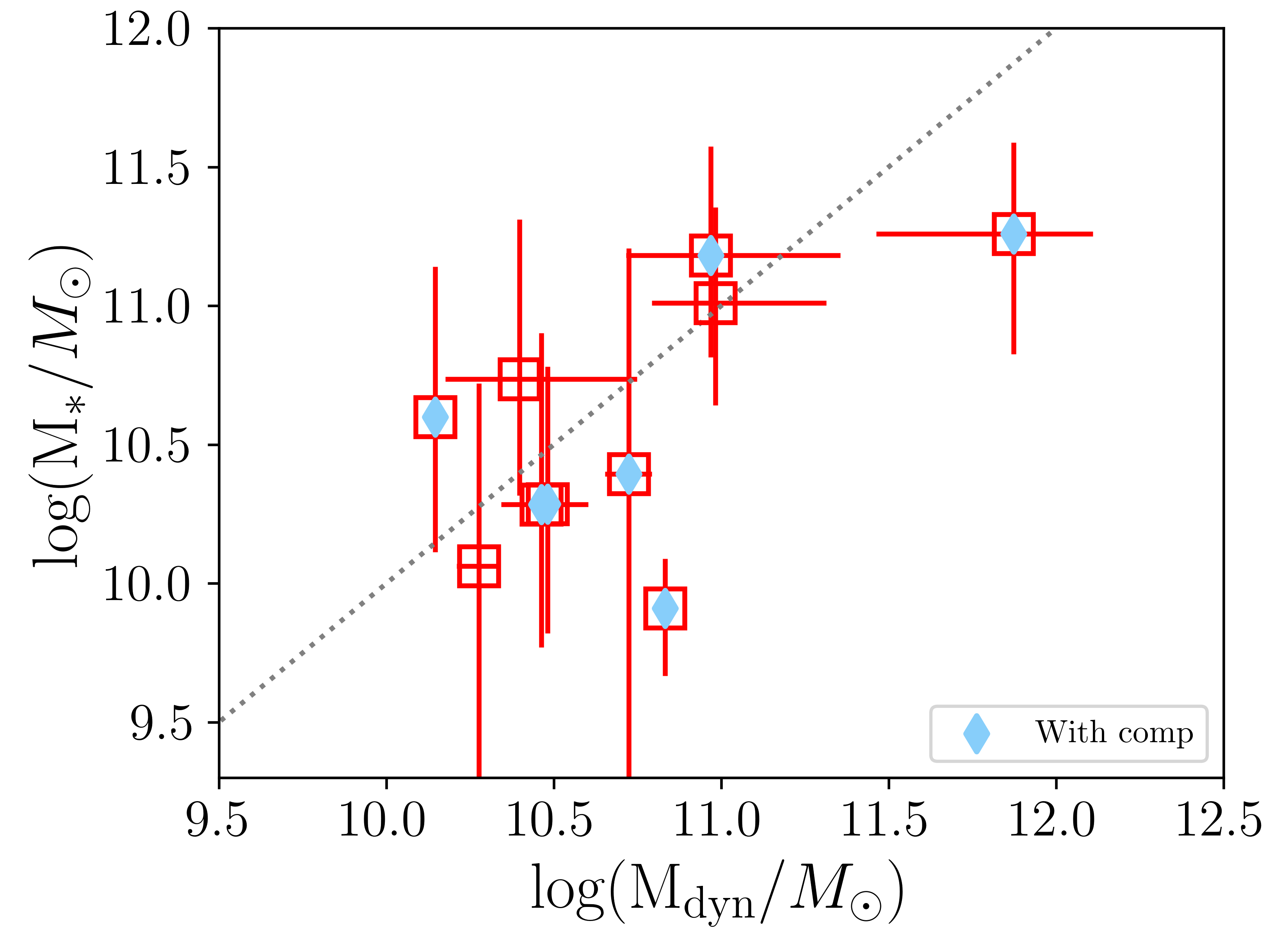} 
\caption{The stellar masses of 10 ASPIRE host galaxies versus their dynamical masses, $M_{\rm dyn}$, measured from ALMA observations in \cite{Neeleman21} and \cite{Wang24b}. The stellar masses, on average, are 0.12 dex smaller than the dynamical masses, while the stellar masses of systems with identified close companions are 0.39 dex smaller. However, this comparison is based on small-number statistics.}
\label{fig:Mdyna}
\end{figure}

Ten of the fifteen ASPIRE host galaxies have dynamical mass measurements ($M_{\rm dyn}$) based on their ALMA [\cii] observations. We therefore compare the stellar mass estimated here with the dynamical masses determined using [\cii] in \cite{Neeleman20} and \cite{Wang24b}. 
For measurements from \cite{Wang24b}, we adopt the dynamical masses derived using their Equation~(8), which is appropriate for marginally resolved [\cii] observations. As discussed in \cite{Wang24b} and \cite{Neeleman20}, for marginally resolved observations, dynamical masses derived from another Equation (i.e., Eq.~7) in \cite{Wang24b} may be overestimated by a factor of $\sim2$ due to the high gas velocity dispersion. The measurements in \cite{Neeleman20} are based on the same method. As shown in Figure\,\ref{fig:Mdyna}, we can see that the stellar masses, on average, are $\sim$ 0.12 dex (76\%) smaller than the dynamical masses. The gas mass fraction in high-redshift quasar host galaxies can vary over a wide range. \cite{Wang19a} report a gas-to-dynamical mass ratio of 16\%, and \cite{Neeleman20} suggest a fraction of $> 10$\%. Therefore, we can consider the measurements from JWST to be generally consistent with the constraints from ALMA.

We also find that host galaxies with identified close companions show a larger discrepancy between stellar and dynamical masses, with the median stellar mass being 0.39 dex lower than the median dynamical mass. This could be due to contamination by close companions in the ALMA [\cii] data. 
For example, quasar J1110--1329 has two close companions observed in the NIRCam images, as described above. The ALMA [\cii] observations \citep{Neeleman19b,Venemans20} only resolve the companion farther ($\sim 1''$) from the quasar, while the closer one is not detected separately. In addition, their even larger dynamical masses relative to their stellar masses may also be explained by ongoing mergers with more gas in their central regions. 

For quasars without host detections (i.e., ``clean" type), we can estimate the upper limits of their stellar mass by scaling the best-fit SED of J1110--1329. J1110--1329 is one of the three hosts with F200W detection and has the highest detection quality in both F356W and F200W. As a result, it has the smallest uncertainty in its stellar mass. Its host galaxy is 3.6 magnitudes fainter than the quasar (total) magnitude, corresponding to a host-to-total ratio of 3.6\%, among the lowest ones detected in our sample. Assuming the same host-to-total ratio and the same SED, the 10 ``clean" systems can have stellar masses in the range of $(0.7-2.5)\times 10^{10}\,M_{\odot}$, with a median value of $8.7\times 10^{9}\,M_{\odot}$. The upper limits are also reported in Table \ref{tab:tab2}.

\subsection{The SMBH--Host Galaxy Mass Relation}
\begin{figure*}%
\centering 
\epsscale{1.0}
\includegraphics[trim=0 0 0 0, clip, width=0.95\textwidth]{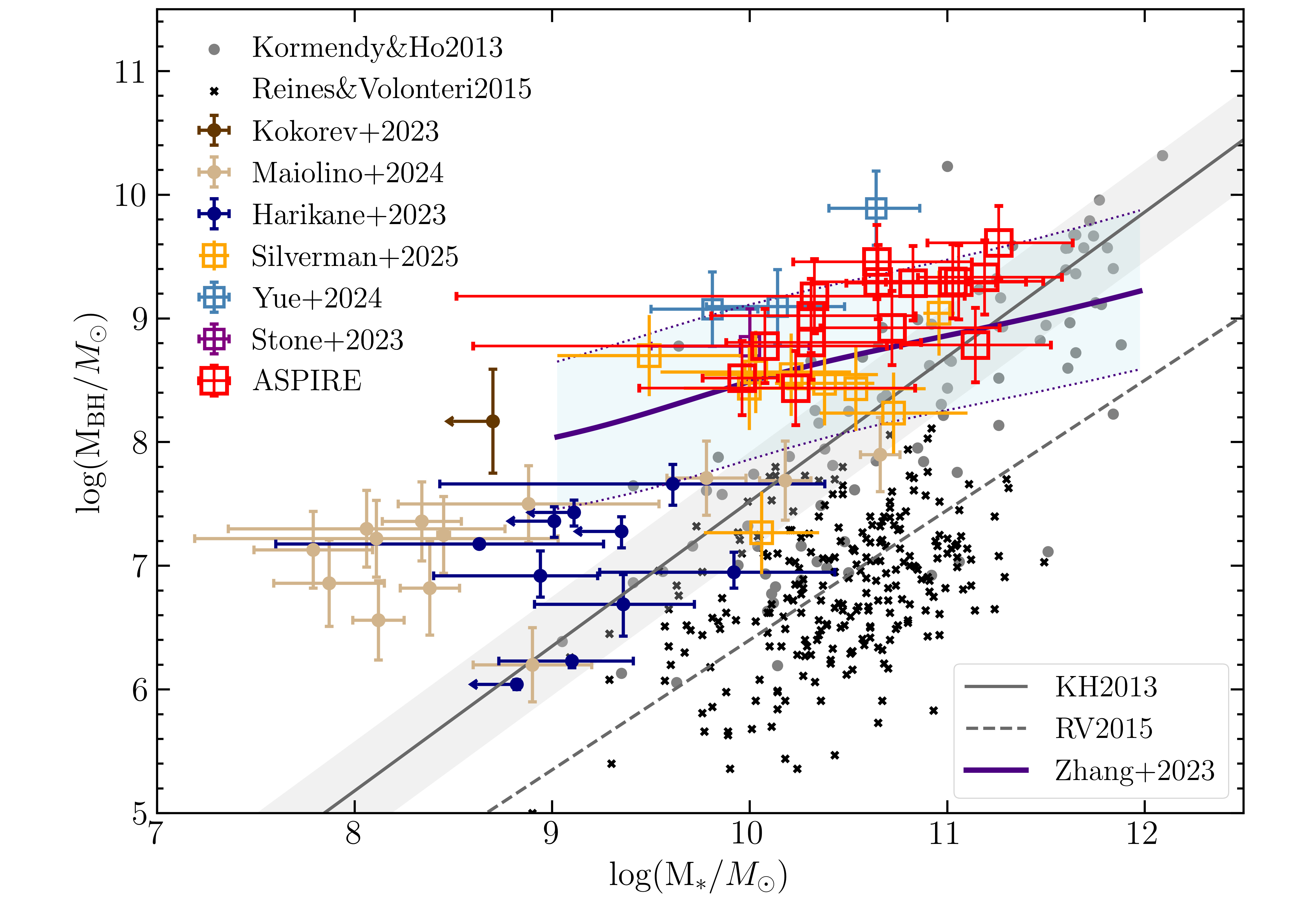} 
\caption{BH mass versus host galaxy stellar mass. Open red squares with error bars denote the 15 ASPIRE quasars that have host galaxy detections. For the BH mass error bars, we show a 0.3 dex systematic uncertainty instead of the uncertainties from spectral fit. We include measurements of $z\gtrsim6$ quasars from recent studies based on JWST NIRCam imaging observations \citep{Ding23,Stone23,Yue24,Silverman25}. Low-luminosity high-redshift AGNs \citep{Harikane23,Kokorev23,Maiolino24} as well as galaxies and AGNs in the local and nearby Universe \citep{Kormendy13, Reines15} are also included for comparison. The gray sold line presents the relation using galaxy bulge masses from \cite{Kormendy13} with a shaded region illustrating 0.4 dex scatter, and the gray dashed line is the relation from \cite{Reines15} based on total stellar masses of a sample of broad-line AGNs. The dark purple line with shaded region (0.6 dex) represents the median scaling relation for $z=6.5$ quasars with a luminosity of $L_{\rm bol} \ge 46.5$, predicted by the empirical model \textsc{Trinity} \citep{Zhang23}, after correcting for selection bias and taking into account the uncertainties of the BH mass and stellar mass measurements.}
\label{fig:bh_host_mass}
\end{figure*}

After measuring both the BH masses and the host galaxy stellar masses, we can now investigate the BH--host galaxy relation for these most distant quasars. 
Figure\,\ref{fig:bh_host_mass} presents the ASPIRE quasar measurements in the plane of the BH mass--host galaxy stellar mass, together with existing measurements of $z\gtrsim 6$ quasars \citep{Ding23,Yue24,Stone23,Silverman25} and $z>5$ JWST AGNs \citep{Harikane23,Kokorev23,Maiolino24}. We are not including ``clean" objects in this figure because they are not detected in any band, and for these objects, the upper limits on the stellar mass solely depend on the quasar F356W magnitudes, by assuming the same SED and host-to-total flux ratio. Consequently, the stellar-mass upper limits are effectively tied to the quasar magnitude and may therefore be correlated with the BH mass. To avoid introducing this potential bias, we exclude these objects from this  figure but will discuss them later.

 Whether a BH--host galaxy relation already exists at high redshift, and whether it evolves with cosmic time, has long been debated. 
 %Only JWST has made it possible to directly detect the rest-frame UV/optical stellar emission from the host galaxy of these high-redshift quasars. 
 The recent JWST observations of $z\gtrsim6$ quasars have yielded inconclusive results. Measurements of UV-luminous quasars by \cite{Stone23}, \cite{Yue24} (i.e., EIGER), and \cite{Marshall25a} all suggested overmassive BHs relative to their host galaxies stellar masses, compared with local relations. In contrast, the UV-faint quasars in the SHELLQs sample have been found to be broadly consistent with the local relation of \cite{Kormendy13} but with a much larger scatter \citep{Ding23,Silverman25}. Theoretical model-based analyses have also reached different conclusions, regarding the redshift evolution of the BH--host mass relation. \cite{Pacucci23} recently inferred a high-redshift BH--host mass relation that differs from the local relation at $> 3 \sigma$ confidence, by analyzing a sample of JWST low-luminosity AGNs at $z=4-7$, whereas \cite{Zhang23} showed only a mild redshift evolution of the BH--host relation at $z<10$ using the \textsc{Trinity} model, which is an empirical model of the dark matter halo–galaxy–SMBH connection from $z=0-10$.  

The ASPIRE sample provides the largest sample of luminous quasar host galaxies at this redshift, covering a broader luminosity range than previously existing measurements of UV-luminous quasars. As shown in Fig.\,\ref{fig:bh_host_mass}, the ASPIRE quasars follow a trend that quasars with more massive BHs have more massive host stellar mass. However, they do not appear to occupy the same regions as the local relations. 
Compared with other $z\gtrsim6$ quasars, we can see that some of the ASPIRE quasars are located in a similar region with other UV-luminous quasars \citep{Yue24,Stone23}, indicating that they also have overmassive BHs, compared to the local BH--host relations. At the same time, some ASPIRE quasars lie much closer to the local relation, resulting in a larger overall scatter than previously observed for UV-luminous quasars.

Although the ASPIRE quasars exhibit a larger scatter, we do not find any objects lying significantly below the local BH--host relation. Among the entire ASPIRE sample, there are five host galaxies with stellar masses above 10$^{11}\,M_{\odot}$, and four of them are bright quasars with $M_{\rm 1450}< -26.6$, and have BH masses greater than one billion solar masses. Another one is quasar J0218+0007, with a smaller BH mass, which then has the lowest BH-to-host mass ratio in the ASPIRE sample and lies on the line of the local relation. Its BH-to-host mass ratio is comparable to those of the two SHELLQs quasars, among the lowest BH-to-host mass ratios observed in known high-redshift quasars. Interestingly, this quasar is one of the faintest quasars in our ASPIRE sample. Except for J0218+0007, other quasars with BH masses smaller than one billion solar masses do not have stellar masses reaching 10$^{11}\,M_{\odot}$. 
At the high BH mass end, a low BH--host ratio requires very massive host galaxies (i.e., $\gtrsim 10^{11.5-12}\,M_{\odot}$), which could be too massive to assemble at such an early time. However, among less massive quasars ($M_{\rm BH} \leq 10^{9}\,M_{\odot}$), most of them still have overmassive BHs.

The ASPIRE quasars still represent the luminous end of the population. Thus, the apparent overmassive BHs can be affected by the selection bias of a flux-limited sample \citep{Lauer07}. 
The selection bias (or `Lauer bias') of the $M_{\rm BH}$ -- $M_{*}$ relation of high-redshift quasars/AGNs has long been a topic of discussion. Quantification and correction for the Lauer bias require good understanding of the scatter around the intrinsic relation, the underlying Eddington ratio distributions of SMBHs, and the uncertainties of the $M_{\rm BH}$ and $M_{*}$ measuremnts. 
\cite{Li22}, \cite{Yue24}, and \cite{Silverman25} used a sample of mock galaxies with $M_{\rm BH}$ assigned according to local relations, and then obtained corresponding luminosities by assuming a Eddington ratio distribution. Random errors are added to mimic the measurement errors of $M_{\rm BH}$ and $M_{*}$. 
\cite{Zhang23} has estimated the extent of Lauer bias for quasars at $z=6$ within different bolometric luminosity ranges using the \textsc{Trinity} model. This empirical model is designed to reproduce a wide range of observables, including quasar luminosity functions, quasar probability distribution functions, active BH mass functions, local SMBH mass–bulge mass relations, and SMBH mass distributions of high-redshift quasars. The results suggest an upward offset of 0.35 dex for $z=6$ quasars with log$L_{\rm Bol} > 46.5$, relative to the intrinsic relation of all SMBHs, and, at the same time, only mild evolution of the BH--host relation from the local Universe to $z=6$.
%

%ASPIRE sample is flux-limited. However, the host sample is not exactly flux-limited. 
These $z=6.5$ ASPIRE quasars are in a luminosity range of log$L_{\rm bol} > 46.5$, as shown in Fig.\,\ref{fig:LM_host}. In order to correct for the selection effect, we use the same model as in \cite{Zhang23} to predict a relation for $z=6.5$ quasars with log$L_{\rm Bol} > 46.5$. In addition to the scatter of BH mass measurements, which has already been included in the model, we also account for the uncertainties of the host stellar mass measurements, $\sim 0.4$ dex, the median uncertainty of the ASPIRE sample. 
As shown in Fig.\,\ref{fig:bh_host_mass}, after taking into account the selection effect, the majority of ASPIRE quasars are still located above the median of the relation predicted by \textsc{Trinity}. The median BH mass of these 15 ASPIRE quasars (i.e., log$M_{\rm BH}$ $\sim 9.12$) is $\sim$ 0.4 dex higher than the predicted median (i.e., log$M_{\rm BH}$ $\sim 8.74$) at a log$M_{*}$ of 10.65, which is the median $M_{*}$ of the 15 ASPIRE hosts.  
Therefore, although ASPIRE quasars have a larger scatter and can approach a region with a lower BH--host ratio than other UV-luminous quasars, their SMBHs, on average, are still overmassive relative to their host galaxies, compared to the local relations. 

\begin{figure}%f
\centering 
\epsscale{1.0}
\includegraphics[trim=0 0 0 0, clip, width=0.45\textwidth]{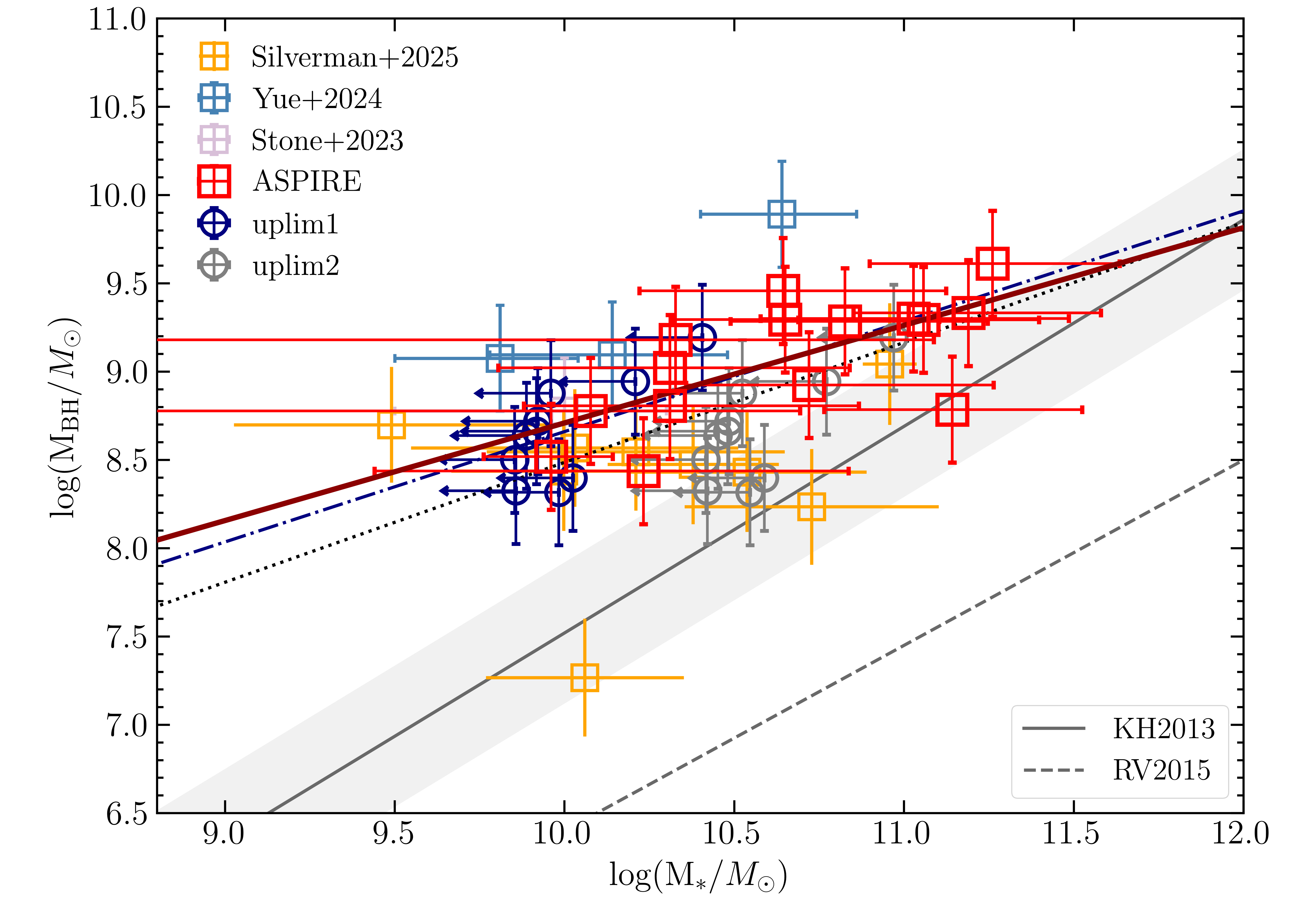} 
\caption{Correlation tests applied to the 15 ASPIRE quasars with host detections (red solid line) and the entire ASPIRE sample including upper limits assuming a host-to-total ratio of 3.60\% (navy open circles and navy dash-dotted line) and a ratio of 13.18\% (gray open circles and gray dotted line). The test using all 15 host detections obtains a Pearson correlation coefficient of ($r = 0.68$) with a $p$-value of 0.005. Including upper limits with different host-to-total ratios (i.e., uplim1 and uplim2) yields $r=0.78$ and 0.62, with corresponding $p$-values of $4\times10^{-6}$ and $9\times10^{-4}$, respectively.}
\label{fig:BH_host_fit}
\end{figure}

Nevertheless, these ASPIRE quasar hosts may still provide evidence for a relation between BH mass and host-galaxy stellar mass at $z>6$. Our ASPIRE quasar hosts shows an overall trend in which quasars with more massive black holes tend to have more massive host galaxies. In Fig.\,\ref{fig:BH_host_fit}, we show a zoomed-in view of the region containing all ASPIRE quasar measurements, in comparison with other high-redshift quasar measurements. As shown in the figure, a correlation test using all ASPIRE host detections yields a Pearson correlation coefficient of ($r = 0.68$) and a $p$-value of 0.005, indicating a statistically significant positive correlation between BH masses and host-galaxy stellar masses. We will further discuss how the ``clean" objects may affect the results in the next subsection. Although the current uncertainties and small sample size prevent us from tightly constraining the intrinsic relation and its scatter, we may be seeing an indication of a BH--host mass relation at $z\sim 6$.

The discrepancies observed so far between high-redshift quasars and local relations have been explained as an offset from the local relation and/or a larger intrinsic scatter. Substantial scatter may indicate that these systems are in different stages of evolution. Some quasars host SMBHs that are experiencing a fast growing phase, faster than the growth of their host galaxies, while some others may already have sufficiently assembled host galaxies and are moving toward lower BH-to-host mass ratios. 
A few SHELLQs quasars lie on or very close to the local relation, and two of them have been observed with stellar Balmer absorption features indicative of post-starburst stellar populations \citep{Onoue25}. For ASPIRE quasar J0218+0007, so far we do not see any Balmer absorption features, since it is more than one magnitude brighter than SHELLQs, and its host galaxy continuum is still outshone by the quasar emission.  

It is worth noting that most current JWST observations of $\gtrsim6$ quasars detect hosts in only two or three bands, with fewer than a handful having imaging in more than three bands. Given the diverse host morphologies and complex environments of these quasars, stellar mass estimates may have even larger uncertainties. Deep multi-band imaging is needed to improve these constraints. The Balmer absorption features of host galaxy observed in two UV-faint quasars have provided more reliable stellar mass estimates \citep{Onoue25}. Such observations, however, are more challenging for luminous quasars, where the quasar continuum emission dominates the spectra. Future ultra deep spectroscopy can significantly improve the constraints. 
Meanwhile, the local relations used for comparison also vary between samples \citep[e.g.,][]{Kormendy13, Reines15, Greene20, zhuang23}.
Therefore, the current comparisons between high-redshift quasars and local relations may not be sufficient for a robust conclusion.

\subsection{``Clean" Objects}
We further investigate how the 10 ``clean" objects and their upper limits may affect our conclusion regarding the BH--host relation in the ASPIRE sample. We adopt the upper limits (uplim1) estimated in Section 5.2, and also consider a second set of upper limits (uplim2) assuming a higher host-to-total flux ratio of 13.18\%, the highest value observed in the ASPIRE sample. It is highly unlikely that most of these ``clean" objects have even higher host-to-total ratio but remain host-undetected in their F356W images, unless their host galaxies are all extremely compact.  

\begin{figure}%f
\centering 
\epsscale{1.0}
\includegraphics[trim=0 0 0 0, clip, width=0.45\textwidth]{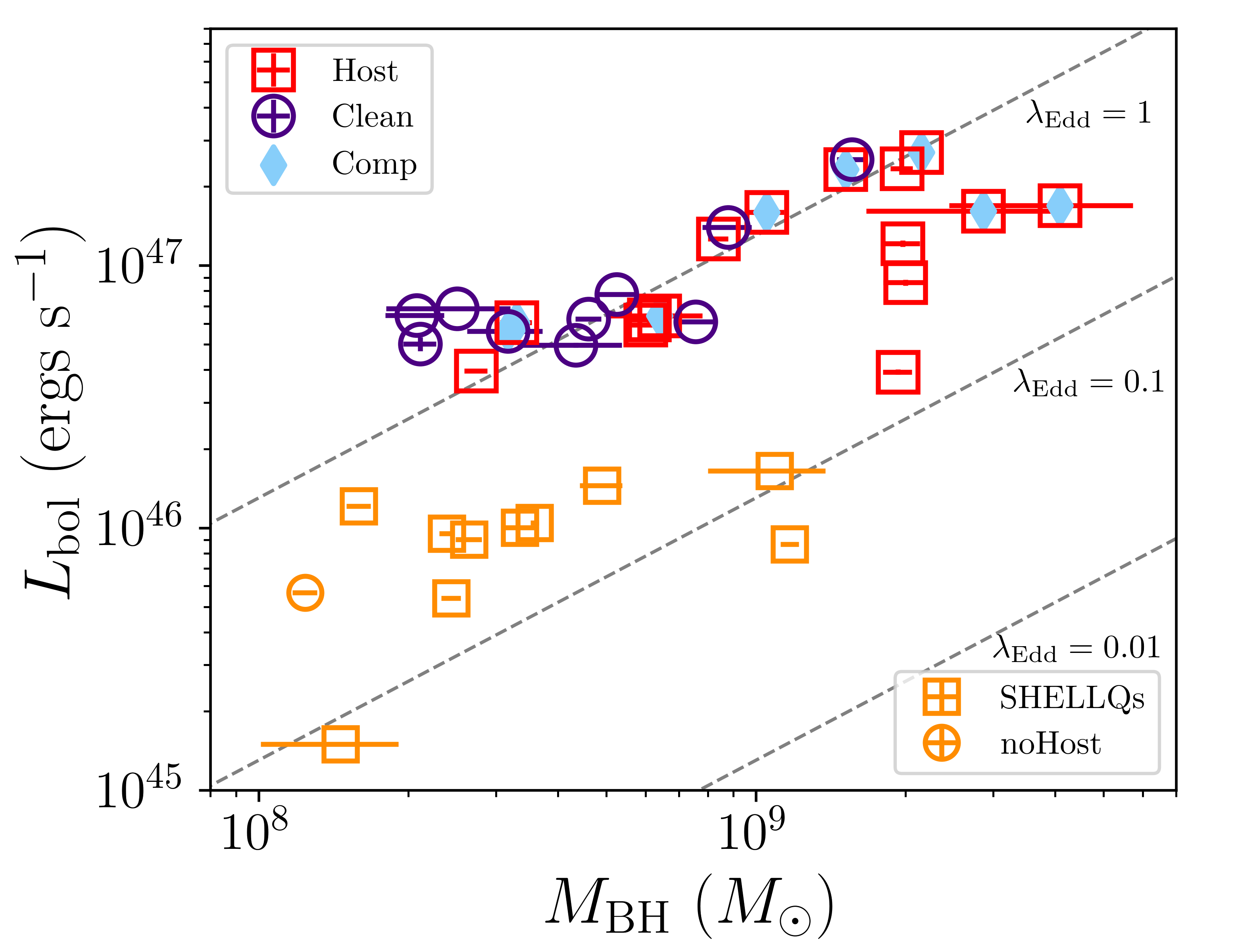} 
\includegraphics[trim=0 0 7 0, clip, width=0.42\textwidth]{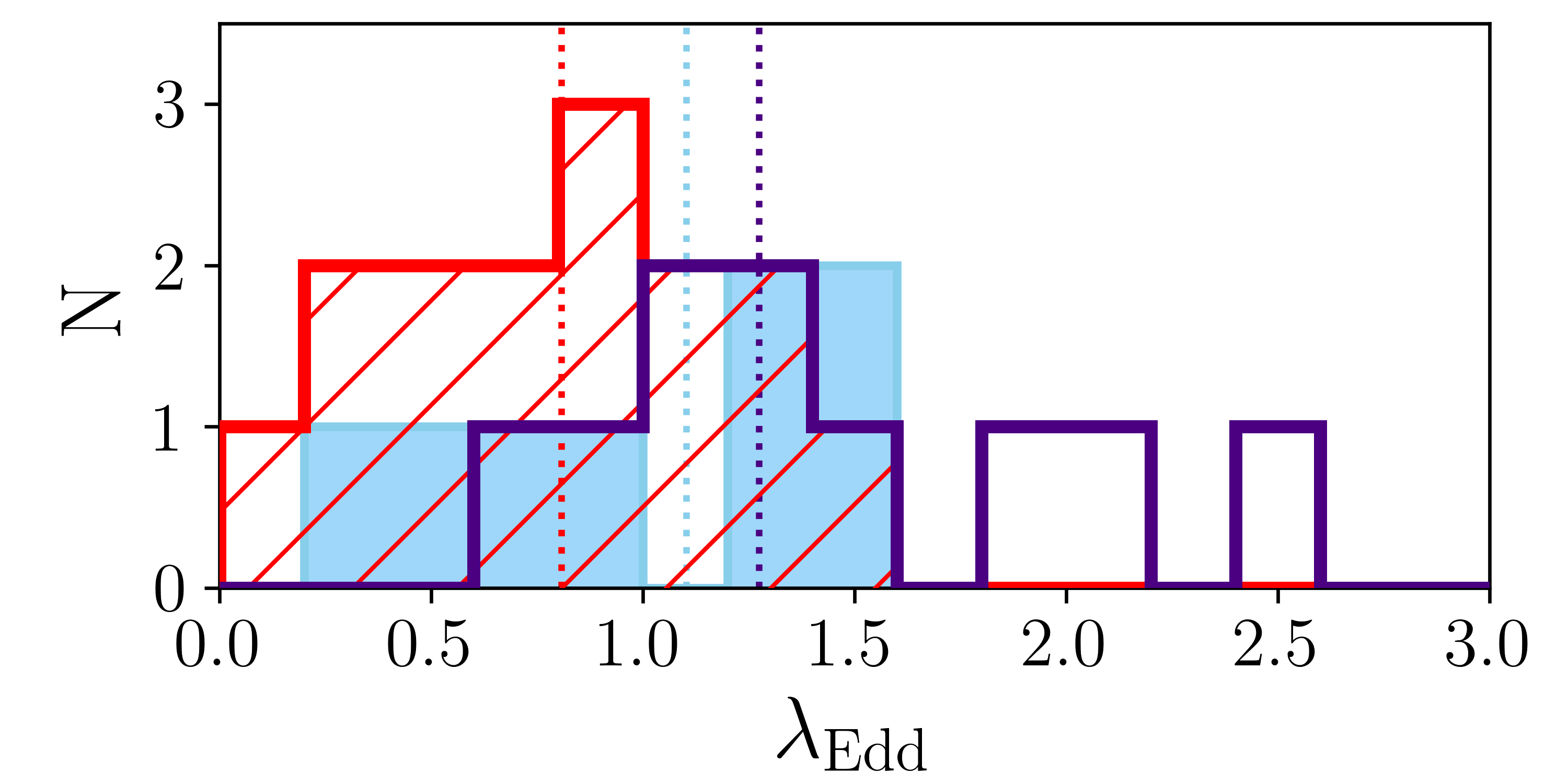} 
\caption{{\bf Top:} Quasar bolometric luminosity versus BH mass, with different types of host galaxy detection marked (i.e., ``Host", ``Clean" , and ``Companion"). Some ``Host" or ``Clean" cases also have ``Companion" marks. 
Measurements of SHELLQs quasars (M. Onoue et al. 2026 submitted) are included for comparison. {\bf Bottom:} The Eddington ratio distribution of ASPIRE quasars, with different host detection types. Colors follow the symbols used in the Top panel. The dotted and dash-dot lines are the median values of each subclass. The ``clean" quasars tend to have higher Eddington ratio than host-detected quasars. In addition, quasars that have identified close companions on average also have higher Eddington ratio, compared to objects without identified companions. However, the current sample is still too small to investigate these behaviors in further detail.}
\label{fig:LM_host}
\end{figure}

In Fig.\,\ref{fig:BH_host_fit}, we compare the correlations derived from the full ASPIRE sample, including the two sets of upper limits, with that obtained using only the 15 host-detected objects. 
The correlation test including upper limits uplim1 (i.e., assuming a host-to-total ratio of 3.60\%) yields a correlation coefficient of r=0.78 with a corresponding p-value of $4\times10^{-6}$, while including upper limits uplim2 (i.e., a host-to-total ratio of 13.18\%) yields $r=0.62$ and a $p$-value of $9\times10^{-4}$. Therefore, both suggest positive correlations. Most of these ``clean" objects are expected to have stellar masses below their corresponding upper limits uplim2. On average, the BHs of ``clean" objects are less massive than that of the ``host" type objects, as shown in both Fig.\,\ref{fig:BH_host_fit} and Fig.\,\ref{fig:LM_host}. Therefore, most of them should occupy the region of lower BH masses and lower stellar masses relative to the median values of the host" objects. This suggests that the correlation we find should still hold, although the slope of the relation may change.

We then explore whether the non-detection of these ``clean" objects is related to any selection effect or physics properties. 
We show all ASPIRE quasars with different host galaxy detection types in a plot of BH mass versus quasar bolometric luminosity in Fig.\,\ref{fig:LM_host} (top). The bolometric luminosity is estimated based on 5100 \AA\ continuum luminosity with a correction factor of 9.26 applied \citep{Richards+06}. Eddington ratio ($\lambda_{\rm Edd}$ = $L_{\rm bol}$/$L_{\rm Edd}$) is then calculated for each quasar. Since the ASPIRE sample consists mainly of luminous quasars, we also include quasars from SHELLQs (M. Onoue et al. 2026 submitted) for comparison.

In Fig.\,\ref{fig:LM_host} (top), there is a clear trend that ``clean" type ASPIRE quasars are located closer to or above the line of $\lambda_{\rm Edd}$ =1.0. In Fig.\,\ref{fig:LM_host} (bottom), we plot the Eddington ratio distribution of ASPIRE quasar hosts with different types. As shown, the ``clean" subset has, on average, the highest Eddington ratio, with a median of 1.3, while the ``host" objects have a median Eddington ratio of 0.8. In addition, objects with identified close companions also tend to be close to the unity of the Eddington ratio. They have an intermediate median value of 1.1. The relatively high Eddington ratios observed in objects with companions may reflect enhanced BH accretion during galaxy mergers. However, the reason for the apparent dependence of the host galaxy detection rate on the Eddington ratio is unclear, since most of these ``clean" objects have a high Eddington ratio but relatively low $L_{\rm bol}$ in the ASPIRE sample.

If there is no BH--host mass correlation, we would expect the host stellar masses of these ASPIRE quasars to be randomly distributed with respect to BH mass. We would then expect the host galaxies of objects with lower quasar $L_{\rm bol}$ to be easier to detect due to their higher host-to-total ratios. However, we find more ``clean'' objects among quasars with low $L_{\rm bol}$ in the ASPIRE sample, which is consistent with our finding of more non-detections at the faint end of the $M_{1450}$ distribution in Fig.\,\ref{fig:M1450_FIR}. Most of these ``clean'' quasars have low $L_{\rm bol}$ and high Eddington ratios, and thus have smaller BH masses ($\lesssim 1\times10^{9}\,M_{\odot}$), as shown in Fig.\,\ref{fig:LM_host}. Overall, in the ASPIRE sample, quasars with higher BH masses ($\gtrsim 10^{9}\,M_{\odot}$) have a higher host detection rate even though they may have higher $L_{\rm bol}$, while quasars with lower BH masses have a lower host detection rate despite their relatively low quasar luminosities. At a similar $L_{\rm bol}$, ``clean" objects more often found toward the low-BH mass end. These findings suggest the existence of a relation between BH mass and host stellar mass. With such a BH--host mass correlation, ``clean'' quasars with relatively small BH masses and high Eddington ratios have low host stellar masses while maintaining relatively high quasar luminosities compared to faint SHELLQs quasars. As a result, their hosts would be hard to detect. SHELLQs quasars have similar BH masses, but their median $L_{\rm bol}$ is lower by a factor of 5.8, which could explain their higher host detection rate. In this case, the apparent trend of more ``clean'' objects at the high Eddington ratio end in the ASPIRE sample may be due to the combination of a BH--host mass relation and a selection bias toward luminous quasars.

We can also carry out a simple calculation to test whether there is any additional reason that prevents us from detecting more host galaxies among these ``clean" objects. Since ``clean" quasars are in a BH mass range similar to the SHELLQs quasars, we use the SHELLQs hosts as a reference sample. 
Most of the ``clean" ASPIRE quasars have a BH mass of $\sim 2.1\times10^{8}-1.1\times10^{9}\,M_{\odot}$. Within this range, there are 16 ASPIRE quasars with a median $M_{\rm 1450}$ of --25.6  and 7 SHELLQs quasars with a median magnitude of --23.7, 5.8 times fainter. 
We simply assume that host galaxies can have similar stellar masses and brightness when the quasars are in the same BH mass range. In this case, if the 7 SHELLQs quasars have the same host galaxies but 5.8 times more luminous quasars, they would have about 5.8 times lower host-to-total ratio, ranging from 0.7\%(3.8\%/5.8) to 5.0\%(28.9\%/5.8), based on SHELLQs measurements in \cite{Ding25}. The current detection limit for luminous quasar hosts reaches a host-to-total ratio $\sim$ 1-2\% (Fig.\,\ref{fig:hostratio}). This means that four or five of the seven SHELLQs quasars, assuming 5.8 times more luminous, have host-to-total ratios higher than the detection limit, corresponding to a detection rate of 60-70\%, if there are no other effects. However, among the 16 ASPIRE quasars, we only detect hosts for 44\% (7/16).
%the 7 SHELLQs quasars have an actual detection rate of 100\%. At the same time, 
There seem to be additional factors that contribute to the observed low host detection rate of low-BH-mass ASPIRE quasars, although this comparison is based on two small samples and may also suffer from other uncertainties (e.g., differences in PSF modeling cased by different imaging observation strategies).

\begin{figure}%f
\centering 
\epsscale{1.0}
\includegraphics[trim=0 0 0 0, clip, width=0.45\textwidth]{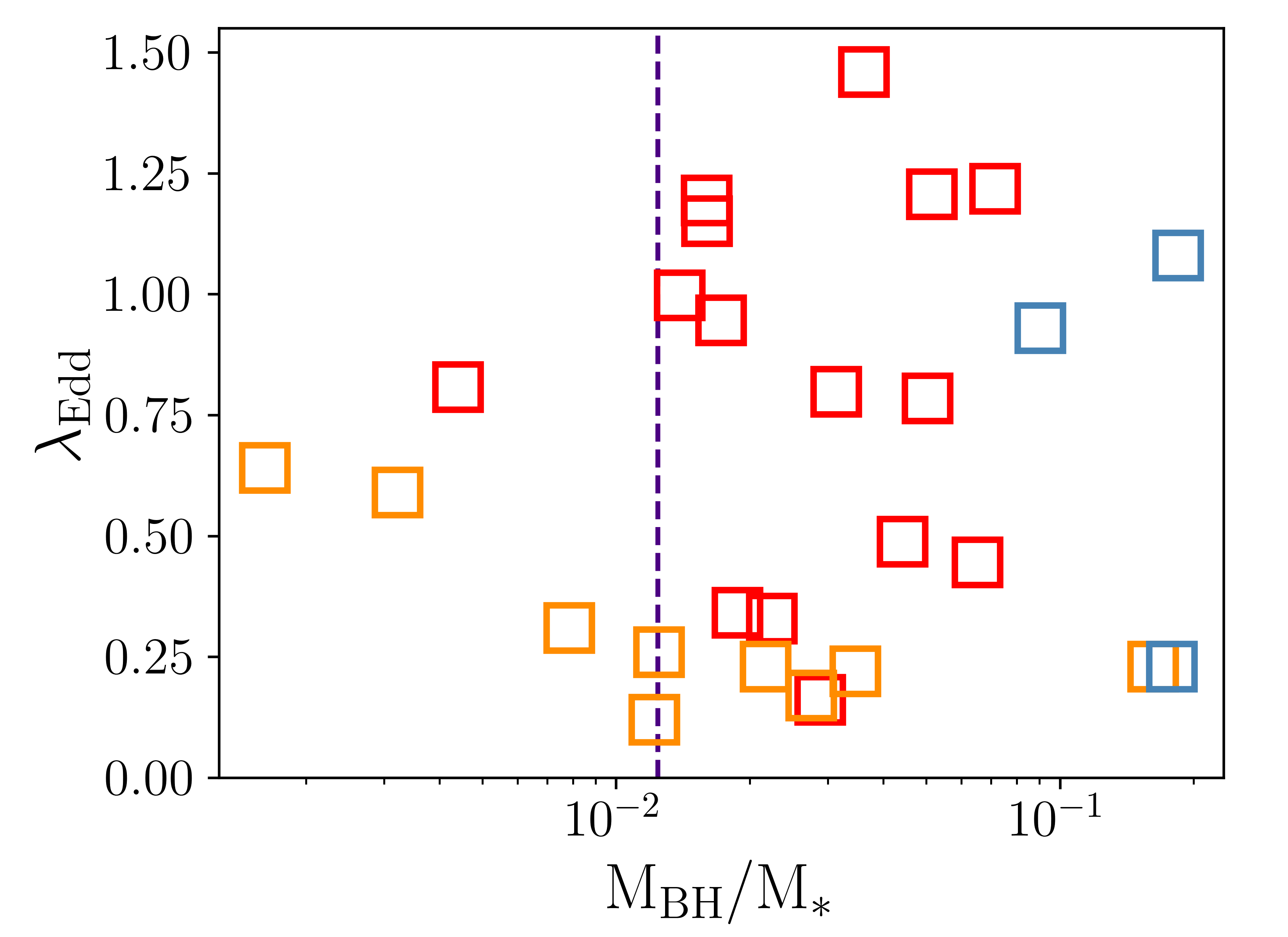} 
\caption{BH to host mass ratio versus quasar Eddington ratio for the ASPIRE (red), EIGER \citep[blue;][]{Yue24}, and SHELLQs (orange; M. Onoue et al. 2026 submitted) samples. The purple line represents the predicted mass ratio at the median $M_{*}$ of ASPIRE host galaxies, based on the relation from the \textsc{Trinity} model, used in Fig.\,\ref{fig:bh_host_mass}. Quasars with high Eddington ratio (e.g., super-Eddington) have high $M_{\rm BH}/M_{*}$ ratio. Towards the low Eddington ratio end, quasars have larger scatter and extend to lower BH--host mass ratio. However, the trend is not that clear when reaching the low Eddington ratio end (e.g., $\lambda_{\rm Edd}\,\sim$0.2).}
\label{fig:mbh_ms_m1450_Edd}
\end{figure}

We may consider the possibility of an intrinsic dependence of the Eddington-ratio. A quasar at $z\gtrsim6$ with a high Eddington ratio indicates an early and fast-growing phase of its SMBH. During this phase, the SMBH may be growing much faster than its host galaxy. At the same time, strong BH feedback may also slow down the host galaxy growth. Consequently, the host galaxy may be observed as less massive than that of a quasar with a similar BH mass but a lower Eddington ratio. 
In this case, we may expect an overmassive BH to be observed during this epoch. After the BH accretion decreases, the continued host galaxy assembly can make the galaxy catch up and the BH--host mass ratio drops to a lower value. 
In Figure\,\ref{fig:mbh_ms_m1450_Edd}, we try to explore the possibility of an Eddington ratio related explanation for the overmassive BHs observed for luminous quasars at $z \gtrsim 6$. 
As shown, quasars with high Eddington ratio (e.g., super Eddington) tend to have a high $M_{\rm BH}/M_{*}$ ratio. When extended to the sub-Eddington region ($< 1.0$), quasars exhibit larger scatter, and some can have lower BH--host mass ratios. However, in the current dataset, at the low Eddington ratio ($\lambda_{\rm Edd}\,\sim$0.2) end, we do not see many quasars with a low BH--host mass ratio. 
The current dataset is probably still too small for statistical analysis. In addition, 
the three samples were also constructed based on different selection criteria, which may include additional selection effects. 
Therefore, a larger uniformly-selected sample including more low-Eddington-ratio quasars is needed. At this redshift, low Eddington-ratio quasars are mainly from UV-faint quasars, since UV-luminous quasars would require BHs that are too massive to form at this epoch. Future searches for high-redshift faint quasars using new facilities and surveys (e.g., Euclid, Rubin/LSST, and Roman) will provide us with the necessary targets in the near future.

\section{Discussion}
\subsection{Link to the Larger-Scale Environment}
In this section, we discuss the potential relation between the quasars and their large-scale (i.e., Mpc scale) properties (e.g., overdensity and dark matter halo mass), taking advantage of the existing WFSS spectroscopic surveys of the 25 ASPIRE quasar fields. 

\begin{figure}%f
\centering 
\epsscale{1.0}
\includegraphics[trim=0 0 0 0, clip, width=0.45\textwidth]{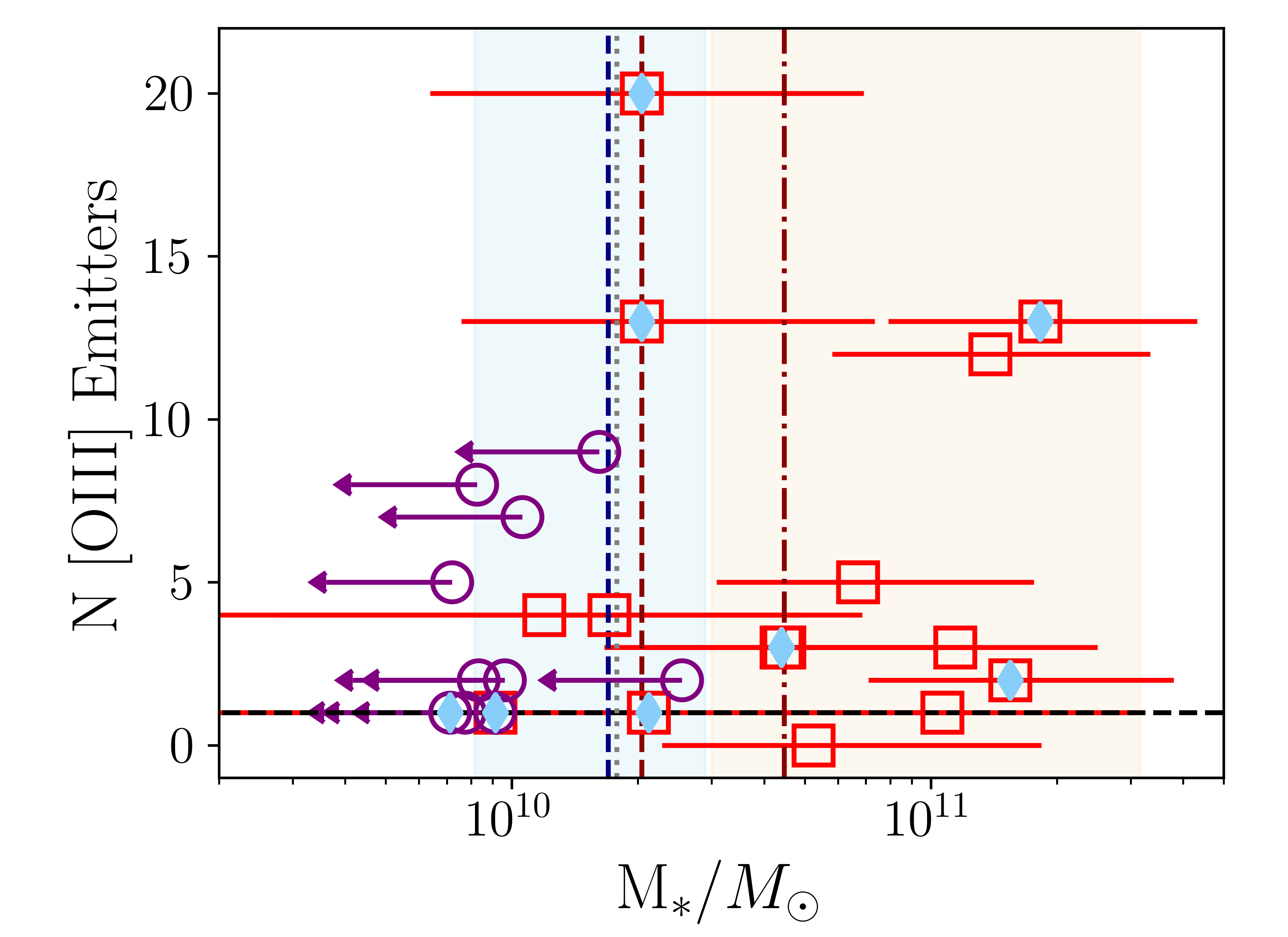} 
\includegraphics[trim=0 0 0 0, clip, width=0.45\textwidth]{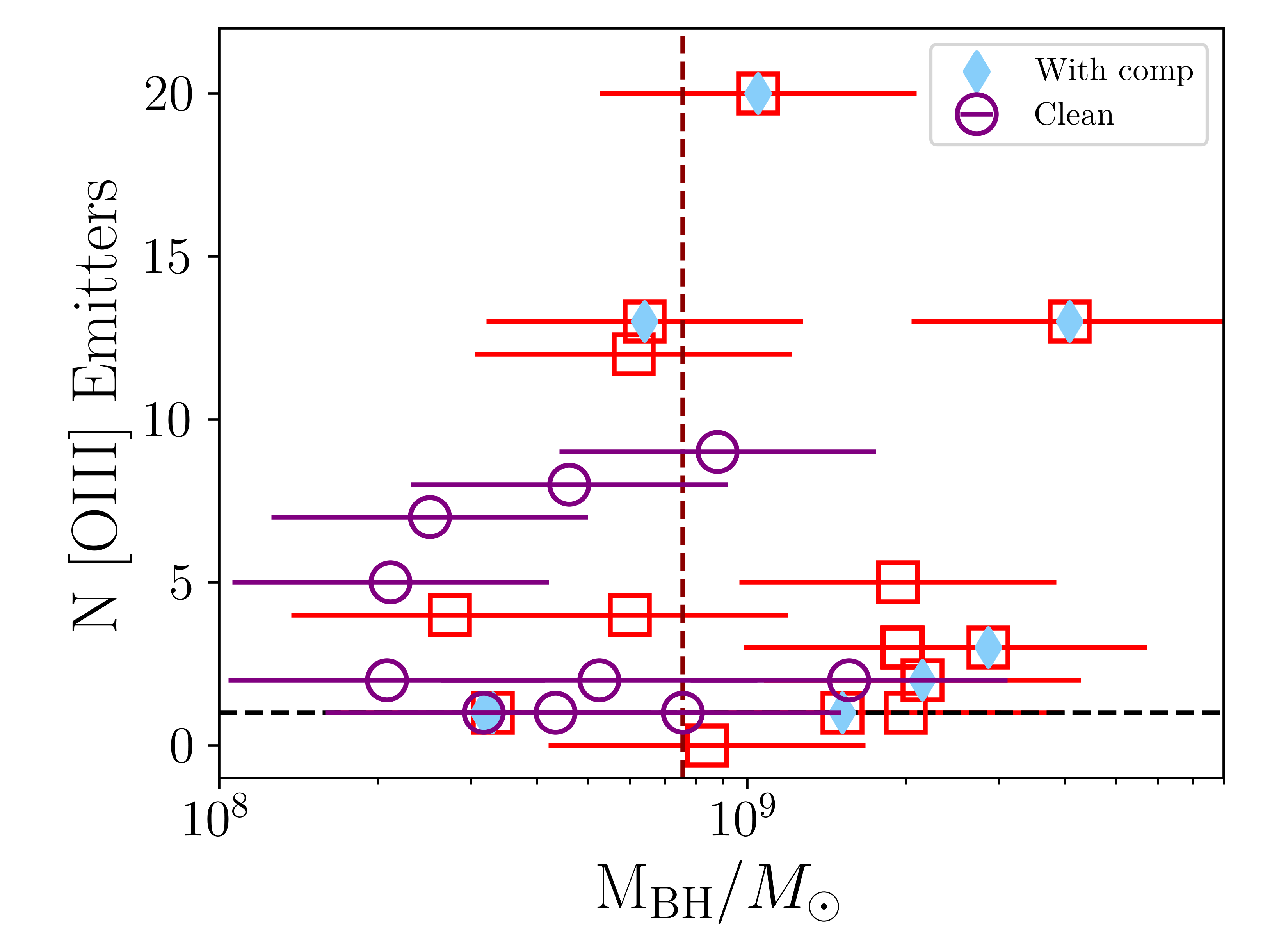} 
\caption{Large-scale overdensity in the ASPIRE quasar fields versus the host galaxy stellar masses ({\bf top}) and quasar BH masses ({\bf bottom}). We are using the number of [\oiii] emitters spectroscopically identified at the quasar redshift in each quasar field as the tracer of overdensity \citep{Wang26}. The open red squares present quasars with host detections, and the purple circles are the ``clean" objects. Quasars with spectroscopically identified close companions are marked by blue diamonds. The vertical black dashed lines in both plots denote the average number of [\oiii] emitters expected in blank field \citep{Wang26}. In the {\bf top} panel, we also compare the stellar masses with the predictions from different SHMRs. The gray dotted line and the navy dashed line present the stellar masses predicted based on the relations from \cite{Moster13} and \cite{Behroozi19}. The blue shaded region denotes the stellar mass range calculated based on the uncertainty of the average dark matter halo mass of the ASPIRE quasars, using the relation in \cite{Moster13}. The light orange shaded region is the 1$\sigma$ range predicted using the SHMR from \cite{Shuntov25}. The red dashed line is the median of the entire ASPIRE sample, while the red dash-dotted line is the median of the 15 detected hosts. Overall, the ASPIRE quasars' stellar masses are consistent with the predictions. In addition, we find that quasars with extreme overdensity (e.g., $N_{\rm [OIII]}> 10$) all have host galaxy detections and favor small-scale companions. They tend to be more massive in both BH and host galaxy masses. A large sample with wider BH and host galaxy masses is needed for detailed statistical investigation.}
\label{fig:o3e}
\end{figure}

We first put these quasars into the framework of dark matter halo mass and galaxy stellar mass. 
It has been suggested that the known galaxy stellar mass to halo mass relation and its scatter can be used to infer the dark matter halo mass distribution of AGN host
galaxies, once the stellar masses are determined \citep{Aird25}. Recently, using JWST observations, several studies have estimated average dark matter halo masses for high-redshift quasar samples \citep[e.g.,][]{Eilers24, Huang26, Meng26, Wang26}. In particular, the average dark matter halo mass of these 25 ASPIRE quasars has been estimated as log$(M_{\rm h}/M_{\odot})\,=\,10^{12.27^{+0.21}_{-0.26}}$ in \cite{Wang26}. 
Therefore, here we can compare the average stellar mass inferred from the dark matter halo mass with the measurements obtained from SED fitting. This may tell us how these quasar host galaxies' stellar masses compare with those of other galaxies at a similar redshift.
We estimate the expected median $M_{*}$ based on the stellar-to-halo mass relations (SHMR), assuming that the relation holds for high-redshift luminous quasars. Since the halo mass is estimated as an average using the entire sample, here we include the ``clean" objects for discussion. The SHMR relations in \cite{Moster13} and \cite{Behroozi19} produce very similar stellar masses, log$(M_{*}/M_{\odot})$ = 10.23 and 10.25, respectively. Including the upper limits of ``clean" systems, as estimated in Sec.\,5.2, the median stellar mass of the entire ASPIRE sample is log$(M_{*}/M_{\odot})$ = 10.31, which is consistent with the predictions, as shown in Fig.\,\ref{fig:o3e}. 

At the same time, the relation presented in \cite{Shuntov25}, based on the new COSMOS-Web observations, suggests higher stellar mass at the high mass end and at high redshift, compared to the relations in \cite{Moster13} and \cite{Behroozi19}. The predicted 1$\sigma$ range of the stellar mass is about log$(M_{*}/M_{\odot})$ = 10.48 -- 11.50 (Fig.\,\ref{fig:o3e}), higher than our median. But note that the 15 ASPIRE host galaxies that are detected in F356W have a median stellar mass of log$(M_{*}/M_{\odot})$ = 10.65, and more than half of them fall into the predicted 1$\sigma$ region. The current upper limits of the ``clean" systems are only estimated on the basis of a low host-to-total ratio. 
Considering this, together with the uncertainties of the stellar mass and halo mass measurements as well as the current sample size, we do not conclude that there is a significant discrepancy. If the ASPIRE quasars generally follow the SHMRs of high-redshift galaxies, then their high black hole-to-host mass ratios are most likely attributable to rapidly growing, overmassive SMBHs. The future deep observations of the detected hosts and the ``clean" objects will allow us to tightly constrain the stellar-to-halo mass ratio of these high-redshift quasars.

In addition, we also investigate whether there are any potential correlations between the large-sale overdensity and the quasar host galaxy properties (e.g., detection and stellar mass) and BH masses. From Fig.\,\ref{fig:o3e}, no significant correlations are found. However, we can see that quasars in extremely overdense environments (e.g., $N_{\rm [OIII]}> 10$) all have detected host galaxies. At the same time, small-scale companions commonly appear in these systems. In addition, we can see that these systems, on average, have more massive BHs and host galaxies, at or above the median. There may be a weak trend that quasars in more overdense environment tend to have more massive BHs and host galaxies, although the scatter is quite large in the current sample. This suggests the existence of relations between dark matter halo, host galaxy, and SMBHs in these high-redshift luminous quasars. 
The current sample is still small and the measurements have large uncertainties. The spectroscopic identification of close companions is also incomplete. Therefore, again, this raises the need for a larger sample of quasars, covering a broad range of luminosity and BH mass, and deep observations of quasar host galaxies.

\subsection{Contribution of Close Companions to the Host Mass}
Recent JWST observations have revealed several cases of close companion galaxies around high-redshift quasars \citep[e.g.,][]{Decarli24,Marshall25a,Marshall25b}. Galaxy mergers have long been suggested as an efficient mechanism for triggering both starbursts and enhanced BH growth, and therefore may play an important role in the early co-evolution of SMBHs and their host galaxies. While it is difficult to predict the detailed evolutionary path of the BH–host relation (e.g., the BH-to-host mass ratio) throughout the merger process, the observed systems provide a valuable snapshot of the ongoing assembly. Specifically, we can investigate how much stellar mass resides outside the quasar host galaxy but within nearby companion galaxies that are likely to be gravitationally bound to the system. A substantial fraction of this stellar mass is expected to merge into the quasar host over the next few hundred Myr, significantly contributing to the future growth of the host galaxy.

In the ASPIRE sample, the current incomplete spectroscopic identification has confirmed close companions around 8 quasars. As we already mentioned above, we see a high occurrence (7/8) of close companions around quasars that have host galaxies detected. This can be explained as that merger could trigger starburst and may result in more massive host galaxies so that they are easier to detect. We now investigate the potential influence of these companions on the host galaxy assembly using J1110--1329 as an example, which has the highest-quality detection of the host galaxy. 

Quasar J1110--1329 resides in a unique system. A close companion galaxy (C1), located approximately 0\farcs97 (5.29 kpc at $z=6.5$) from the quasar, has been discovered by previous ALMA and HST observations \citep{Neeleman19b, Mazzucchelli19,Venemans20}. 
The companion C1 has a [\cii]-based redshift of $z=6.5119$ \citep{Neeleman19b}. Our JWST/NIRCam imaging now reveals a second companion (C2) at an even smaller projected separation of $\sim 2.45$ kpc (0\farcs45) from the quasar. Both companions (see Fig.\,\ref{fig:singlePSF_exam} and Fig.\,\ref{fig:jointfit}) are well detected and spatially resolved in all three NIRCam bands, and their association with the quasar has been confirmed through the [\oiii] emission lines using the WFSS 2D spectra. J1110$-$1329 represents one of the best-characterized quasar--companion systems in this sample. 
Interestingly, J1110--1329 has the highest Eddington ratio among all 15 quasars that have host galaxy detection, suggesting that its central SMBH is currently undergoing one of the most active growth phases.

We model the two companions using two S\'ersic components during the joint fit and measured their photometry from the best-fit models in all three bands. The companion (C1) located farther from the quasar has magnitudes of 
$m_{\rm 115} = 25.35_{-0.41}^{+0.64}$, $m_{\rm 200} = 25.25_{-0.43}^{+0.46}$, and $m_{\rm 356}=24.35_{-0.39}^{+0.45}$; 
The other companion, C2, has magnitudes of $m_{\rm 115}=25.25_{-0.40}^{+0.40}$, $m_{\rm 200}=25.12_{-0.56}^{+0.78}$, and $m_{\rm 356}=24.79_{-0.45}^{+0.48}$. 
We perform SED fitting for both companions using {\tt Bagpipes} based on the NIRCam photometry to estimate their stellar masses. For companion C2, we adopt the quasar's [\cii] redshift (6.5144), while for C1 we use its own [\cii] redshift.
The companion galaxy C1 has a stellar mass of log$(M_{*}/M_{\odot})=9.95_{-0.46}^{+0.36}$, as massive as that of the quasar host galaxy. Companion C2 gets a stellar mass of log$(M_{*}/M_{\odot})=9.70_{-0.37}^{+0.34}$. 
\cite{Mazzucchelli19} also perform the SED fitting for C1 based on the detections in HST F140W and ALMA 1.2mm, obtaining a stellar mass of $M_{*}=0.84^{+0.64}_{-0.40}\times10^{10}\,M_{\odot}$. Our measurement agrees well with theirs.

Based on the [\cii] redshifts of C1 and the quasar, their velocity offset is about 100 km\,s$^{-1}$. Given the masses of the quasar host and its companions, their projected separations, and their velocity offsets, the system is highly likely to be gravitationally bound.
In the next hundred Myr, in addition to ongoing star formation in the quasar host and its two companions, mergers among them could directly increase the host stellar mass by a factor of $\sim$\,2.5 (0.4 dex), assuming that the companions will be fully merged.
%%The current quasar BH--host mass ratio is 0.036. 
Such mergers between massive companion galaxies and quasar hosts can significantly contribute to the future stellar mass assembly, by directly adding stars and by triggering gas inflows. This suggests that, in some high-redshift luminous quasars with apparently overmassive BHs, a significant fraction of the stellar mass and gas reservoir may still reside in nearby companions. As these companions merge with the quasar host galaxy over the next tens to hundreds of Myr, the host galaxy may undergo substantial stellar mass growth, potentially reducing the observed high BH-to-host mass ratio.
%
%However, it is not easy to predict the exact paths. It may take 100 Myr for C1 (5.3 kpc away) to finish merging, and during this time, the BH can also grow up. It is also highly unclear about the re-distribution of gas and the star formation efficiency in this system. 

\section{Summary} \label{sec:summary}
In this paper, we present JWST observations of the host galaxies of 25 luminous ASPIRE quasars at $z > 6.5$. We analyze the properties of host galaxies and the BH–host galaxy relation. We compare the JWST observations with ALMA observations that trace the hosts' FIR emission, and investigate the potential connections among the quasars, their host galaxies, and their large-scale environments. Our main results are summarized as follows. 
\begin{itemize}
    \item We construct empirical PSF models for each quasar using stars from the ASPIRE observations and perform decompositions. Fifteen (thirteen) host galaxies are detected at $>$2(3)$\sigma$, resulting in a detection rate of 60\%(52\%), consistent with that from the UV-luminous quasar sample, EIGER, and lower than the result of the UV-faint quasar sample, SHELLQs. 
    \item We use a combined quasar sample including ASPIRE, EIGER, and SHELLQs to better understand the host galaxy properties. We find lower host-to-total ratios in UV-luminous quasars and overall similar host galaxy sizes. We also compare the rest-frame optical sizes of ASPIRE hosts with their [\cii] emission sizes measured by ALMA observations and find that their stellar emission is more compact than their [\cii] emission. 
    \item Stellar masses are estimated through SED fitting, and these quasars host galaxies have stellar masses in a range of $\sim 10^{10-11}M_{\odot}$, with a median value of $4.5\times10^{10}\,M_{\odot}$. Compared with the constraints from ALMA observations, the stellar masses measured here are generally consistent.  
    \item We compare the measurements of H$\beta$-based BH masses and host stellar masses with the results for other high-redshift quasars and with local BH–host mass relations. After accounting for the select bias and the uncertainties of both the BH mass and stellar mass measurements, we find that the ASPIRE quasars lie about 0.4 dex above the relation predicted by a model assuming mild evolution from the local relation. 
    \item The correlation tests performed on the ``host'' sample and on the full ASPIRE sample, including upper limits, both suggest a positive correlation between BH mass and host stellar mass. The trend of more ``clean'' objects at the low-$L_{\rm bol}$ and high-Eddington-ratio end provides additional evidence for a BH--host mass correlation.
    \item We also estimate stellar mass based on the average dark matter halo mass of the ASPIRE sample, and find that the stellar masses of ASPIRE hosts are generally consistent with predictions using different SHMRs. In addition, quasars that reside in the most overdense large-scale environments tend to be more massive in both BH mass and host mass. 
\end{itemize}

Currently, most high-redshift quasar host galaxy samples suffer from the same limitations as those discussed above. In order to distinguish between selection effects and intrinsic dependencies of quasar and host galaxy properties, and to place tighter constraints on the BH–host galaxy relation, larger and higher-quality datasets are required. In particular, deeper imaging is needed to improve host galaxy detections and morphological characterization, while multi-band photometry is essential for obtaining more robust stellar masses and stellar population properties. IFU follow-up will enable spatially resolved studies of the host galaxy and the small-scale environment. In addition, deep, high signal-to-noise quasar spectroscopy is important for directly detecting host galaxy absorption features. Among these, deep imaging can be the most straightforward and cost-effective improvement and is particularly needed. Furthermore, a larger sample of high-redshift UV-faint quasars is essential for reducing selection biases and probing a broader range of quasar and host properties. Such samples will become available through upcoming wide-area surveys from the Vera C. Rubin Observatory, the Euclid mission, and the Nancy Grace Roman Space Telescope.

\begin{acknowledgments}
FW and XJ acknowledge support from NSF award AST-2513040.
R.D. acknowledges support from the INAF RF 2024 mini-grant  ``The interstellar medium at high redshift'' and from the PRORIS 2025 ``COSMOWEBB''.
SEIB is supported by the Deutsche Forschungsgemeinschaft (DFG) under Emmy Noether grant number BO 5771/1-1a.
C.M. acknowledges support from Fondecyt Iniciacion grant 11240336 and the ANID BASAL project FB210003.
This work is based on observations made with the NASA/ESA/CSA James Webb Space Telescope. The data were obtained from the Mikulski Archive for Space Telescopes at the Space Telescope Science Institute, which is operated by the Association of Universities for Research in Astronomy, Inc., under NASA contract NAS 5-03127 for JWST. These observations are associated with program \#2078 and can be accessed via \dataset[10.17909/vt74-kd84]{https://doi.org/10.17909/vt74-kd84}.
Support for program \#2078 was provided by NASA through a grant from the Space Telescope Science Institute, which is operated by the Association of Universities for Research in Astronomy, Inc., under NASA contract NAS 5-03127. We acknowledge the strong support provided by the program coordinator Weston Eck and instrument reviewers Norbert Pirzkal and Stephanie La Massa.

This paper makes use of the following ALMA data: ADS/JAO.ALMA\#2022.1.01077.L, ADS/JAO.
ALMA\#2016.1.00544.S, ADS/JAO.ALMA\#2017.1.01532.S, ADS/JAO.
ALMA\#2018.1.01188.S, and ADS/JAO.ALMA \#2019.1.01025.S. ALMA is a partnership of ESO (representing its member states), NSF (USA) and NINS (Japan), together with NRC (Canada), MOST and ASIAA (Taiwan), and KASI (Republic of Korea), in cooperation with the Republic of Chile. The Joint ALMA Observatory is operated by ESO, AUI/NRAO and NAOJ. The National Radio Astronomy Observatory is a facility of the National Science Foundation operated under cooperative agreement by Associated Universities, Inc.
\end{acknowledgments}

\vspace{5mm}
\facilities{JWST(NIRCam)}

\software{astropy \citep{Astropy},  
Matplotlib \citep{Matplotlib},
Numpy \citep{Numpy},
Photutils \citep{photutils},
Scipy \citep{Scipy},
Bagpipes \citep{Carnall18}
}

\appendix
\section{Decomposition and Note on Individual Objects} \label{sec:appendixA}
Here we provide details of the single-PSF subtraction and quasar-host decomposition for each quasar. Figure\,\ref{fig:sinpsffit_all_01} shows the single PSF subtraction for all quasars in the ASPIRE sample, except for the examples shown in Fig.\,\ref{fig:singlePSF_exam}. Figure\,\ref{fig:joingfit_all_01} presents the joint fit results for all quasars that have host galaxy detections, except for the examples already included in Fig.\,\ref{fig:jointfit}. 

\begin{figure*}%fx
\centering 
\epsscale{1.0}
\includegraphics[trim=20 0 0 20, clip, width=1.02\textwidth]{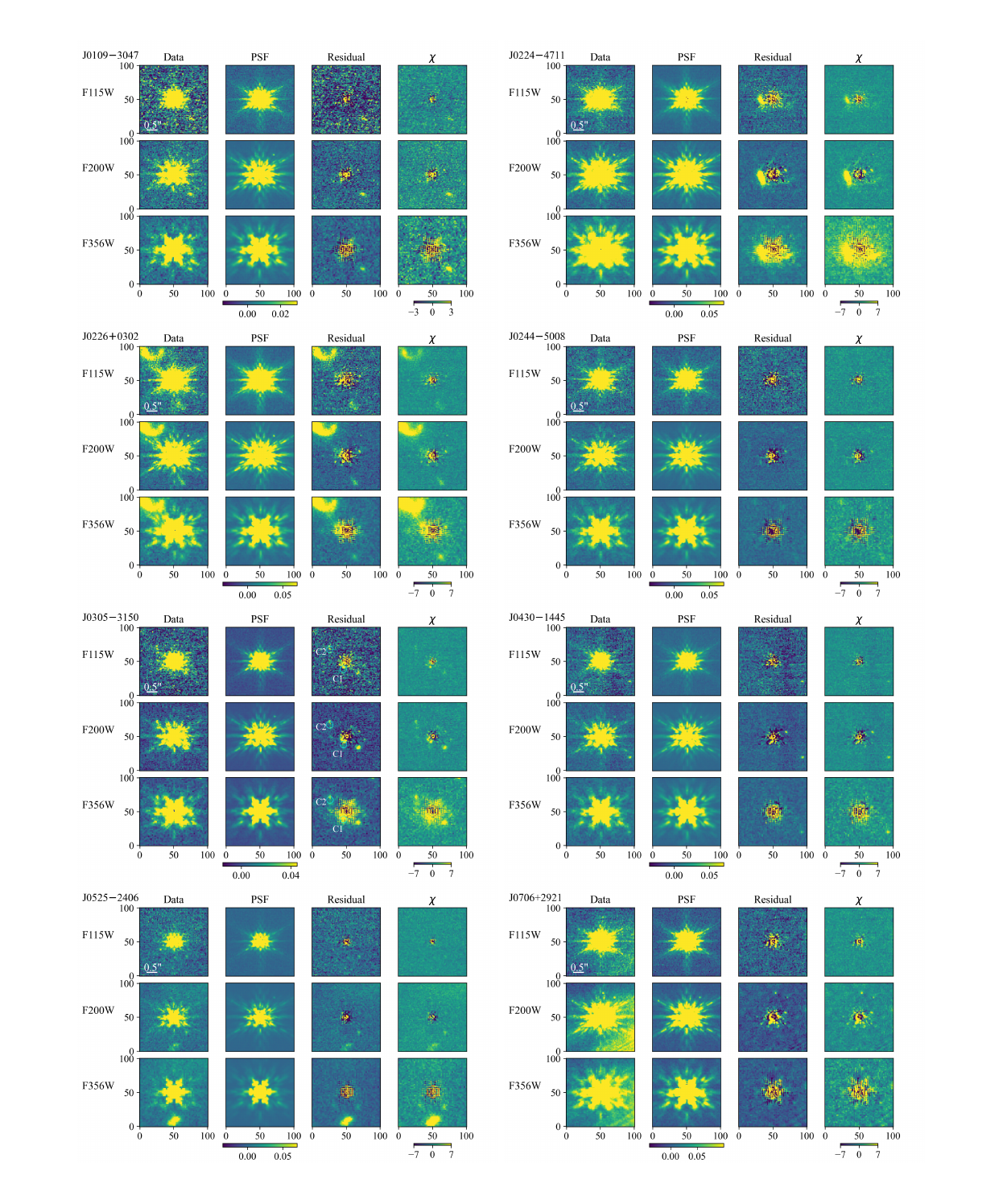} 
\caption{Single PSF subtraction for all ASPIRE quasars in the three bands, F115W, F200W, and F356W, except for the four examples presented in Fig.\,\ref{fig:singlePSF_exam}. }
\label{fig:sinpsffit_all_01}
\end{figure*}

\addtocounter{figure}{-1}
\begin{figure*}%fx
\centering 
\epsscale{1.0}
\includegraphics[trim=20 0 0 20, clip, width=1.02\textwidth]{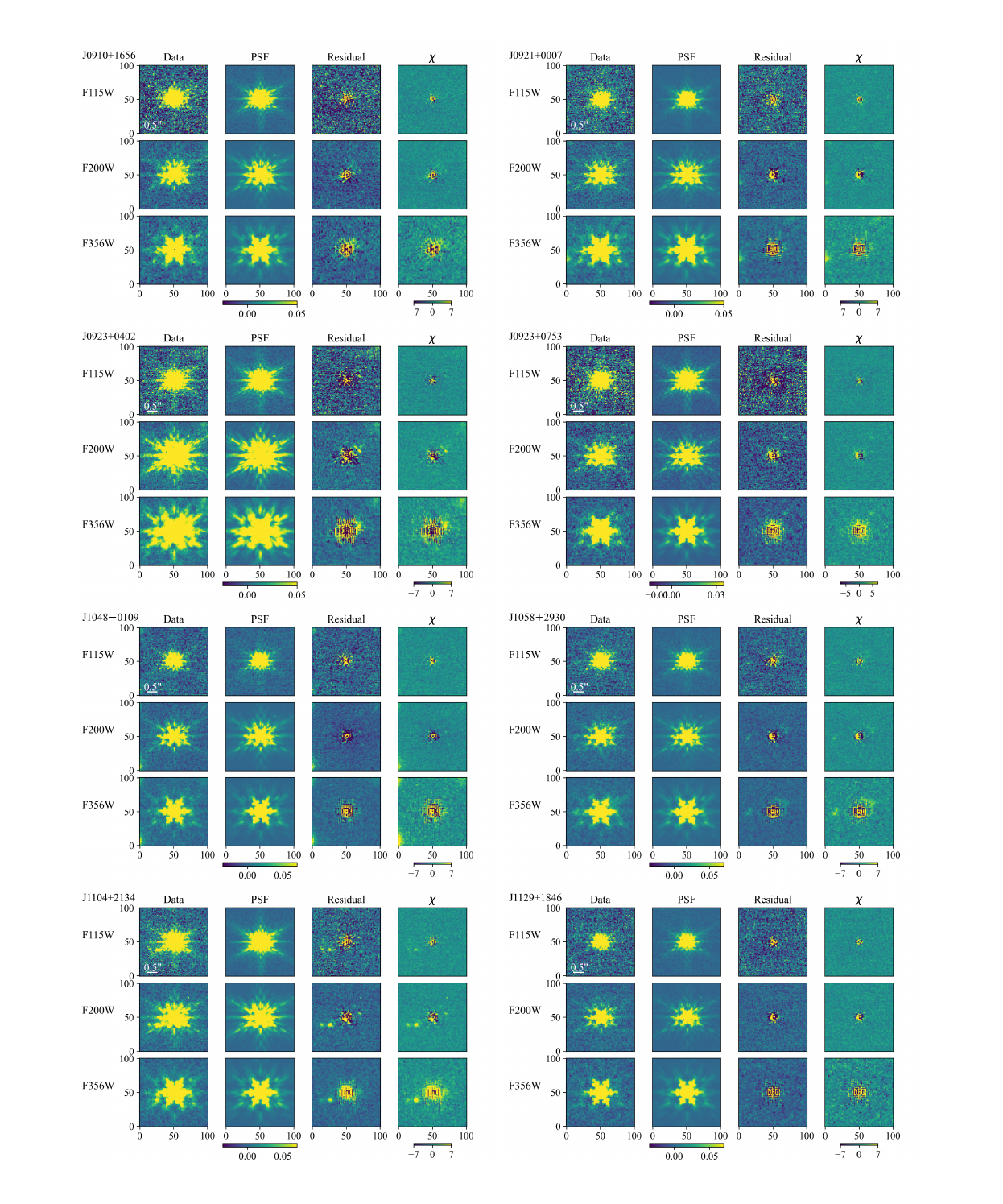} 
\caption{Continued. }
\label{fig:sinpsffit_all_02}
\end{figure*}

\addtocounter{figure}{-1}
\begin{figure*}%fx
\centering 
\epsscale{1.0}
\includegraphics[trim=20 0 0 20, clip, width=1.02\textwidth]{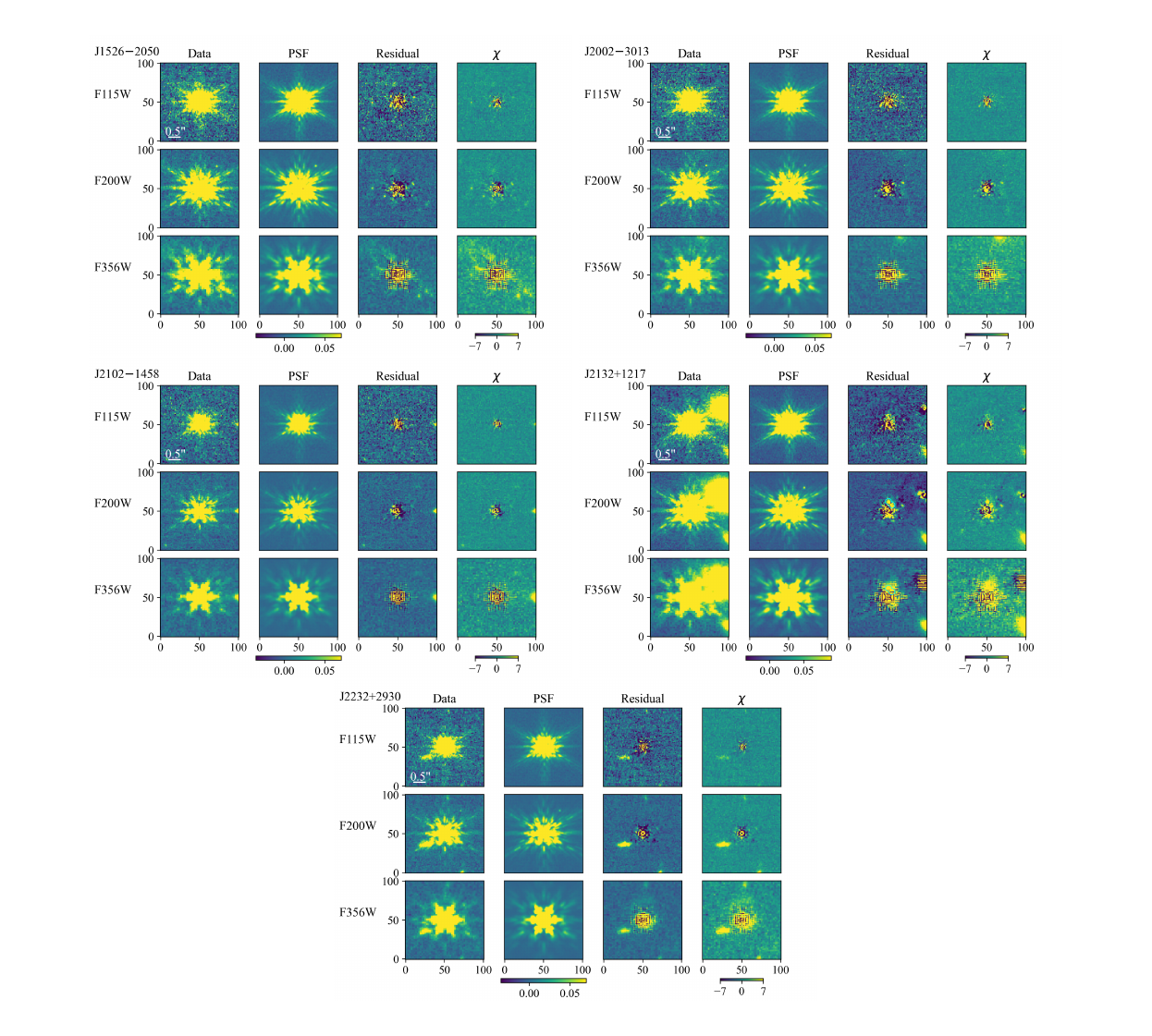} 
\caption{Continued. }
\label{fig:sinpsffit_all_03}
\end{figure*}

\begin{figure*}%fx
\centering 
\epsscale{1.0}
\includegraphics[trim=20 0 0 20, clip, width=1.02\textwidth]{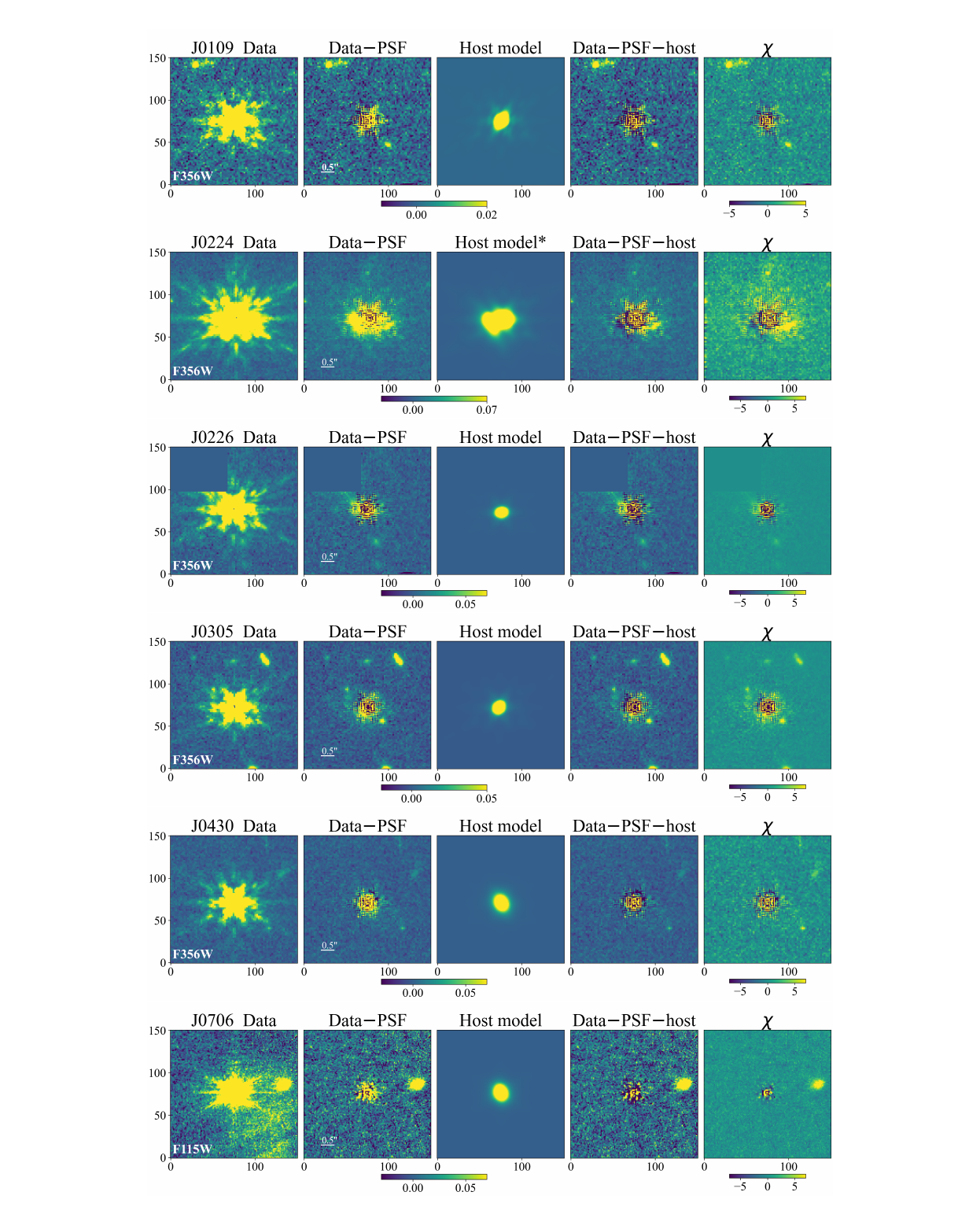} 
\caption{Joint fits of host galaxies in all bands, except for the examples shown in Fig.\,\ref{fig:jointfit}. The host model of quasar J0224 shown here includes both the quasar host and the foreground bright galaxy. We subtract them together to show the residuals more clearly. For quasar J0226, the region with a bright spiral-like galaxy at the top left is masked in this plot.}
\label{fig:joingfit_all_01}
\end{figure*}

\addtocounter{figure}{-1}
\begin{figure*}%fx
\centering 
\epsscale{1.0}
\includegraphics[trim=20 0 0 20, clip, width=1.02\textwidth]{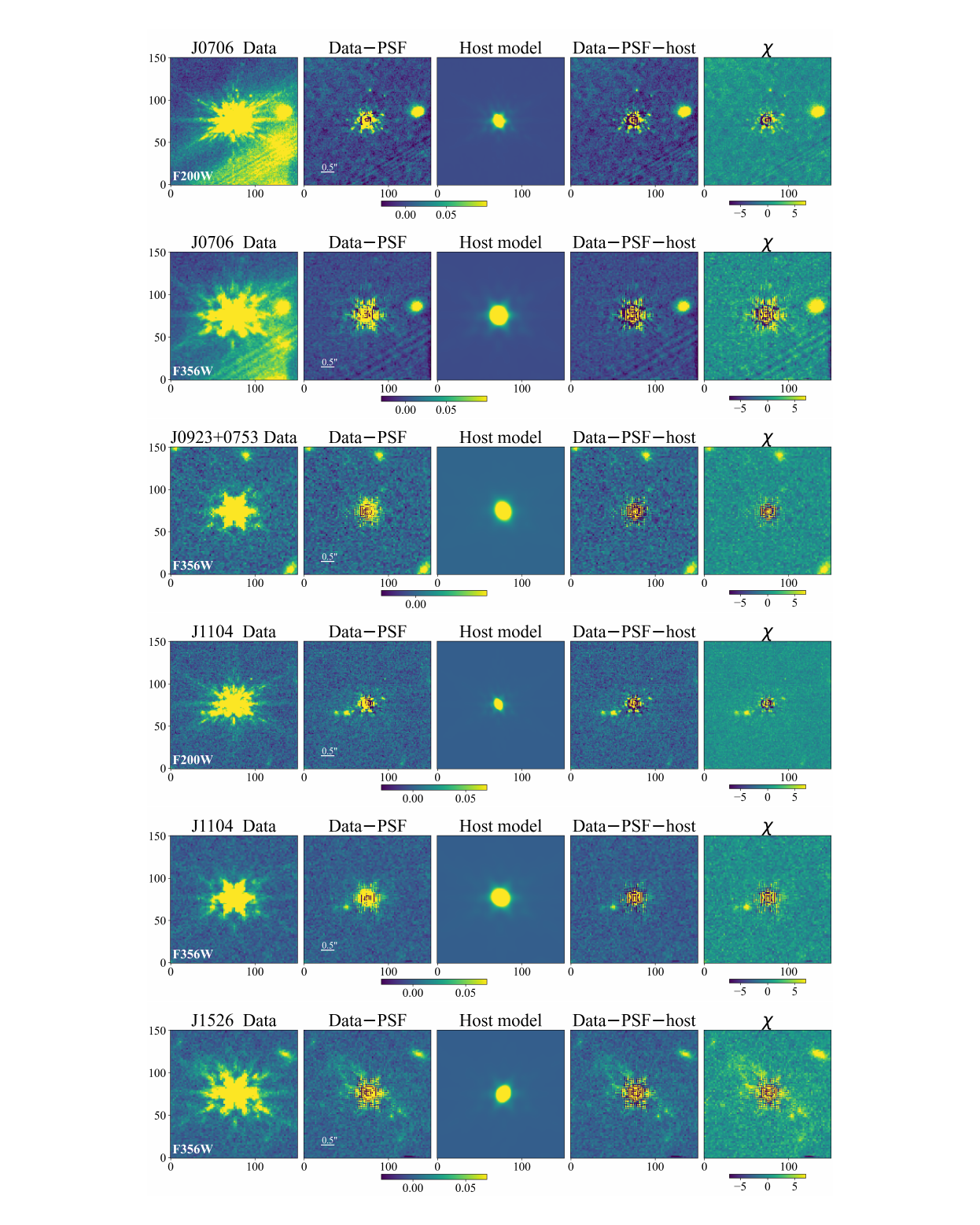} 
\caption{Continued. }
\label{fig:joingfit_all_02}
\end{figure*}

\addtocounter{figure}{-1}
\begin{figure*}%fx
\centering 
\epsscale{1.0}
\includegraphics[trim=20 0 0 0, clip, width=1.02\textwidth]{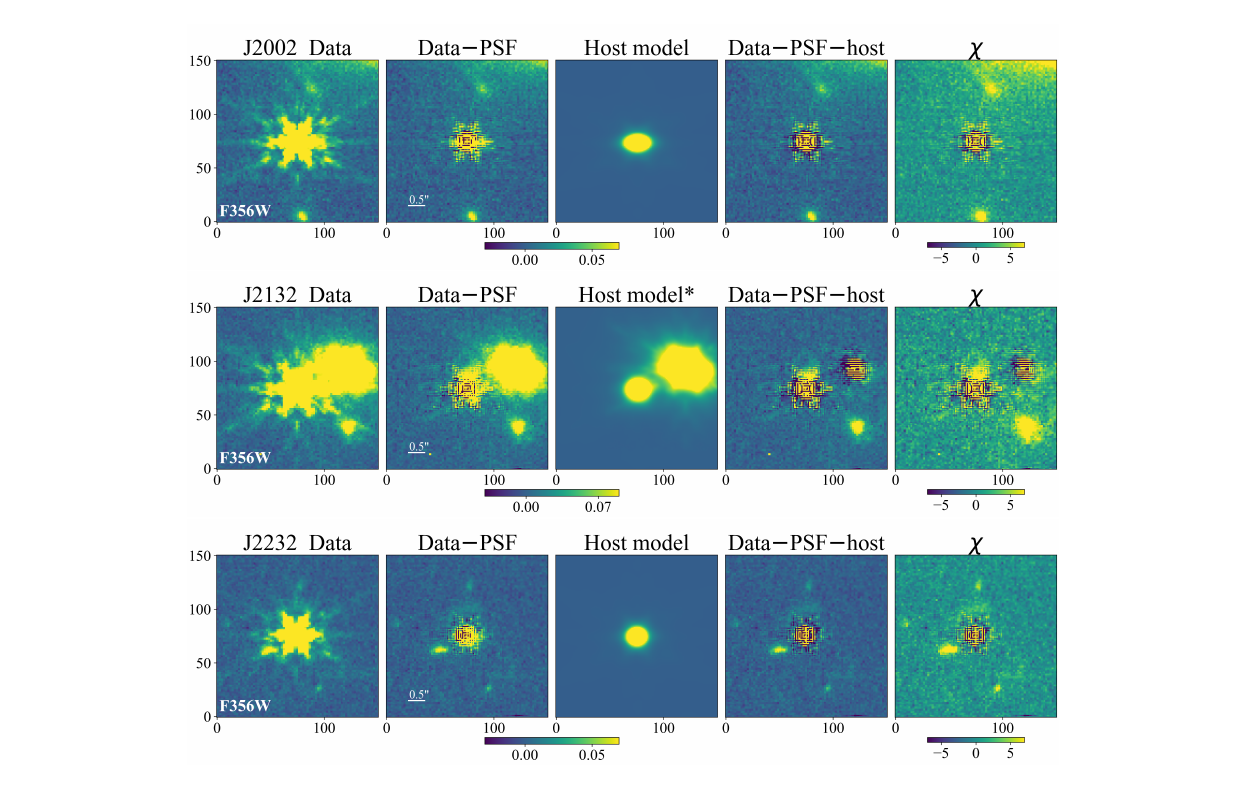} 
\caption{Continued. For quasar J2132, the host model plotted here also includes the bright nearby galaxy.}
\label{fig:joingfit_all_03}
\end{figure*}

%\subsection{Note on individual objects}
As shown in Fig.\,\ref{fig:singlePSF_exam} and Fig.\,\ref{fig:sinpsffit_all_01}, more than half of these 25 ASPIRE quasars show complex galactic and small-scale environments (within 10 kpc). Therefore, we provide notes on special situations that may affect the image decomposition and host galaxy detection, and on the systems that show prominent host galaxy or companion structures. 

{\em J0109--3047}. The host galaxy of quasar J0109 is tentatively detected in F356W, with an effective radius of about 3.4 pixels and S/N $\sim$ 2.5 $\sigma$. The orientation of the host galaxy is consistent with the host detected by ALMA \citep{Neeleman21}. This low-quality detection results in a large uncertainty on the stellar mass from the SED fitting.  

{\em J0218+0007}. A single-PSF subtraction leaves extended residuals in both F200W and F356W. The joint fit to the F356W image yields a detection of a host galaxy. However, the F200W image cannot be fitted well using a PSF plus S\'ersic model. We perform fits with both fixed and free $n$, but no host component can be detected at a $> 2\sigma$ level. Its F356W image shows weak residuals even after the joint fit, with a flux excess at the left side of the quasar. This has a consistent location and similar spatial extent to the residual shown in its PSF-subtracted F200W image. The F200W residual image shows clumpy structures more clearly, about 0.3$''$ - 0.5$''$ ($\sim$ 1.5-2.5 kpc) from the quasar, benefiting from its better spatial resolution. We have also tried direct fits to the F200W residual image, and found that a fit including multiple small S\'ersic components performs better than one host galaxy component, suggesting that the residual emission can be either real clumpy structures in the host galaxy or close companions. The current data may be too shallow to image the entire structure.  

{\em J0224--4711}. This quasar is the second most luminous one in our sample, and its F356W image contains saturated pixels in the central region, which are masked during fits. There is a very bright nearby source visible in all three bands, located at the left side of the quasar. In addition, the quasar WFSS spectrum shows extremely broad and blueshifted [\oiii] emission lines \citep{Yang23b}, representing the strongest quasar [\oiii] outflow feature ever observed at this redshift. At the same time, its 2D WFSS spectra also show spatially extended [\oiii] emission. In this case, the strong extended [\oiii] emission can potentially contaminate the broad-band image. In addition, a tail-like structure appears at the bottom-right of the core region, visible in both the F356W and F200W images. Such a complex small-scale environment makes the imaging decomposition more uncertain. 

We have obtained deep NIRSpec/IFU observations, and here we use the IFU data to identify some of the components described above. A detailed analysis of the IFU data will be presented in a separate paper (J. Yang et al. in prep.). The very bright nearby object turns out to be a foreground galaxy, so we model it separately during the joint fit (Fig.\,\ref{fig:joingfit_all_01}). The tail-like structure is caused by the combination of a companion galaxy and extended [\oiii] emission. Thus, we mask this region based on its spatial extent revealed by the IFU data when applying the joint fit. As shown in Fig.\,\ref{fig:joingfit_all_01}, after subtracting the PSF, host galaxy, and the bright foreground object, a tail-like structure appears clearly. 

{\em J0226+0302}. Within its field, there is a foreground spiral galaxy that appears near the upper left corner, and we directly mask this region. Some faint extended structures are visible at the left side of the quasar and are blended with it. The faint structures have unclear origin and morphology. Thus, we do not fit them but mask this area during the joint fit. There is also a small dot that appears to the upper right of the quasar in the F115W, F200W, and F356W images. The follow-up IFU observations reveal that the faint structures to the left of the quasar are actually from extended [\oiii] emission and a companion galaxy. We can also see these features in the residual image of the F356W joint fit, as shown in Fig \ref{fig:joingfit_all_01}. At the location close to the small dot, another small companion is detected in the IFU data. Detailed analysis of the IFU data will be presented in a subsequent paper.

{\em J0229--0808}. There are several bright galaxies close to the quasar. If they are at the quasar redshift, we would expect to see [\oiii] lines in the WFSS spectra given their brightness. Since we do not see corresponding emission lines in the WFSS data, we consider them to be foreground objects. We therefore fit and subtract these galaxies using four S\'ersic components. The quasar host galaxy is not detected.   

{\em J0305--3150}. This is another system with a complex small-scale environment. As shown in Fig.\,\ref{fig:sinpsffit_all_01}, the single PSF subtraction reveals multiple small companion candidates surrounding the quasar. This quasar has been observed with ALMA \citep{Venemans19}. The quasar's positions measured from JWST and ALMA observations are consistent. The very high resolution ($\sim$ 400pc) ALMA observations yielded detections of [\cii] emission from two companion galaxies, C1 (3:05:16.945, --31:50:55.728) and C2 (3:05:16.868, --31:50:55.220). At the location of ALMA C2,  residuals are detected in all three NIRCam bands. However, there are multiple sources blended together around C2, and the brightest JWST pixels do not exactly overlay the ALMA C2 location. ALMA C1 is the companion closest to the quasar, but its coordinates  in the JWST images are not easy to measure. The F115W image has a sharper PSF but its depth is shallower. In the F115W image, there is a source fully resolved, while its position (3:05:16.9380, --31:50:55.769) is about 0.1$''$ offset from the ALMA C1 coordinates. This source is also detected in F200W, but it is somewhat blended with another source. In F356W, although a flux excess is clearly seen at this position after a single PSF subtraction (Fig.\,\ref{fig:sinpsffit_all_01}), it is blended with the quasar host galaxy due to its proximity to the quasar host. J0305 has recently been observed with the JWST NIRSpec/IFU. A subsequent paper will discuss this source in detail, by combining all JWST images, the IFU cube, and ALMA observations (H. Choi et al. in prep.). There is also another source detected in all three bands at the bottom-right of the quasar, and we only treat it as a candidate companion. During joint fitting, we test fits including and masking the closest companion ALMA C1, with all other small companions masked. When including C1, we fit the companion by adding one more S\'ersic component and fixing its coordinates based on the location in the F115W image. However, the data quality does not support a fit with so many parameters, and the flux excess can also be the result of a combination of multiple components. Therefore, we adopt the results with a masked C1, using the mask generated based on the locations in F115W and F200W.

{\em J0525--2406}. No quasar host galaxy component is detected in any of the three bands. However, a bright companion galaxy (5:25:59.7686, --24:06:23.415) is detected at about 1\farcs3 (at bottom) from the quasar in F356W and F200W but not in F115W. In F200W, it shows clumpy substructure. This companion galaxy is confirmed by both the [\oiii] lines from WFSS and the ALMA [\cii] emission \citep{Wang24b}. This system is the only quasar in the ASPIRE sample that does not have a host detection but is observed to have a bright companion galaxy (i.e., bright enough to be detected in [\oiii] or [\cii] observations). 

{\em J0706+2921}. This is the brightest quasar in the ASPIRE sample, which increases the challenge of image decomposition. At the same time, the local background is significantly contaminated by spikes from a bright star in the field and a bright nearby galaxy. All of these make this case the most challenging one for detecting a host galaxy. We perform background subtraction by fitting the local background after a single PSF subtraction with the quasar region masked. The joint fits in all three bands were able to deliver detections of a host component per our criteria. The results could still be affected by the bright quasar core and the background residuals. Considering the high uncertainty, we use a different way to estimate the errors for this quasar. We perform joint fits using different PSFs, which are generated by extracting stars from different distances (i.e., 1500 and 2500 pixels) and ASPIRE fields, and then we adopt the entire range of host galaxy fluxes as its uncertainty range. 
In related plots (Fig.\,\ref{fig:sinpsffit_all_01} and Fig.\,\ref{fig:joingfit_all_01}), we show the original images and background subtracted residual and $\chi$ images for clarity. 

{\em J0910+1656}. We tentatively see extended residuals in both F200W and F356W after a single PSF subtraction. However, the joint fits did not yield any detections of a host galaxy in the three bands. 

{\em J0910--0414}. In all three bands, residuals are visible after subtracting a single PSF. From the ALMA observations, a small close companion was detected. At the corresponding location (bottom slightly right to the quasar, as shown in Fig.\,\ref{fig:singlePSF_exam}), we can see residuals in all three bands. However, it has not been fully resolved in F356W given the large PSF size, while in F200W and F115W, the flux excess looks clumpy probably due to the limited depth. The joint fit in F356W delivers a detection of a host galaxy component, and the fits with and without masking the close ALMA companion only change the host component flux within its uncertainty. Therefore, we adopt the fit with the masked companion region as the best fit. However, the companion region may still be oversubtracted. In F115W and F200W, although we can see residuals after the single PSF subtraction, we do not obtain detections of the host galaxy based on our detection criteria. We also test fits with all free parameters and with parameters partially or all fixed based on the best-fit result from the F356W image. The uncertainties are consistently large ($> 0.5$ mag), likely driven by the clumpy morphology, as shown in Fig.\,\ref{fig:singlePSF_exam}. There could be a possibility that the residuals in the F200W and F115W images are from a few clumps or companions. Therefore, we directly adopt the fit of the host galaxy in F356W and estimate upper limits in F200W and F115W. Future deeper imaging observations will help us to better constrain the rest-frame UV emission from the host galaxy. 

In addition to the host galaxy and companion, one prominent feature observed in this system is the significantly extended emission, detected to $\sim$ 9 kpc from the quasar. Within the extended emission region, there are also a few small companions or clumps. Moreover, this quasar has been observed to have extended Ly$\alpha$ emission by Keck/KCWI\cite{}. Detailed joint analysis of this system, using JWST NIRCam images, NIRSpec/IFU observations, and ALMA data, is underway and will better reveal the nature of this system. The additional information from NIRSpec/IFU will also help to identify the extended emission, clumps, and companions, as well as the host galaxy. A subsequent paper will focus on this unique system (J. Yang et al. in prep.). 

{\em J0923+0402}. For this quasar, there is no host component detected, but we find a candidate close companion/clump, which appears to the upper right of the quasar in both F200W and F356W and is tentatively detected in F115W. It has been further resolved into three components in F200W. Recent NIRSpec/IFU data has detected the [\oiii] lines and confirmed the redshift of the companions (H. Choi in prep.). In addition, we see a marginal flux excess around the PSF cores in F356W and F200W, which may suggest hints of a faint host galaxy or a few clumps. 

{\em J0923+0753}. We obtain a detection of its host galaxy in the F356W image, while no detection was found in F200W or F115W.

{\em J1058+2930}. Similarly to the case of J0923+0402, no host is detected, but there is a potential candidate close companion, which appears in both F200W and F356W and is barely seen in F115W. A structure with two clumps also appears on the left side of the quasar. However, so far no additional information is available to confirm it or determine its redshift.

{\em J1104+2134}. The joint fit in F356W provides the detection of a host component. In F200W, we only obtain a marginally detected host component. The effective radius of the best fit is just at the limit required to define a ``detection", and the joint fit obtains a better $\chi^{2}$, compared with the single-PSF fit. Therefore, we adopt the joint fit as the best fit. To better estimate the uncertainty of this fit, we carry out fits using both free and fixed parameters (based on the F356W result), using different groups of PSF stars (different distances from the quasar), and then we estimate the uncertainties based on the parameter ranges determined from all fits. As a result, we report a relatively large uncertainty in the F200W photometry.

{\em J1110--1329}. This is also a unique system. Around the quasar, two close companions C1 and C2 are detected in all three bands. The former is about 0$\farcs$97 from the quasar and the latter is closer (0$\farcs$45 from the quasar), as shown in Fig.\,\ref{fig:singlePSF_exam}. Both have detections of [\oiii] lines in the WFSS spectra. In addition, C1 is resolved and detected in the ALMA [\cii] observations, while C2 is blended with the quasar host in the [\cii] map \citep{Neeleman21}. To better characterize this system, we first fit the two companions using the single-PSF-subtracted image to have a first constraint on their locations and morphology. Then we perform a joint fit. During the joint fit, all parameters of the companion C1, the one located at the far end, are fixed, since it is isolated and does not affect the quasar host component. We then fit the quasar and the companion C2 together. The host galaxy is detected in both F356W and F200W (Fig.\,\ref{fig:jointfit}), but not in F115W. Since the two companions are detected with high quality, we use this system to discuss the potential influence of close companions on the host galaxy build up in Sec 6.1.  

{\em J1129+1846}. With no detection in all three bands, this quasar also has a very clean small-scale environment. It is a radio-loud quasar, and will be discussed in a separate paper. 

{\em J1526--2050}. This is another example of extremely extended structures. The single-PSF-subtracted images show multiple small companions or clumps around the quasar in both F356W and F200W, with significant extended emission reaching about 10 kpc away in F356W, as shown in Fig.\,\ref{fig:sinpsffit_all_03}. Some of the companions or clumps are confirmed by the ALMA and NIRSpec/IFU observations. 
Moreover, the small companion at the end of the extended structure (1\farcs6 away) is robustly detected in ALMA observations of [\cii] and dust continuum, and has been identified as a NIRCam-dark starburst galaxy. More details can be found in \cite{Sun25b}. 
The extended diffuse emission has been confirmed to be the combination of [\oiii] and H$\beta$ emission. More details will be presented in a separate paper (E. Farina et al. in prep). The joint fit delivers a detection of the host galaxy in F356W, while no host is detected in F200W or F115W. Note that given its complex small scale environments, with a mix of companions and extended nebular emission, the constraint on the host galaxy using only the F356W broad-band image could have relatively large uncertainty.

{\em J2132+1217}. Its host galaxy is tentatively detected ($2 \sigma$) from the joint fit of the F356W image. A potential close companion is also detected. This companion candidate is detected in both F356W and F200W. Although it tends to appear as two clumps in F200W, it is not resolved in F356W (Fig.\,\ref{fig:sinpsffit_all_03}). It is also tentatively visible in F115W. This companion is partially confirmed by [\oiii] emission in the WFSS data. Its 2D WFSS spectra show extended [\oiii] emission, and the direction as well as spatial extent are consistent with its appearance in the NIRCam F356W image. However, the WFSS data can only spatially resolve this system along one direction. 
More recent NIRSpec/IFU observations reveal extended [\oiii] emission that closely matches the extended stellar light seen in the NIRCam images. A detailed analysis of the IFU data will be presented in a separate paper (M. Costa et al., in prep.). 
The joint fits, especially in F356W, are affected by this companion and by a nearby very bright foreground galaxy as well. This bright galaxy is fitted and subtracted (see Fig.\,\ref{fig:sinpsffit_all_03} and Fig.\,\ref{fig:joingfit_all_01}). When performing the joint fits, we also mask the companion based on its location in F356W and F200W, as well as the spatial extent shown in the WFSS 2D spectra. No host is detected in the F200W image, and the residual shown in the images could be dominated by the companion.

{\em J2232+2930}. Extended residuals can be clearly seen in the single-PSF-subtracted F356W image. The residual structure is asymmetric, with more flux excess at the bottom right, which however does not appear in F200W or F115W. At the same time, in F356W, we can also see fainter diffuse emission at one side (top) of the quasar. However, there is no additional constraint on the companion's properties so far. 
The joint fit of the F356W image yields a host galaxy component, while no detection is found in F200W or F115W. In addition, a nearby small source is detected in all three bands and may also be a close companion.

\section{Host galaxy SED fitting} 
\label{sec:appendixB}
Here we present the SED fitting and stellar mass distribution of all host galaxies, except for the one shown in Fig.\,\ref{fig:sed}.

\begin{figure*}%fx
\centering 
\epsscale{1.0}
\includegraphics[trim=20 0 0 0, clip, width=1.0\textwidth]{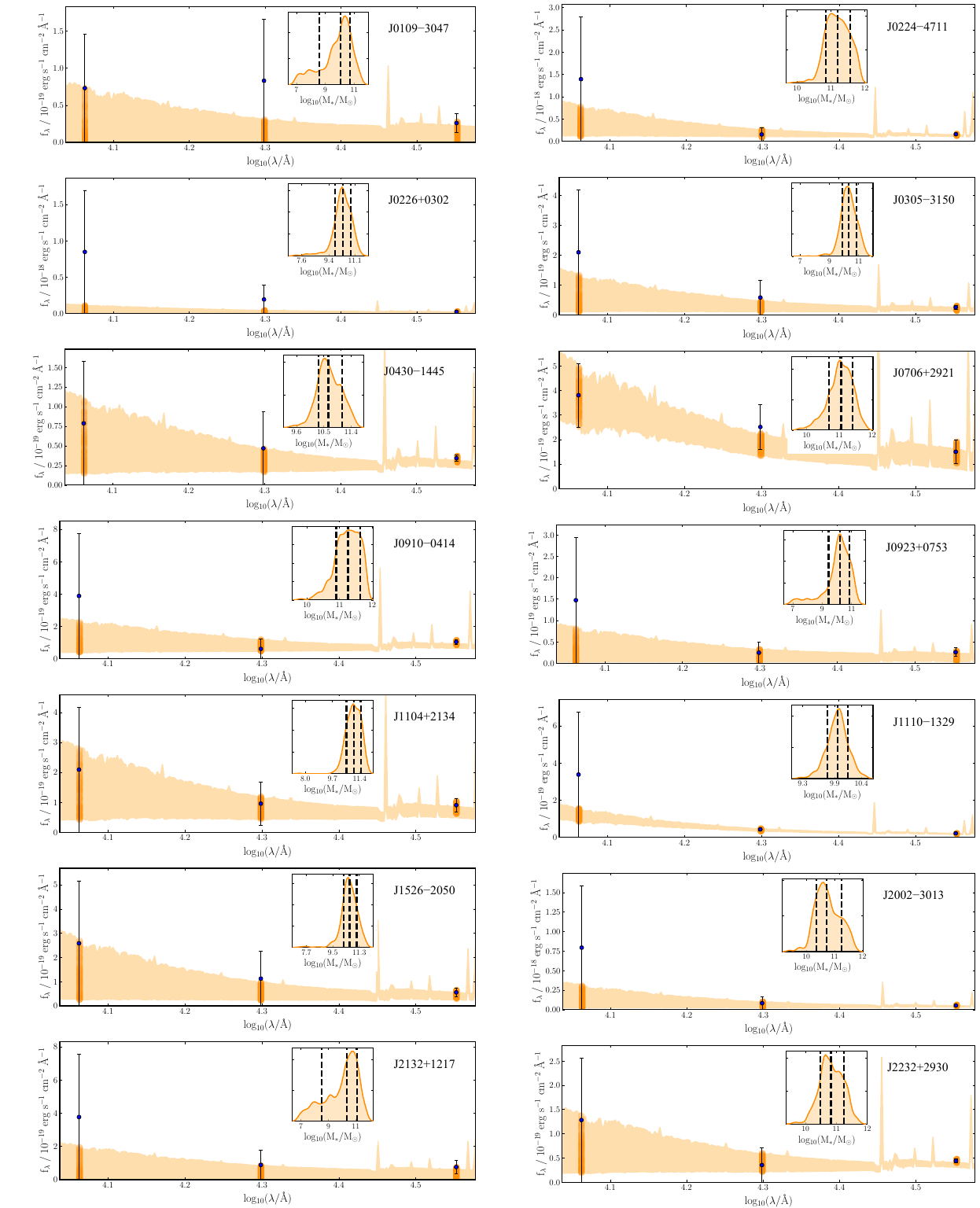} 
\caption{Best-fit SEDs and stellar mass distributions of quasar host galaxies.}
\label{fig:sedall}
\end{figure*}


%\bibliography{sample631}{}
%\bibliographystyle{aasjournal}
%\bibliography{allrefs}



\end{document}